\documentclass[fleqn,usenatbib]{mnras}

\usepackage{newtxtext,newtxmath}

\usepackage[T1]{fontenc}
\usepackage{ae,aecompl}
\usepackage[utf8]{inputenc}

\usepackage{graphicx}	

\usepackage{amsmath}	
\usepackage{amssymb}	
\usepackage{comment}
\usepackage{siunitx}
\usepackage{booktabs}
\usepackage{gensymb}
\usepackage{threeparttable} 

\usepackage{xcolor}
\let\oldnabla\nabla
\renewcommand{\nabla}{\vec{\oldnabla}}

\def\be{\begin{equation}}
\def\ee{\end{equation}}

\def\gsim{\lower.5ex\hbox{\gtsima}} 
\def\lsim{\lower.5ex\hbox{\ltsima}} 
\def\gtsima{$\; \buildrel > \over \sim \;$} 
\def\ltsima{$\; \buildrel < \over \sim \;$} \def\gsim{\lower.5ex\hbox{\gtsima}} 
\def\lsim{\lower.5ex\hbox{\ltsima}} 
\def\simgt{\lower.5ex\hbox{\gtsima}} 
\def\simlt{\lower.5ex\hbox{\ltsima}}

\def\msun{{\rm M}_{\odot}}

\def\kms{\,\rm km\,s^{-1}}

\def\ergs{{\rm erg}\,{\rm s}^{-1}}

\def\S*{$\Sigma_{\rm SFR}$}

\def\cGpc{{\rm cGpc}}

\usepackage{newtxtext,newtxmath}

\usepackage[T1]{fontenc}

\DeclareRobustCommand{\VAN}[3]{#2}
\let\VANthebibliography\thebibliography
\def\thebibliography{\DeclareRobustCommand{\VAN}[3]{##3}\VANthebibliography}

\usepackage{graphicx}	%
\usepackage{amsmath}	%

\defcitealias{baqaro1}{Paper~I}

\defcitealias{eilers2024}{E24}
\def\citeE24{\citetalias{eilers2024}}

\hypersetup{hypertexnames=false}

\newcommand{\Rp}{R_\mathrm{p}}
\newcommand{\tQ}{t_\mathrm{Q}}
\newcommand{\xHI}{x_\mathrm{HI}}
\newcommand{\Mfz}{M_{1450}}
\newcommand{\pMpc}{\,\mathrm{pMpc}}

\title[Quasar Lightcurves and Proximity Zones]{BAQARO II: Reproducing Quasar Proximity Zones at $z\approx6$ with Stochastic Lightcurves}

\author[Pizzati et al.]{Elia Pizzati$^{1}$\thanks{\href{mailto:elia.pizzati@cfa.harvard.edu}{elia.pizzati@cfa.harvard.edu}}\thanks{NHFP Einstein Fellow}, Joseph F. Hennawi$^{2,3}$, Joop Schaye$^{2}$, Timo Kist$^{4,5}$, \newauthor Anna-Christina Eilers$^{6,7}$, Frederick B. Davies$^{8}$, Teodora-Elena Bulichi$^{6,7}$, Jiamu Huang$^{3}$, \newauthor Silvia Onorato$^{9}$, Xuejian Shen$^{1}$, and Zihao Wang$^{10}$ \\
$^{1}$Center for Astrophysics | Harvard \& Smithsonian, 60 Garden St., Cambridge, MA 02138, USA\\ $^{2}$Leiden Observatory, Leiden University, P.O. Box 9513, 2300 RA Leiden, The Netherlands\\ $^{3}$Department of Physics, University of California, Santa Barbara, CA 93106, USA\\ $^{4}$Institute of Astronomy, University of Cambridge, Madingley Road, Cambridge CB3 0HA, UK\\ $^{5}$Kavli Institute for Cosmology, University of Cambridge, Madingley Road, Cambridge CB3 0HA, UK\\ $^{6}$MIT Kavli Institute for Astrophysics and Space Research, Massachusetts Institute of Technology, 77 Massachusetts Avenue, Cambridge, MA 02139, USA\\ $^{7}$Department of Physics, Massachusetts Institute of Technology, 77 Massachusetts Avenue, Cambridge, MA 02139, USA\\ $^{8}$Max-Planck-Institut f\"ur Astronomie, K\"onigstuhl 17, D-69117 Heidelberg, Germany\\ $^{9}$International Gemini Observatory/NSF NOIRLab, 670 N.\ A'ohoku Place, Hilo, HI 96720, USA\\ $^{10}$Department of Astronomy, Peking University, Beijing 100871, China\\ }

\date{Accepted XXX. Received YYY; in original form ZZZ}

\pubyear{2026}

\newcommand{\tauD}{\tau_\mathrm{DRW}}
\newcommand{\tauc}{\tau_\mathrm{coh}}
\newcommand{\leta}{\zeta}  %
\newcommand{\teq}{t_\mathrm{eq}}
\newcommand{\Nion}{\dot{N}_\mathrm{ion}}

\begin{document}
\label{firstpage}
\pagerange{\pageref{firstpage}--\pageref{lastpage}}
\maketitle

\begin{abstract}
The \ion{H}{i} Ly$\alpha$ proximity zones of $z\approx6$ quasars are commonly used to estimate quasar lifetimes. Under a constant-luminosity (``lightbulb'') model, typical zones imply lifetimes of $\sim10^{6}\,$yr and the smallest ones less than $10^{4}\,$yr, far shorter than the time needed to grow their $\gtrsim10^{9}\,\msun$ black holes.
Flickering light curves can relieve this tension, but have been explored only with toy models or individual simulated quasars.
Here we draw a quasar population from BAQARO, a semi-empirical model in which black hole accretion changes stochastically over a coherence time $\tau$, calibrated on the quasar luminosity function, clustering and Eddington ratio distribution, independently of proximity zones.
We replace BAQARO's stepwise light curves with damped random walks in the accretion rate (BAQARO-DRW), resolving kyr-scale fluctuations without changing the predicted quasar population.
We propagate BAQARO-DRW light curves through radiative transfer along sightlines from a cosmological hydrodynamical simulation of the reionized intergalactic medium, and measure the zone sizes $\Rp$ on the mock spectra.
The model reproduces the observed $\Rp$--luminosity relation, its scatter and its small-zone tail (goodness-of-fit $p\approx0.3$). Because hydrogen at the zone edge re-equilibrates within $\approx25\,$kyr, $\Rp$ traces the recent luminosity, and small zones mark recent brightening rather than short lifetimes.
When $\tau$ alone is varied at fixed black hole masses, the observed zones constrain the damping time of the accretion rate to be $\approx0.05$--$2.5\,$Myr, consistent with the value BAQARO infers from quasar demographics. Proximity zone sizes are thus set by the same stochastic accretion that grows black holes, and provide an independent measure of its coherence time.
\end{abstract}


\section{Introduction} \label{sec:introduction}

Supermassive black holes (BHs) with masses $\gtrsim10^{9}\,\msun$ power luminous quasars within the first billion years of cosmic history, leaving remarkably little time for their masses to assemble \citep[for a review, see][]{fan2022}. Understanding how these objects grow requires not only measuring how rapidly they accrete, but also how that accretion is distributed in time. The observed quasar population provides tight constraints on the former: luminosities and Eddington ratios measure the instantaneous accretion state, while clustering connects quasars to their host haloes \citep[e.g.,][]{shen2020_bol_qlf, wu2022, schindler2023}. Together, abundance and clustering constrain the fraction of time a typical black hole spends in a luminous phase, i.e.\ its duty cycle \citep{haiman_hui2001, martini2001, martini_2004}. They do not, however, determine how that luminous time is divided.
The same duty cycle can arise from one long episode or from many short bursts. What is missing is a clock: an observable sensitive to how long a quasar has remained near its current luminosity.

Quasar proximity zones provide such a clock. Ionizing radiation from a quasar lowers the hydrogen neutral fraction of the surrounding intergalactic medium (IGM), producing a region of enhanced \ion{H}{i} Ly$\alpha$ transmission blueward of the quasar's Ly$\alpha$ emission line \citep[the proximity effect;][]{bajtlik1988}. Its size, $\Rp$, is conventionally defined as the distance from the quasar at which the smoothed transmission first falls below ten per cent of the continuum \citep{fan2006, carilli2010, venemans2015, Mazzucchelli2017, eilers2017, onorato2025}. Early work connected $\Rp$ with the quasar's hydrogen ionization front \citep{wyithe_loeb2004, mesinger_haiman2004, fan2006, carilli2010}, which grows with the number of ionizing photons emitted \citep{shapiro_giroux1987, madau_rees2000, cen_haiman2000}. Ly$\alpha$ absorption is so sensitive, however, that even the residual neutral hydrogen in highly ionized gas suppresses the transmission once the quasar's ionizing flux, falling as $r^{-2}$, has become weak enough. The zone can therefore end well inside the ionization front, even in a neutral IGM \citep{bolton_haehnelt2007, eilers2017}. Around $z\approx6$, the IGM was most likely ionized before the quasar turned on, so no ionization front separates ionized from neutral gas. The zone then simply ends where the quasar's ionizing flux becomes too weak to keep the Ly$\alpha$ transmission above the ten per cent threshold \citep[e.g.,][]{lidz2007, davies2020}. If the gas were always in photoionization equilibrium, $\Rp$ would thus depend only on the quasar's current luminosity, which fixes the ionizing flux at every distance, and would carry no memory of its past.

The gas, however, does not respond instantaneously when the quasar luminosity changes. The neutral fraction approaches photoionization equilibrium on a timescale $\teq\sim10^{4}$--$10^{5}\,$yr \citep[e.g.,][]{khrykin2016, davies2020}. A quasar that brightened more recently than this therefore has a smaller zone than its instantaneous luminosity would support in equilibrium. This equilibrium picture also leaves out a second, weaker effect with a much longer memory: heating by helium. Because the $z\approx6$ ultraviolet background is too soft to doubly ionize helium efficiently, the quasar drives a \ion{He}{iii} front which, like its hydrogen ionization front, grows with the number of ionizing photons emitted, and the associated heating (known as the ``thermal proximity effect''; \citealt{khrykin2017}) lowers the hydrogen recombination rate and increases Ly$\alpha$ transmission \citep{miralda_rees1994, davies2020}.
Proximity zones thus encode the recent luminosity history of a quasar: most strongly over the preceding $\sim\teq$, and more weakly through its integrated ionizing output over longer times.

This sensitivity has traditionally been turned into a constraint on the quasar's past through a specific assumption: that the quasar turned on once and has shone at its observed luminosity ever since, so that the only free parameter is the elapsed time, the quasar lifetime $\tQ$. This is known as the ``lightbulb'' model.
Interpreted in this way, proximity zones imply remarkably short lifetimes. \citet{eilers2017} measured $\Rp$ for 34 quasars at $5.77\le z\le6.54$ and identified several that require $\tQ\lesssim10^{4}$--$10^{5}\,$yr. \citet{eilers2021} reported four more with $\tQ<10^{4}\,$yr, implying that such young quasars make up roughly $1$--$10$ per cent of the population. From the stacked transmission profile of 15 quasars, \citet{morey2021} inferred a characteristic lifetime of $\log_{10}(\tQ/\mathrm{yr})=5.7^{+0.5}_{-0.3}$, and \citet{Durovcikova2024}, fitting the stacked spectra of 18 quasars at $6.0<z<7.1$ jointly for the lifetime and the IGM neutral fraction, constrained the mean lifetime to $\tQ\lesssim7\,$Myr. \ion{He}{ii} proximity zones give a similar answer at lower redshift: at $z\approx3$--$4$ they are sensitive to lifetimes of up to $\sim30\,$Myr, and from 22 quasars \citet{khrykin2021} inferred a lognormal lifetime distribution centred on $\approx1.7\,$Myr and $0.8\,$dex wide.
Together, these results point to an emerging tension: inferred quasar lifetimes are far shorter than the time needed to assemble a $10^{9}\,\msun$ BH through the observed luminous phases, motivating scenarios in which much of the growth is obscured or proceeds at low radiative efficiency \citep{Davies2019b, satyavolu2023}.

The difficulty is that a single, constant-luminosity lifetime need not provide a meaningful description of quasar accretion. The gas reservoir within the self-gravitating radius of a quasar disc can sustain a luminous feeding event for only $\sim10^{4}$--$10^{5}\,$yr \citep{goodman2003, king_nixon2015, johnson2026}, while cosmological simulations resolving inflows to sub-parsec scales find strongly time-variable accretion organized into episodes of order a Myr \citep{angles_alcazar2021}. Observed active galactic nuclei likewise vary over every accessible timescale and are naturally described by stochastic accretion processes spanning a broad range of rates \citep{sartori2018}. In this picture a small proximity zone need not identify a quasar that has only recently begun to accrete. If the luminosity varies on timescales comparable to or longer than $\teq$, $\Rp$ responds to the recent phase of the light curve rather than to its beginning: a long-lived quasar caught shortly after a rise from a faint to a bright state is observed at its new high luminosity but still shows the small zone its former faint state supported, while one caught shortly after the reverse transition, from bright to faint, is observed at a low luminosity but retains the large zone left over from its former bright state.

Indeed, previous work has shown explicitly that variability can alter the constant-lifetime interpretation. \citet{davies2020} combined one-dimensional radiative transfer with a semi-analytic model for $\Rp(t)$ and a ``blinking lightbulb'' light curve characterized by a duty cycle $f_\mathrm{duty}$ and episodic lifetime $t_\mathrm{ep}$. For sufficiently rapid flickering, the IGM cannot fully equilibrate between luminosity changes and the resulting $\Rp$ distribution develops a substantial small-zone tail. \citet{satyavolu2023} reached the same conclusion from radiative transfer through a reionization simulation calibrated to the Ly$\alpha$ forest, finding that a duty cycle $f_\mathrm{duty}\sim0.1$ with bright periods $t_\mathrm{on}\sim10^{4}\,$yr accounts for the small zones and the large ones together, however long the quasar has been accreting. Most closely related to the present work, \citet{zhou2024} propagated the variable light curve of a single simulated quasar in a $10^{13}\,\msun$ halo at $z=6$ through the surrounding IGM and obtained $\Rp=0.5$--$5\pMpc$, with variability contributing scatter comparable to the density field and the zone responding to the light curve with a lag of $\sim10^{4}\,$yr.

These studies establish that small zones can arise from flickering quasar light curves
without requiring a recent first turn-on. However, they suffer from two shortcomings. First, in blinking-lightbulb models $f_\mathrm{duty}$ and $t_\mathrm{ep}$ are adjusted to reproduce the proximity-zone distribution \citep{davies2020, satyavolu2023, soltinsky2023}, so the agreement holds by construction. The fit also leaves the total time a quasar has been luminous undetermined, because a zone in an ionized IGM forgets its history within a few $\teq$: at fixed duty cycle the distribution is insensitive to the total lifetime \citep{satyavolu2023}, and for episodes shorter than $\teq$ it constrains the episode length only through the product $f_\mathrm{duty}\,\Nion$ \citep{davies2020,segers2017}. Second, the light curves are not tied self-consistently to the mass assembly of the BH population. A toy light curve has no associated growth history at all, while a single simulated quasar \citep{zhou2024} cannot establish whether the variability that reproduces the observed zones is also compatible with the statistical properties of the quasar population. The key test is therefore whether a population model constrained independently by BH growth and quasar demographics
predicts the observed proximity zones without being tuned to them.

In \citet[hereafter \citetalias{baqaro1}]{baqaro1} we introduced BAQARO, a semi-empirical model for BH growth built on the subhalo merger trees of the FLAMINGO-10k dark-matter-only simulation \citep{pizzati2024b, helly2026}. BAQARO ties BH accretion to the cold-gas accretion of
the host halo and, crucially, treats it as a stochastic process with a finite coherence timescale $\tauc$. Six parameters, describing seeding, the coupling between halo growth and BH accretion, and the stochasticity of that accretion, are constrained jointly by the observed bolometric quasar luminosity function, quasar clustering and the conditional Eddington-ratio distribution over $0\lesssim z\lesssim7$. These population-level observables turn out to be sensitive not only to the amplitude of the accretion-rate fluctuations but also to $\tauc$, the timescale on which the accretion rate loses memory of its past, because the scatter in final mass that builds the rarest, most massive BHs depends on how long each accretion episode lasts. The joint fit gives $\tauc\approx0.7\,$Myr (Sec.~\ref{sec:model_summary}): a number inferred from population statistics alone, with no information on the variability of individual quasars.

In this work, we ask whether the light curves predicted by BAQARO reproduce the observed $\Rp$ distribution. To do so, we extend the model histories to $\approx$kyr resolution using damped random walks (DRWs) in the accretion rate, with a damping time tied to $\tauc$, propagate these light curves through one-dimensional radiative transfer along cosmological density sightlines and measure $\Rp$ on the resulting mock spectra with the same procedure applied to the observations
\citep[e.g.,][]{onorato2025}. Agreement between the model results and data therefore shows that the same stochastic accretion histories that assemble the black holes and reproduce the quasar population across cosmic time can also account for the observed diversity of proximity zones.
We then reverse the question and use the proximity zones themselves to constrain the variability timescale. Holding the BH mass histories and observed luminosities fixed, we vary only the coherence time of the light curves -- again under the assumption of DRWs -- and ask which values reproduce the data. In this way, we assess the constraining power of proximity zones and discuss how they can substantially improve our understanding of quasar stochasticity on the timescales to which they are sensitive.

The paper is structured as follows. In Section~\ref{sec:model} we introduce BAQARO and its extension to damped-random-walk light curves (BAQARO-DRW). Section~\ref{sec:rt} describes the radiative transfer, the construction of the Ly$\alpha$ transmission profiles and the measurement of $\Rp$. In Section~\ref{sec:results} we compare BAQARO-DRW with the observed proximity zones, including the small-zone sample of \citet{Eilers2020}. Section~\ref{sec:ladder} turns the comparison around and asks which coherence time the observed zones require, varying it alone while keeping the BH mass histories of the fiducial model. In Section~\ref{sec:discussion} we discuss our findings and sketch some key future directions for further constraining quasar light-curve properties. We summarize our conclusions in Section~\ref{sec:conclusions}.

\section{Quasar light curves from the BAQARO model} \label{sec:model}

\begin{figure*}
	\includegraphics[width=\textwidth]{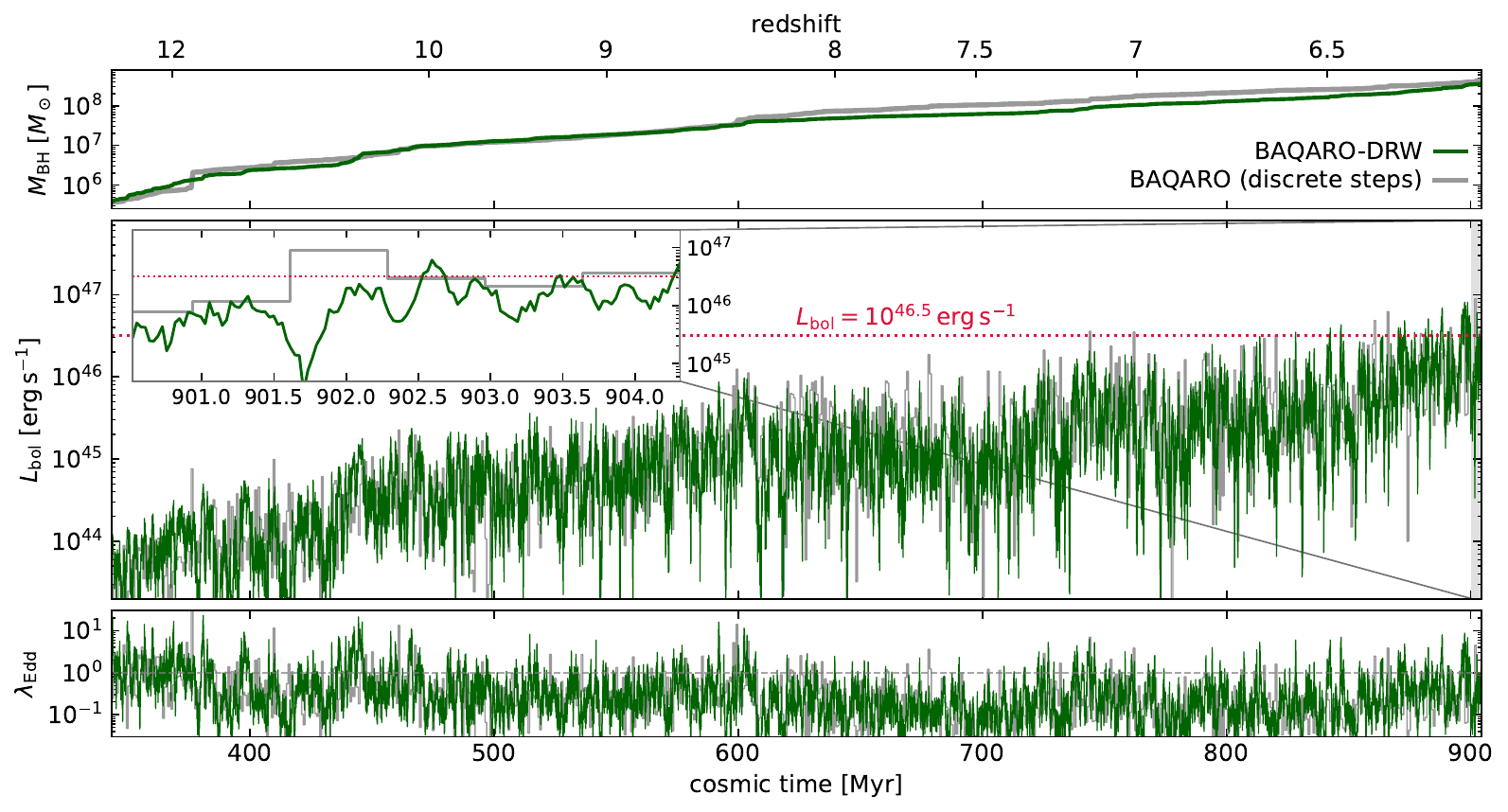}
    \caption{One model quasar followed from the seeding of its BH to the target redshift $z_\mathrm{target}=6.1$, against cosmic time (bottom axis) and redshift (top). \emph{Top:} the assembly of the BH mass, from a $\approx4\times10^{5}\,\msun$ seed to $\approx4\times10^{8}\,\msun$. \emph{Middle:} the bolometric light curve; the red dotted line marks $L_\mathrm{bol}=10^{46.5}\,\ergs$, the threshold adopted for the duty cycle in Fig.~\ref{fig:lc_lifetime}, and the inset enlarges the last $\approx4\,$Myr (shaded in the main panel) to make the burst structure legible. \emph{Bottom:} the Eddington ratio, with the dashed line at $\lambda_\mathrm{Edd}=1$; the excursions above it are the super-critical phases discussed in Sec.~\ref{sec:model_summary}. In every panel, the grey curve is the native BAQARO history, piecewise constant over steps of length $\tauc$, and the dark green curve an independent BAQARO-DRW realization for the same halo (Sec.~\ref{sec:drw}). The two are not the same accretion history: they share the host halo, the mean accretion--halo coupling and the calibrated scatter, but each is its own stochastic realization, so their mass tracks agree only in a statistical sense (Appendix~\ref{app:tau}). The object shown is one whose two tracks happen to end close together at $z_\mathrm{target}$, so that the difference in the fine structure of the light curve can be seen without a systematic offset in mass confusing the comparison.}
        \label{fig:lc_example}
\end{figure*}

This section introduces the quasar light curves analysed in the rest of the paper. Section~\ref{sec:model_summary} summarizes the key features of BAQARO, which is presented in full in \citetalias{baqaro1}. A key limitation of the model as calibrated there is that its light curves are a deliberately coarse description of quasar variability: the accretion rate is held fixed over independent timesteps of length $\tauc$ and redrawn at each step boundary\footnote{This is largely a computational efficiency choice: because the steps are independent, the growth accumulated between two simulation snapshots can be sampled in one go rather than followed through every step (see \citetalias{baqaro1} for details), which is what keeps the evolution of $\approx3\times10^{9}$ subhaloes from seeding down to $z=0$ tractable. A temporally correlated light curve admits no such shortcut and must be integrated on much shorter timesteps; that is affordable here only because we restrict this study to high redshift, so the BAQARO-DRW light curves of Sec.~\ref{sec:drw} follow the growth history down to $z_\mathrm{target}=6.1$ and stop there rather than continuing to $z=0$. Proximity zones are also measured at lower redshift \citep[e.g.,][]{hada2026}, and we leave an extension of our analysis to this regime to future work.}. This is adequate for studying the cumulative effect of coherent accretion on the population statistics BAQARO was calibrated on -- the luminosity function, the clustering and the Eddington ratio distribution -- but not for proximity zones, which respond to changes in luminosity on $10^{3}$--$10^{4}\,$yr, far inside a single step. In Section~\ref{sec:drw} we therefore extend the model by replacing the piecewise-constant histories with DRWs, and show that this can be done while respecting the population-level constraints obtained with the step-based engine. Doing so requires a rescaling of the coherence time, which is defined differently for a step process and for a DRW; we summarize the rescaling in Section~\ref{sec:drw} and derive it in Appendix~\ref{app:tau}. The resulting model, which we call BAQARO-DRW, reproduces the same BH masses and quasar luminosities as standard BAQARO across cosmic history while resolving the variability to which proximity zones are sensitive.

\subsection{The model in brief} \label{sec:model_summary}

BAQARO (Black hole Accretion and Quasar Activity in a Realistic Observational framework) is a semi-empirical model of BH growth built on the subhalo merger trees of the FLAMINGO-10k dark-matter-only (DMO) simulation \citep{helly2026}, the largest DMO run of the FLAMINGO suite \citep{flamingo,FlamingoII}. Its $(2.8\,\cGpc)^3$ volume supplies the statistics needed to sample the rare, luminous quasars that dominate the proximity zone samples, while its cold-dark-matter (CDM) particle mass of $m_\mathrm{CDM} = 8.40\times10^{8}\,\msun$ allows their assembly to be followed down to progenitor subhaloes of $M_\mathrm{halo}\gtrsim3\times10^{10}\,\msun$.

BH growth in BAQARO is driven by the specific cold-gas accretion rate of the host subhalo, $s\dot{M}_\mathrm{cold,acc}$. This is the mass accretion rate of the subhalo per unit mass, multiplied by the fraction $f_\mathrm{cold}$ of the inflowing gas that stays cold rather than being shock-heated \citep{dekel2006,correa2018}. This quantity sets the distribution $P(\eta_\mathrm{acc}\,|\,s\dot{M}_\mathrm{cold,acc})$ of the BH accretion rate in units of the critical rate,
\begin{equation}
\eta_\mathrm{acc} \equiv \frac{\dot{M}_\mathrm{BH,acc}}{\dot{M}_\mathrm{Edd}},
\label{eq:eta_acc}
\end{equation}
where $\dot{M}_\mathrm{Edd}=L_\mathrm{Edd}/(\epsilon_0c^{2})$, with $L_\mathrm{Edd}$ the Eddington luminosity and $\epsilon_0=0.1$ a reference radiative efficiency.
The accretion model has no further dependence on cosmic time: redshift evolution enters only through the specific halo accretion rate and, more weakly, through $f_\mathrm{cold}$.

In BAQARO, BH accretion is treated as a \emph{stochastic} process, with a lognormal scatter $\sigma_\mathrm{acc}$ about the mean relation and a finite coherence timescale $\tauc$ over which the accretion rate stays correlated, in perfectly coherent steps. Importantly, growth is not capped at the Eddington rate: the conditional distribution extends to $\eta_\mathrm{acc}>1$, where the radiative efficiency $\epsilon(\eta_\mathrm{acc})$ drops steeply following the predictions of slim-disc models \citep{abramowicz1988, madau2014}. The mass then keeps growing almost in proportion to $\eta_\mathrm{acc}$, while the radiated power -- and with it the Eddington ratio $\lambda_\mathrm{Edd} = L_\mathrm{bol}/L_\mathrm{Edd} \propto \epsilon(\eta_\mathrm{acc})\,\eta_\mathrm{acc}$ -- saturates, rising only weakly even for $\eta_\mathrm{acc}\gg1$. This decoupling is what allows the super-critical excursions that assemble the BHs rapidly at early times to occur without producing hyper-luminous quasars that would be in conflict with observations.

Six parameters control BH seeding\footnote{Seeding in BAQARO is an empirical prescription: each subhalo receives a BH when it first appears in the merger tree. Because the simulation resolves only subhaloes more massive than $\approx3\times10^{10}\,\msun$, far above the haloes in which BH seeds are expected to form, the prescription does not describe any physical seeding channel; it fixes the $M_\mathrm{BH}$--$M_\mathrm{halo}$ relation empirically at the resolution floor and leaves all subsequent growth to the accretion model.}, the accretion--halo coupling, and the stochasticity and coherence of accretion. They are constrained simultaneously by the bolometric quasar luminosity function, the clustering of UV-luminous quasars, and the conditional Eddington ratio distribution at fixed luminosity, over $0 \lesssim z \lesssim 7$. We adopt here the fiducial, best-fitting parameter set of \citetalias{baqaro1}. Seed masses scale linearly with the host halo mass at seeding, with $\log_{10}(M_\mathrm{seed}/\msun)=4.12$ at the pivot mass $M_\mathrm{halo}=10^{10.5}\,\msun$ and a lognormal scatter $\sigma_\mathrm{seed}=0.50\,$dex. The median accretion rate is a power law in the specific cold-gas accretion rate, $\eta_\mathrm{av}=\eta_\mathrm{av,0}\,(s\dot{M}_\mathrm{cold,acc}/1\,\mathrm{Gyr}^{-1})^{\eta_\mathrm{av,slope}}$, with $\log_{10}\eta_\mathrm{av,0}=-1.23$ and $\eta_\mathrm{av,slope}=0.84$. Individual accretion rates scatter about it by $\sigma_\mathrm{acc}=0.50\,$dex and stay coherent for $\tauc=0.67\,$Myr.

We stress that these values come from a fit that includes no proximity zone measurement. Although each fitted observable is only a snapshot of the quasar population, together they can constrain how BHs accreted in the past, through the coherence time of their accretion history, $\tauc$. The coherence time sets how far the masses of BHs in identical haloes drift apart: two such BHs draw different accretion rates, and the longer each draw is held, the broader the spread of their final masses \citepalias{baqaro1}. The rare $\gtrsim10^{9}\,\msun$ BHs that power the brightest $z\approx6$ quasars are the outliers of this spread, assembled through repeated episodes of rapid, occasionally super-Eddington accretion. A long coherence time produces too many of them, overshooting the bright end of the luminosity function and broadening the luminosity--halo mass relation beyond what the measured clustering allows. Each of these observables therefore sets its own upper limit on $\tauc$, and together they exclude coherent episodes longer than a few Myr. A short coherence time has the opposite effect: in the limit $\tauc\to0$ every BH tracks the mean accretion rate of its host, and the bright end of the luminosity function can be populated only if the missing scatter is imprinted at seeding instead. Seed scatter, however, acts equally in all haloes and would place many of the brightest quasars in abundant, weakly clustered hosts, which the measured clustering excludes. The same observables therefore bound $\tauc$ from below as well ($\tauc\gtrsim0.1\,$Myr).

Figure~\ref{fig:lc_example} follows one model quasar from the seeding of its BH to the target redshift $z_\mathrm{target}=6.1$, the snapshot used throughout this work. It illustrates how BAQARO assembles BHs in a sequence of stochastic episodes rather than smoothly: the selected BH grows from $\approx4\times10^{5}\,\msun$ to $\approx4\times10^{8}\,\msun$ through fluctuations that carry its accretion rate well above and below the mean set by its halo, while its Eddington ratio wanders over more than two decades, with excursions above the Eddington limit. The bolometric luminosity therefore varies by orders of magnitude on timescales of order $\tauc$, and the quasar crosses any given luminosity threshold many times rather than once: over the last $\approx100\,$Myr it moves in and out of the luminous phase in which it would be observed as a bright quasar.

\subsection{From independent steps to a continuous light curve: BAQARO-DRW} \label{sec:drw}

As mentioned above, BAQARO evolves accretion in discrete sub-steps of length $\tauc$, during which the accretion rate is held fixed and after which it is redrawn independently. This is adequate for the integrated quantities the model was calibrated on, but too coarse to serve as a quasar light curve at the resolution required to model proximity zones.
The inset of Fig.~\ref{fig:lc_example} makes the problem visible: the grey history is a sequence of independent steps, which does not resemble a realistic light curve on the $\sim10^{4}\,$yr timescales proximity zones respond to, even though it remains perfectly sensible when viewed on $\sim100\,$Myr timescales.

We therefore replace the step process with a DRW\footnote{The DRW we adopt should not be confused with the one commonly fitted to optical quasar light curves \citep{kelly2009, macleod2010}. There it describes fluctuations of the disc flux on timescales of $\approx200$ days, with long-term amplitudes of $\approx0.2\,$mag \citep{macleod2010}; here it describes fluctuations of the accretion rate onto the BH, with a damping time of $0.47\,$Myr and an amplitude of $0.50\,$dex. We adopt the same form because it is the simplest stochastic process with a finite memory, fully specified by one timescale and one amplitude, both of which BAQARO provides. In Sec.~\ref{sec:clocks} (Fig.~\ref{fig:psd_timescales}) we compare the power spectrum of our DRW with the one measured from optical quasar light curves, and discuss how it extrapolates to the timescales probed by optical monitoring.} in $\leta\equiv\log_{10}\eta_\mathrm{acc}$,
also known as an Ornstein--Uhlenbeck process \citep{uhlenbeck_ornstein1930}. The DRW keeps the one-point distribution of $\leta$ calibrated in \citetalias{baqaro1}, a Gaussian of standard deviation $\sigma_\mathrm{acc}$ centred on the mean $\mu$ set by the cold-gas accretion rate of the host (Sec.~\ref{sec:model_summary}), and replaces the step length $\tauc$
by a damping time $\tauD$, beyond which the accretion rate loses memory of its past. On a time grid of spacing $\Delta t$, the walk is generated exactly by
\begin{gather}
\leta(t+\Delta t) = \mu + \left[\leta(t)-\mu\right]e^{-\Delta t/\tauD} + \sigma_\mathrm{acc}\sqrt{1-e^{-2\Delta t/\tauD}}\;\xi_t, \notag\\
\xi_t\sim\mathcal{N}(0,1),
\label{eq:drw}
\end{gather}
where $\mathcal{N}(0,1)$ is the standard normal distribution, from which a new $\xi_t$ is drawn independently at each step. The mean $\mu$ changes only from one simulation snapshot to the next, where the walk restarts from its stationary distribution about the new mean (Appendix~\ref{app:tau}). This is not a problem, because the snapshots are separated by much more than $\tauD$, so these restarts are rare interruptions of an otherwise continuous DRW.

We call the resulting model BAQARO-DRW. Its purpose is to make the short-timescale variability realistic while leaving unchanged the population-level properties to which the BAQARO parameters were fitted. At the population level, what matters is the mass each BH accumulates and how much that mass scatters from one BH to the next. Because the mass is the time integral of the accretion rate, its scatter depends on how long the accretion rate stays correlated. Over a growth period much longer than the correlation time, each BH averages over many independent episodes, and the variance of its growth is proportional to the area under the autocovariance of the accretion rate (Appendix~\ref{app:tau}). A step process (BAQARO) and a DRW (BAQARO-DRW) with the same timescale have different areas, so setting $\tauD=\tauc$ would change the scatter of BH masses. We therefore choose $\tauD$ so that the two models give the same variance of BH growth:
\begin{equation}
\tauD = \tauc\,/\,R(\sigma_\mathrm{acc}), \qquad R(0.50\,\mathrm{dex}) = 1.41,
\label{eq:tau_rescale}
\end{equation}
which gives $\tauD = 0.47\,$Myr for the fiducial model. Appendix~\ref{app:tau} derives $R(\sigma_\mathrm{acc})$ and shows that the rescaling leaves the calibrated population unchanged: the quasar luminosity function and BH mass function at $z_\mathrm{target}$ computed from the native BAQARO histories and from the BAQARO-DRW light curves agree with each other within the noise.

We emphasize that this rescaling depends only on the properties of the two stochastic processes and uses no information from proximity zones. It is also a small correction: a factor of $1.41$ in the timescale is $0.15\,$dex, well inside the uncertainty on $\tauc$ from \citetalias{baqaro1}, so it changes the observables very little. We apply it nonetheless, both for consistency and to illustrate a procedure of general use: since the population statistics constrain only the area under the autocovariance of the accretion rate, any assumed variability power spectrum, not only a DRW, can be rescaled to match this area, and the rescaled light curves then reproduce the variance of the BH mass distribution and, more approximately, its full shape.

\begin{figure*}
	\includegraphics[width=\textwidth]{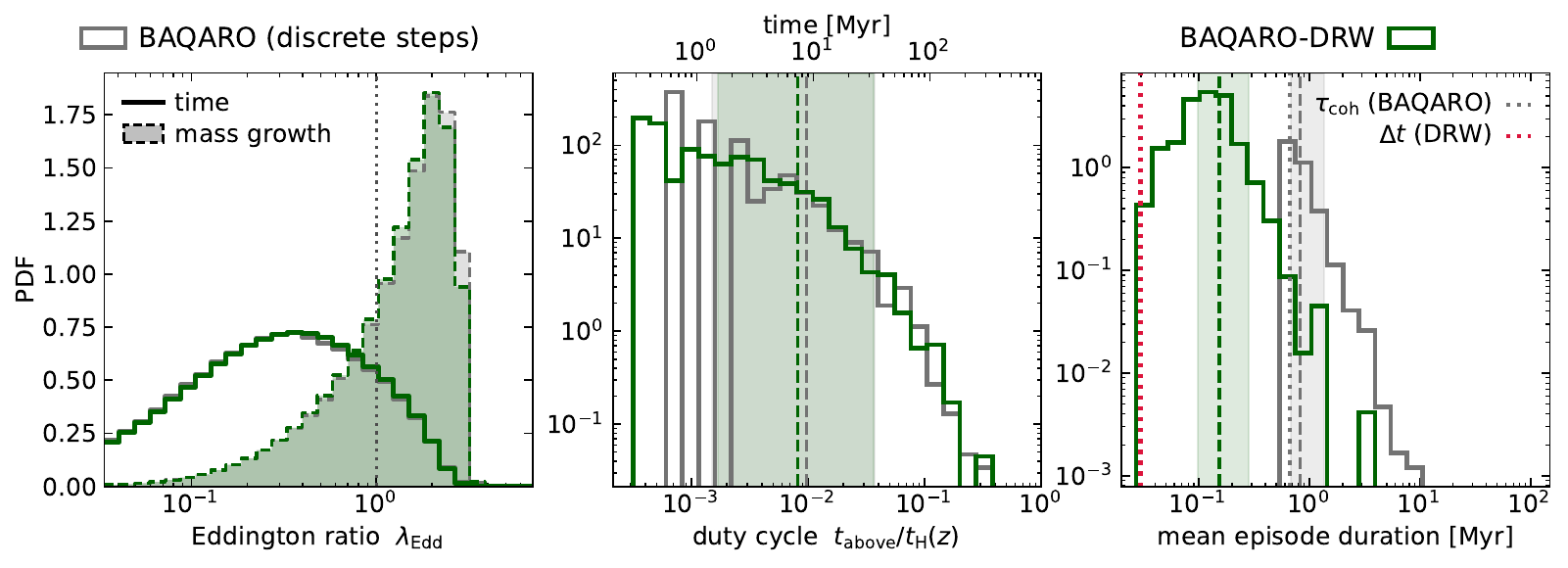}
    \caption{Eddington-ratio distribution (left), duty cycle (centre) and mean episode duration (right) of the model quasars shining above $L_\mathrm{bol}=10^{46.5}\,\ergs$ at $z_\mathrm{target}=6.1$, for the native BAQARO histories (grey) and for the damped-random-walk realizations used in this work (BAQARO-DRW, dark green). \emph{Left:} the Eddington ratio over the whole history of each quasar, from seeding to $z_\mathrm{target}$, weighted by time (solid) and by the mass grown by accretion (dashed, filled); the dotted line marks $\lambda_\mathrm{Edd}=1$. \emph{Centre:} the duty cycle, i.e.\ the total time spent above the
    luminosity threshold, as a fraction of the age of the Universe at $z_\mathrm{target}$, $t_\mathrm{H}(z)$; the upper axis gives the corresponding time. \emph{Right:} the mean duration of the episodes of each quasar, an episode being an uninterrupted stretch above the same threshold. In the centre and right panels, dashed vertical lines mark the medians and shaded bands the $16$--$84$ per cent ranges; in the right panel, dotted lines mark the shortest possible episode, set by the time resolution of each model: $\tauc$ for BAQARO and the time step $\Delta t$ for BAQARO-DRW.}
        \label{fig:lc_lifetime}
\end{figure*}

The dark green line in Fig.~\ref{fig:lc_example} shows the resulting DRW light curve. The BH mass and the luminosity follow broadly the same overall evolution as the step history, though the two realizations are independent and need not coincide in detail. What changes radically is everything below $\tauc$: the step history is flat within a coherence time and carries no variability at all on shorter timescales, whereas the DRW varies continuously. The inset makes this visible: the grey curve jumps between levels and holds each for a full $\tauc$, while the green one fluctuates within each of these intervals, at times by more than an order of magnitude.

Figure~\ref{fig:lc_lifetime} compares BAQARO and BAQARO-DRW for the quasars shining above $L_\mathrm{bol} = 10^{46.5}\,\ergs$ at $z_\mathrm{target}$, the threshold that \citetalias{baqaro1} also adopts to match the luminosity of quasars in the ASPIRE survey \citep{huang2026}. The left panel shows the distribution of Eddington ratios over the whole history of these objects, from seeding to $z_\mathrm{target}$, weighted either by time (solid)
or by mass growth (dashed). BAQARO and BAQARO-DRW give nearly identical distributions under both weightings, so the change of light-curve model
preserves the accretion regimes in which the BHs grow. Weighting by mass growth shows the role of super-Eddington accretion in BAQARO: the selected quasars spend only $13$ per cent of their history above the Eddington limit, but these phases build $70$ per cent of the mass they gain by accretion ($14$ and $69$ per cent for BAQARO-DRW). These short bursts of rapid growth are what allow the model to assemble the BHs of the brightest $z\approx6$ quasars even though each quasar is luminous only in brief episodes, which add up to a small fraction of its history (\citetalias{baqaro1}; see also Sec.~\ref{sec:lifetimes}).

The centre panel quantifies this fraction with the duty cycle: the total time a quasar has spent above the
luminosity threshold, summed over all its episodes and divided by the age of the Universe at $z_\mathrm{target}$. BAQARO and BAQARO-DRW predict nearly the same distribution, with a median of $f_\mathrm{duty}\approx1$ per cent. This agreement is expected: the duty cycle integrates the light curve over the whole history, and such integrated quantities are exactly what BAQARO-DRW is designed to preserve (see above and Appendix~\ref{app:tau}). Duty cycles this low, $f_\mathrm{duty}\lesssim1$ per cent, are measured from the clustering of luminous $z\approx6$ quasars \citep{eilers2024, pizzati2024b, huang2026}, although the agreement is not independent, since the clustering measurement of \citet{huang2026} is part of the BAQARO fit (see also Sec.~\ref{sec:lifetimes}).

The duration of individual episodes (right panel of Fig.~\ref{fig:lc_lifetime}), by contrast, is not preserved. We measure it for each quasar as its total time above the threshold divided by its number of upward crossings. In BAQARO, the median is $0.82\,$Myr, close to the floor set by $\tauc$, whereas in BAQARO-DRW it is five times shorter, $0.15\,$Myr. This difference is expected: unlike the step process, the DRW has power on timescales shorter than its damping time and fluctuates substantially within a single coherence time, so a quasar near the threshold crosses it back and forth many times, splitting the same bright time into more and shorter episodes. Each of these episodes reflects a short-timescale fluctuation rather than a distinct phase of activity, so for a stochastic light curve the episode duration carries little physical information. This matters for proximity zones, whose sizes are usually converted into a quasar lifetime under the lightbulb model \citep{eilers2017, eilers2021, morey2021, Durovcikova2024}, which is then compared with the episode durations predicted by models of quasar activity. Since this ``episodic lifetime'' loses its meaning for stochastic light curves, we instead forward-model the light curves directly and predict their proximity zone sizes (Sec.~\ref{sec:rt}), on which we base the rest of our analysis.

\section{Predicting quasar proximity zones} \label{sec:rt}

Predicting the proximity zone of a quasar requires two ingredients: its light curve, which we take from BAQARO-DRW (Sec.~\ref{sec:mock_sample}), and the state of the IGM along the line of sight. Since BAQARO is built on a dark-matter-only simulation, which does not follow the baryons, we take the IGM gas from the Nyx cosmological hydrodynamical simulation \citep{almgren2013, lukic2015}, and propagate each light curve along skewers through massive Nyx haloes to predict their Ly$\alpha$ transmission spectra (Sec.~\ref{sec:rt_setup}). We then measure $\Rp$ on these spectra in the same way as it is measured on the observed ones (Sec.~\ref{sec:rp_definition}).

\subsection{The mock quasar sample} \label{sec:mock_sample}

We first describe the population of BAQARO-DRW quasars for which we generate light curves. BAQARO-DRW is stochastic: the seed mass of each BH is drawn from a lognormal distribution, and its accretion rate follows a DRW (Eq.~\ref{eq:drw}). Running the model several times on the same merger trees, each time with a different sequence of random numbers, therefore yields different BH populations. We call each run a \emph{realization} of the model. All realizations share the cold-gas accretion history of every halo, which is fixed by the merger trees and sets the mean accretion rate $\mu$ of its BH at each step (Sec.~\ref{sec:drw}); only the seed masses and the random walk of the accretion rate about $\mu$ differ. A given halo therefore hosts a BH of different mass and luminosity at $z_\mathrm{target}$ in each realization, so the haloes that host a luminous quasar at that epoch differ from one realization to the next, and a massive halo that hosts one in several realizations contributes a different quasar each time. By combining realizations, we can thus generate as many model light curves as we need.

In each realization, we select the quasars shining above $L_\mathrm{bol} = 10^{45.5}\,\ergs$ at $z_\mathrm{target}$ (corresponding to $\Mfz < -22.42$ under the \citet{runnoe2012} bolometric correction), a threshold that matches the faintest quasars in the observed compilation (Sec.~\ref{sec:results}). A realization contains about $1.2\times10^{4}$ such quasars, but their luminosity distribution is very different from that of the quasars with measured proximity zones: the model follows the quasar luminosity function, which is dominated by faint objects, whereas the observed quasars are mostly bright (Appendix~\ref{app:selection}). To have many more model quasars than observed ones even at the rare bright end, we therefore pool $25$ different realizations.

To limit the computational cost of the radiative transfer, we do not use all the quasars of these realizations, but draw from them $500$ that follow the luminosity distribution of the observed sample between $\Mfz=-22.42$ and $-28$ (Appendix~\ref{app:selection}), so that the faint end, where most model quasars lie, is not over-represented. We note that this choice is only a convenient way of sampling the model and plays no direct role in the comparison with the data, because every observed quasar will be compared with the model at its own $\Mfz$ (Sec.~\ref{sec:likelihood}).

To these $500$ we add every model quasar brighter than $\Mfz=-28$ in the $25$ realizations, $72$ in total, so that the model also covers the very bright end. The only quasar this bright in our compilation is SDSS~J0100$+$2802, the most luminous quasar known at $z>6$ \citep{wu2015}, which we discuss separately and do not include in the main sample (Appendix~\ref{app:selection}).

The final mock sample thus comprises $572$ quasar light curves, whose magnitudes at $z_\mathrm{target}=6.1$ span $\Mfz=-29.5$ to $-22.5$. We sample these light curves every $1.575\,$kyr, well below the $\approx25\,$kyr on which the zone responds to changes in luminosity (Sec.~\ref{sec:single_lc}).

\subsection{Radiative transfer along Nyx sightlines} \label{sec:rt_setup}

We compute the proximity zones with the method of \citet{davies2018}, which \citet{eilers2017} and \citet{davies2020} have applied to proximity zones at $z\approx6$. The quasar sits at the centre of a massive halo in a cosmological hydrodynamical simulation, and its radiation is followed outward along sightlines with the one-dimensional radiative transfer code of \citet{davies2016}. In every cell, the code follows the time-dependent ionization state of hydrogen and helium and the temperature of the gas, including photoheating and secondary ionizations. We use our own version of the time-variable code of \citet{davies2020}, which we have improved to follow long, finely sampled light curves efficiently.

The code takes as input the ionizing photon rate of the quasar, $\Nion(t)$, which we compute from its bolometric light curve in two steps. We convert $L_\mathrm{bol}(t)$ into $\Mfz(t)$ with the bolometric correction of \citet{runnoe2012}, and $\Mfz(t)$ into $\Nion(t)$ assuming a power-law ionizing spectrum, $L_\nu\propto\nu^{-1.7}$ \citep{lusso2015}. Hence $\Nion\propto L_{1450}$, with $\Nion = 1.74\times10^{57}\,\mathrm{s}^{-1}$ at $\Mfz=-27$. Because $\Nion$ is computed from $\Mfz$, the observed quantity, the bolometric correction does not affect the ionizing output of a quasar of given $\Mfz$ at the time of observation. It matters in only two ways. First, it decides which model BHs reach a given $\Mfz$. Second, since the correction of \citet{runnoe2012} is mildly non-linear ($L_\mathrm{bol}\propto L_{1450}^{0.91}$), $\Nion\propto L_\mathrm{bol}^{1.1}$, so the variations of $\log\Nion$ along the light curve are ten per cent larger than they would be with a linear correction.
Importantly, in computing $\Nion(t)$ from $L_\mathrm{bol}(t)$ we assume that a quasar that is UV-bright at the time of observation was also unobscured in the past, so that its ionizing radiation reached the IGM along the sightline throughout its light curve. This is a significant simplification, since the role of obscured growth at high redshift is still much debated \citep[e.g.,][]{Vito18, Ni2020, Gilli2022, bulichi2026}. BAQARO accounts for obscuration only implicitly, through its calibration on the bolometric quasar luminosity function, which is corrected for obscured AGN \citep{shen2020_bol_qlf}. It is unknown, however, how much of this obscuration blocked the ionizing radiation along the sightline in the past of each quasar. We therefore neglect line-of-sight obscuration in this work, and discuss its possible effects in Sec.~\ref{sec:lifetimes}.

The gas along the sightlines comes from the Nyx hydrodynamical simulation \citep{almgren2013, lukic2015}, which has been widely used to model quasar proximity zones \citep[e.g.,][]{eilers2017, davies2020, eilers2021, morey2021} and IGM damping wings \citep[e.g.,][]{davies2018, hennawi2025, kist2025a, kist2025b}. Nyx is a $100\,h^{-1}\,$cMpc box with $4096^3$ gas cells and dark matter particles. We use its $z=6$ output and rescale the gas density by $(1+z)^3$ to $z_\mathrm{target}=6.1$. As in \citet{davies2018}, the sightlines, or skewers, start at the centres of the $200$ most massive haloes in the box and run along the six directions of the grid axes, for a total of $1200$ skewers, each giving the density, temperature and peculiar velocity of the gas along it. At $z=6$ these haloes have $M_\mathrm{h}\gtrsim10^{11.5}\,\msun$, so every quasar sits in an overdense environment rather than at a random location.
These haloes are nonetheless less massive than the hosts of luminous $z\approx6$ quasars, which clustering measurements place in rarer haloes of $M_\mathrm{h}\approx10^{12}\,\msun$ \citep[e.g.,][]{huang2026}. Only much larger volumes contain many such haloes \citep{pizzati2024a, pizzati2024b}, and no current simulation combines a volume this large with the resolution that the Ly$\alpha$ forest requires. Our skewers therefore start in environments that are quasar-like, but less extreme than the real ones. This should have only a minor effect on our results, since the zone size depends only weakly on the mass of the host halo \citep{bolton_haehnelt2007, keating2015, eilers2017, satyavolu2023}.

Each model light curve is assigned ten skewers from the sample of $1200$ at random, with the only constraint of drawing them from different haloes, so that different sightlines from the same light curve do not share the density structure of a single halo.
The draw ignores both the luminosity of the quasar and its host halo in BAQARO: the light curve is the only property of a model quasar that enters the radiative transfer. We use only ten sightlines per quasar because sightlines that share a light curve give strongly correlated zones, so at a fixed computing cost adding quasars gains more information than adding sightlines. In total, the $572$ quasars give $5720$ mock spectra, on each of which we measure $\Rp$ (Sec.~\ref{sec:rp_definition}).

We assume that the IGM is already reionized when the quasar turns on. The gas starts ionized and in photoionization equilibrium with a spatially fluctuating ultraviolet background, scaled so that its mean photoionization rate is $\Gamma_\mathrm{HI} = 3.1\times10^{-13}\,\mathrm{s}^{-1}$, the value measured at $z\approx6.1$ by \citet{davies2024}. In this equilibrium, gas at the mean density has a neutral fraction of $\approx10^{-4}$. The background is the most important external input of the calculation: it sets how much Ly$\alpha$ flux the forest transmits outside the zone and how strongly this transmission fluctuates, and therefore where the smoothed transmission first drops below the $10$ per cent threshold that defines $\Rp$ (Sec.~\ref{sec:rp_definition}).

Our fiducial runs thus assume that reionization is complete at $z_\mathrm{target}$. Patches of gas that have not yet been reionized may, however, survive at $z\approx6$. We denote their volume fraction by $\xHI$, which is zero in our fiducial runs and should not be confused with the residual neutral fraction of the ionized gas ($\approx10^{-4}$ at the mean density). To test the effect of a partially neutral IGM, we repeat the calculation with patchy neutral regions at $\xHI=0.20$ and $0.40$ (Appendix~\ref{app:xhi}); Sec.~\ref{sec:likelihood} summarizes the results of these tests.

\subsection{Measuring the proximity zone size} \label{sec:rp_definition}

We measure $\Rp$ on the mock spectra exactly as \citet{onorato2025} measure it on the observed ones. We first smooth the Ly$\alpha$ transmission, $F(\lambda)$, with a $20\,$\AA\ boxcar in the observed frame. We then interpolate the smoothed profile onto pixels $35\,\kms$ wide, as \citet{onorato2025} do for every observed spectrum. This makes the criterion below, which counts pixels, independent of the resolution of the spectrum, whether it is set by the instrument or, here, by the simulation. Moving outward from the quasar, we find the first point where the profile drops below $10$ per cent of the continuum and stays below it for seven consecutive pixels, i.e.\ over about $200\,\kms$. $\Rp$ is the proper distance from the quasar to that point.

\begin{figure}
	\includegraphics[width=\columnwidth]{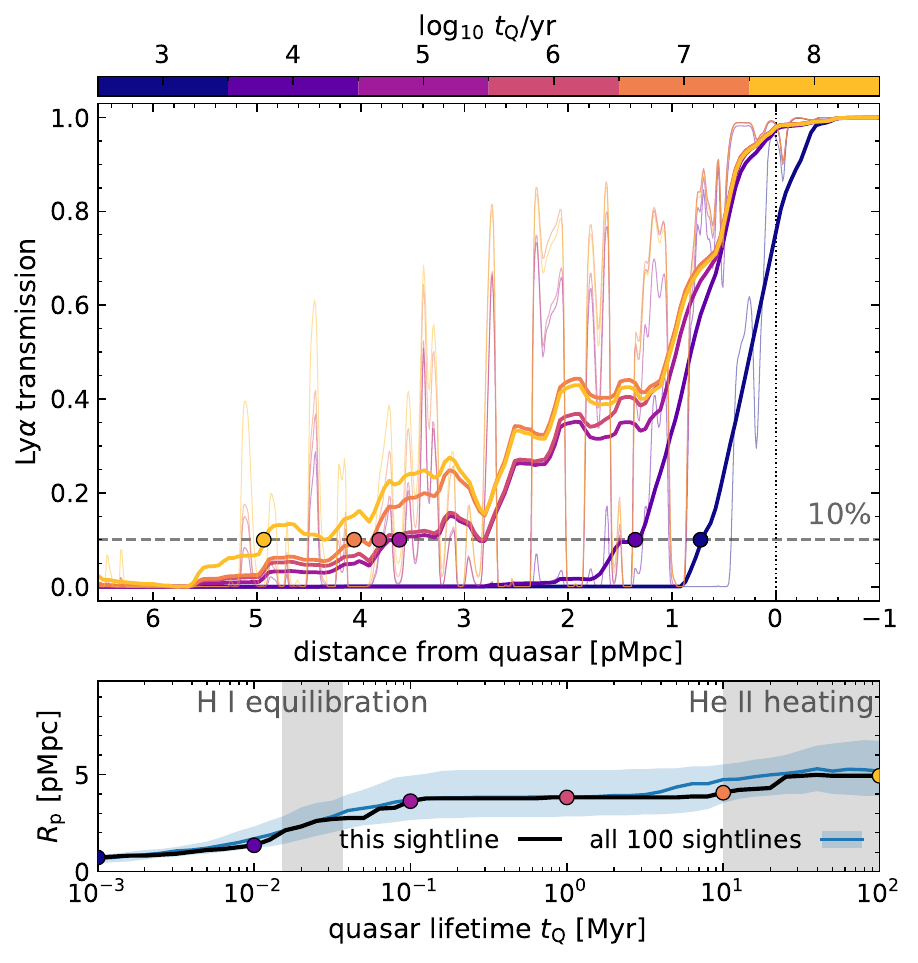}
    \caption{How the proximity zone size is measured, and how it grows with the lifetime of a quasar of constant luminosity. One model quasar ($\Mfz=-26.66$) is held at its observed luminosity from its turn-on, a time $\tQ$ before observation, and followed along 100 sightlines. \emph{Top:} the Ly$\alpha$ transmission along one of them against proper distance from the quasar (dotted vertical line), at $\log_{10}(\tQ/\mathrm{yr})=3$, $4$, $5$, $6$, $7$ and $8$ (colours). Thin lines show the raw transmission and thick lines the same profiles after the $20\,$\AA\ boxcar smoothing and the re-binning to $35\,\kms$ applied to the data. The zone edge $\Rp$ (circles) is the first distance at which the smoothed transmission drops below $10$ per cent of the continuum (dashed) and stays there for seven consecutive pixels. \emph{Bottom:} $\Rp$ against $\tQ$ for this sightline (black; circles at the lifetimes of the top panel) and the median and $16$--$84$ per cent range over the 100 sightlines (blue). The grey bands mark the hydrogen equilibration time at the zone edge ($15$--$37\,$kyr; Eq.~\ref{eq:teq}) and the lifetimes over which helium photoheating enlarges the zone ($\gtrsim10\,$Myr).}
        \label{fig:rp_measurement}
\end{figure}

The top panel of Fig.~\ref{fig:rp_measurement} shows the measurement along one sightline of a model quasar, at several times after it turns on (Sec.~\ref{sec:single_lc}). The raw transmission (thin lines) is a forest of narrow spikes, each set by a feature of the density field. The smoothing averages them into a gradual rise, and the threshold is applied to this smoothed profile (thick lines).

Two differences remain between the mock and the observed measurements. First, the $10$ per cent threshold and the $20\,$\AA\ smoothing come from \citet{fan2006} and are common to every sample in the compilation, but the persistence criterion is not: \citet{onorato2025}, whose definition we adopt, require seven consecutive re-binned pixels, while \citet{ishimoto2020}, for example, require three. This matters little, since \citet{onorato2025} repeat their measurements with five and nine pixels and find the same $\Rp$ for all but a few objects. Second, the mock spectra are noiseless and are measured against the true continuum, so we do not model the uncertainties that spectral noise and the continuum fit add to the observed $\Rp$. Both are small for most quasars. Degrading their spectra to a signal-to-noise ratio of $\approx5$, \citet{onorato2025} recover the same median $\Rp$ with a scatter of $\lesssim5$ per cent, and the uncertainty from their continuum fit is a few per cent of $\Rp$, except for a few quasars whose continua are poorly constrained. The main source of error is instead the systemic redshift, which translates directly into a distance error. We model the effect of redshift uncertainty object by object in Sec.~\ref{sec:results}.

\subsection{The zone's response to constant and stochastic light curves} \label{sec:single_lc}

\begin{figure}
	\includegraphics[width=\columnwidth]{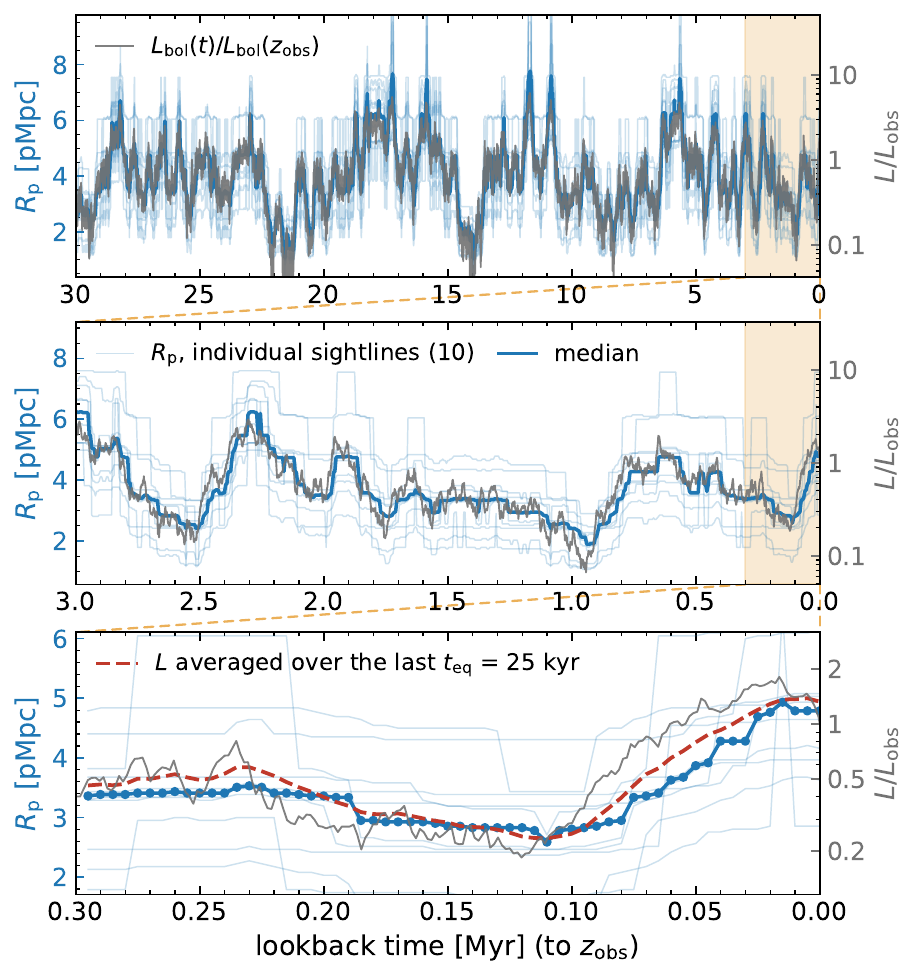}
    \caption{The proximity zone along a single stochastic light curve, for a quasar of the mock sample (Sec.~\ref{sec:mock_sample}) with $\Mfz=-26.21$ ($L_\mathrm{bol}=10^{46.9}\,\ergs$), with the ionization state saved every $5\,$kyr over the last $30\,$Myr of its light curve. The three panels are nested windows of $30$, $3$ and $0.3\,$Myr, and the shaded region in each marks the window enlarged below. The thick blue curve is the median $\Rp$ over the quasar's ten sightlines, and the thin blue curves are the individual sightlines, which pass through different haloes and therefore sit at different offsets and step at different times. The grey curve is the bolometric luminosity, normalized to its value at the time of observation and read against the right-hand axis.
    In the bottom panel, the red dashed curve is the zone size predicted from the luminosity averaged over the last $\teq=25\,$kyr (Eqs.~\ref{eq:lc_response}--\ref{eq:lc_map}).%
    }
        \label{fig:lightcurve_example}
\end{figure}

Before comparing the model with the observed zones, we build intuition for how the proximity zone responds to the light curve of a quasar, first for a constant luminosity, as in the lightbulb model, and then for a stochastic light curve.

The bottom panel of Fig.~\ref{fig:rp_measurement} shows the first case. A quasar with $\Mfz=-26.66$ turns on a time $\tQ$ before the observation and shines at its observed luminosity from then on, and we measure its zone at $\tQ=10^{3}$--$10^{8}\,$yr along 100 sightlines, each through a different halo. Before the quasar turns on, the gas around it is ionized and in equilibrium with the ultraviolet background, as described in Sec.~\ref{sec:rt_setup}. The quasar raises the photoionization rate, and the neutral fraction falls towards a new, lower equilibrium value over the timescale \citep[e.g.,][]{khrykin2016}
\begin{equation}
\teq \simeq \frac{1}{\Gamma_\mathrm{HI}(r)+\alpha_\mathrm{A}n_\mathrm{e}} ,
\label{eq:teq}
\end{equation}
where $\Gamma_\mathrm{HI}(r)=\Gamma_\mathrm{QSO}(r)+\Gamma_\mathrm{UVB}$ is the total photoionization rate at a distance $r$ from the quasar, the sum of the contributions of the quasar and of the ultraviolet background, $\alpha_\mathrm{A}$ is the case-A recombination coefficient and $n_\mathrm{e}$ is the electron density. Because the radiation of the quasar is diluted with distance, $\Gamma_\mathrm{QSO}\propto L/r^{2}$, $\teq$ is shortest close to the quasar and grows outwards, as $\teq\propto r^{2}/L$ wherever the quasar dominates the photoionization rate. How fast the zone responds is set by $\teq$ at the boundary of the zone, $r=\Rp$, where the photoionization rate has dropped enough for the smoothed transmission to fall below the threshold of Sec.~\ref{sec:rp_definition}. In our fiducial runs, $\teq$ at the boundary has a median of $2.5\times10^{4}\,$yr at the time of observation, with a $16$--$84$ per cent range of $1.5$--$3.7\times10^{4}\,$yr.

The zone therefore grows quickly over the first few $\teq$: the median over the 100 sightlines rises from $1.7\pMpc$ at $\tQ=10^{4}\,$yr to $3.7\pMpc$ at $10^{5}\,$yr, and then, once hydrogen has equilibrated, stays nearly constant, at $3.9\pMpc$ at $10^{6}\,$yr. A second, slower phase of growth comes from helium. The ultraviolet background leaves helium singly ionized, so the quasar must first carve out a region in which helium is doubly ionized. The ionization front of this region advances only as fast as the quasar emits photons above $4\,$Ryd, about a tenth of its ionizing photons, and reaches the boundary of the zone only after $\sim10^{7}\,$yr. Behind the front, photoheating raises the temperature of the gas and so lowers its recombination coefficient, $\alpha_\mathrm{A}\propto T^{-0.7}$. Since the equilibrium neutral fraction of hydrogen scales as $\alpha_\mathrm{A}n_\mathrm{e}/\Gamma_\mathrm{HI}$, the heated gas settles into a new equilibrium with fewer neutral atoms at the same photoionization rate. It therefore transmits more Ly$\alpha$ flux at every distance, and the zone grows by a further $35$ per cent, to $4.7$ and $5.2\pMpc$ at $10^{7}$ and $10^{8}\,$yr.

Along a single sightline (black line in the bottom panel of Fig.~\ref{fig:rp_measurement}), however, the zone grows in steps rather than smoothly \citep{bolton_haehnelt2007, lidz2007}. The Ly$\alpha$ optical depth scales roughly as the square of the local density and inversely with the photoionization rate, so the transmission does not fall smoothly with distance but follows the density fluctuations of the forest, as the top panel of Fig.~\ref{fig:rp_measurement} shows. The size of the zone is therefore set by the first trough in which the smoothed transmission drops below the threshold, typically one produced by a modest overdensity. As the gas becomes more ionized, the transmission rises everywhere at once, but the edge stays on its trough until that trough rises above the threshold, and then jumps to the next one. The positions of the steps are thus set by the density field, and their timing by how the ionization evolves.

Averaged over sightlines, the zone of a quasar of constant luminosity (a lightbulb) thus grows in two phases: quickly, to its hydrogen-equilibrium size, over the first $\sim10^{5}\,$yr (a few $\teq$), and slowly, through helium heating, beyond $\sim10^{6}\,$yr, with little growth in between. Its size is therefore a clock of the time since the quasar turned on, and in this form it has been used to infer quasar lifetimes \citep{eilers2017}: a zone that is small for the luminosity of its quasar identifies a quasar that turned on recently (a ``young'' quasar).

With a stochastic light curve, this clock breaks down. The luminosity keeps changing, so the gas never reaches the equilibrium it would settle into if the luminosity stopped changing, and the zone instead follows the luminosity with a lag of order $\teq$. Figure~\ref{fig:lightcurve_example} shows this for a quasar of the mock sample of Sec.~\ref{sec:mock_sample}, with $\Mfz=-26.21$ ($L_\mathrm{bol}=10^{46.9}\,\ergs$). We repeat its radiative transfer along its ten sightlines, saving the ionization state every $5\,$kyr over the last $30\,$Myr, and measure $\Rp$ at each saved step. The figure shows the result on three timescales: the last $30\,$Myr, which contains many swings of the light curve on its damping time $\tauD\approx0.47\,$Myr (Sec.~\ref{sec:drw}); the last $3\,$Myr, which resolves how the zone edge moves; and the last $0.3\,$Myr, which resolves the lag.

On the longest timescale, the zone simply follows the light curve. Over the last $30\,$Myr the luminosity varies by almost three dex, and the median $\Rp$ moves with it between $1.0$ and $7.8\pMpc$, covering essentially the whole range of the observed zones. A single quasar therefore passes through small and large zones many times during its luminous history, and the zone along a single sightline swings even more than the median does.

On timescales shorter than about a Myr the lag appears, and the zone no longer matches the current luminosity. In the bottom panel of Fig.~\ref{fig:lightcurve_example}, the quasar fades to a fifth of its observed luminosity about $0.12\,$Myr before the observation and then brightens again, regaining its observed luminosity $0.06\,$Myr before it. The median zone follows with a delay, shrinking from $3.4$ to $2.6\pMpc$ and growing back to $4.8\pMpc$ at the observation epoch. The red dashed curve reproduces this response from the light curve alone with a simple model. We average the luminosity over the past with a causal exponential kernel
of decay time $\teq$,
\begin{equation}
\langle L\rangle_{\teq}(t)=\int_0^\infty L(t-s)\,\mathrm{e}^{-s/\teq}\,\frac{\mathrm{d}s}{\teq},
\label{eq:lc_response}
\end{equation}
and map the average onto a zone size with an empirical relation in which $\Rp$ is linear in $\log\langle L\rangle_{\teq}$,
\begin{equation}
\Rp=a\log_{10}\left(\langle L\rangle_{\teq}/L_\mathrm{obs}\right)+b .
\label{eq:lc_map}
\end{equation}
The decay time is fixed to the median $\teq=25\,$kyr, and only $a$ and $b$ are fitted to the median $\Rp$ over the whole $30\,$Myr, giving $a=3.05\pMpc$ and $b=4.57\pMpc$; leaving the decay time free returns $27.4\,$kyr and no better fit. This simple empirical description is meant only to illustrate the lag, not to predict the zone in detail. It nevertheless shows that the zone follows the recent luminosity rather than the current one: over the last $0.3\,$Myr, the median $\Rp$ correlates with $\log\langle L\rangle_{\teq}$ with a coefficient of $0.98$, against $0.87$ for $\log L$ itself.

The zone does not follow the averaged luminosity perfectly, however, because of the density field. Along each sightline, the zone moves in the discrete steps described above, stepping up or down only when the transmission in one of its troughs crosses the threshold. Since every sightline crosses a different density field, the ten sightlines sit at different levels and step at different times (middle panel of Fig.~\ref{fig:lightcurve_example}), and at any moment the largest of their zones is typically $2.5$ times the smallest. The zone of a quasar is thus set by its light curve and its sightline together: the light curve moves the median zone, while the density field scatters the individual sightlines around it. Taking the median over only ten sightlines smooths these steps only partly, so the median zone still moves in small jumps whenever one of the sightlines steps. The model of Eqs.~\ref{eq:lc_response}--\ref{eq:lc_map} varies smoothly and cannot follow these jumps: it captures the overall evolution of $\Rp$, but not its detailed shape.

The lag matters most for a quasar caught just after a change in luminosity. A quasar that has been faint for some time and then brightens is observed at its new, high luminosity while its zone is still the one its faint state supported, and remains so until the gas at the edge has had $\sim\teq$ to catch up. Such an object is luminous, old, and surrounded by a zone much smaller than its luminosity would sustain in equilibrium. This is the kind of configuration that the lightbulb model would read as a young quasar, with $\tQ\lesssim10^{5}\,$yr. With a stochastic light curve, being young is therefore not a well-defined property of a quasar. What the zone records -- modulo the scatter introduced by the density field -- is whether the quasar has been as bright as it is now over the last few $\teq$, not how long it has been accreting.

Helium heating, which enlarges the zone of the lightbulb quasar after $\sim10^{7}\,$yr, is not visible in Fig.~\ref{fig:lightcurve_example}: it changes the zone by a few tens of per cent at most, whereas the luminosity of a single quasar changes by factors of several on much shorter timescales, so its effect can be seen only statistically, across a population of quasars. It is nevertheless present, and because the heated gas cools only over $\approx150\,$Myr, it weights the luminosity over a much longer part of the history than hydrogen equilibration does.

How often the light curves produce luminous quasars with zones much smaller than their luminosity would sustain in equilibrium, and what that frequency, together with helium heating, implies for the coherence time, is the subject of Sec.~\ref{sec:ladder} and is discussed further in Sec.~\ref{sec:what_rp_measures}.

\section{The fiducial model against the observed proximity zones} \label{sec:results}

\begin{figure*}
	\includegraphics[width=\textwidth]{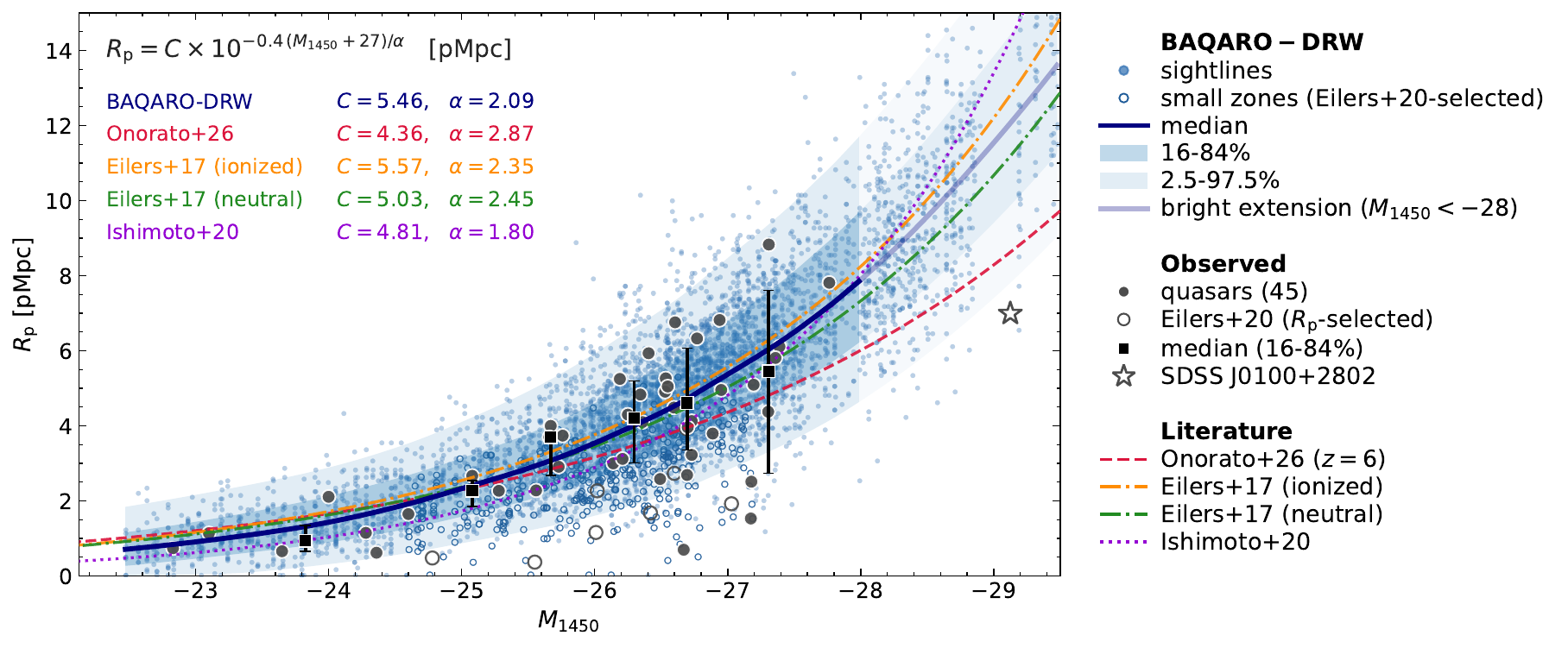}
    \caption{Proximity zone size as a function of quasar absolute magnitude.
    Blue points are the model sightlines (ten for each of the $572$ quasars of the mock sample), computed at the reference redshift $z_\mathrm{target}=6.1$ (Sec.~\ref{sec:mock_sample}); those drawn as open circles are the ones that a cut like that of \citet{Eilers2020}, modelled over the luminosity range of their search sample ($-27.2<\Mfz<-24.6$), would select as young-quasar candidates (Sec.~\ref{sec:eilers}). The navy line and the bands are the median and the $16$--$84$ and $2.5$--$97.5$ per cent ranges of the model's distribution of zone sizes at each luminosity, estimated with the normalizing flow of Sec.~\ref{sec:likelihood}; brighter than $\Mfz=-28$ the median is drawn in a lighter colour. The panel gives the parameters of the power law of Eq.~\ref{eq:rp_m1450} fitted to the per-quasar medians of the model, together with the published ones. Filled grey circles are the 45 quasars of the analysis sample ($5.8<z<6.4$; Appendix~\ref{app:selection}); black squares are the observed medians in luminosity bins with their 16--84 per cent ranges. Open grey circles are the \citet{Eilers2020} $\Rp$-selected quasars and the star is SDSS~J0100$+$2802, both shown for context only and not included in the main analysis sample. The dashed and dotted curves are the empirical fits of \citet[][computed at $z=6$]{onorato2025} and \citet{ishimoto2020}, and the dash-dotted curves the constant-luminosity radiative-transfer tracks of \citet{eilers2017} for an ionized and a neutral ambient IGM. The model broadly reproduces both the trend with luminosity and the scatter about it with no tuning to these data.}
            \label{fig:rp_vs_m1450}
\end{figure*}

We now confront the fiducial BAQARO-DRW model with the data. We collect a compilation of $107$ high-redshift quasars with a published proximity zone measurement and retain the $59$ in the window $5.8 < z < 6.4$, a range of $\Delta z=\pm0.3$ about the model snapshot at $z_\mathrm{target}$. The window keeps the comparison inside the regime the model describes, a reionized IGM, in which the zone is set by the ionization equilibration timescale of Sec.~\ref{sec:single_lc}.
At higher redshift the IGM becomes increasingly neutral, which adds a further parameter, the neutral fraction, to those that set the size of the zone; it would have to be disentangled from the luminosity history of the quasar, as is done in analyses of quasar H\,\textsc{ii} regions and IGM damping wings \citep[e.g.,][]{cen_haiman2000, davies2018, Durovcikova2024, kist2025b}. The window is also narrow enough for the redshift evolution of the IGM to be negligible across it, which justifies computing the model zones at the single redshift $z_\mathrm{target}$ (Appendix~\ref{app:selection}).

We then drop the measurements that are unreliable or cannot be reliably modelled,
and set aside the \citet{Eilers2020} objects, which were selected to have small zones and are therefore a biased sample in $\Rp$. We return to them in Sec.~\ref{sec:eilers}, where we instead apply an approximate model of their selection to the mock sample. Their cut was made on preliminary zone sizes measured with imprecise redshifts and can only be reproduced coarsely, but even so it brings model and data into broad agreement.

The final sample comprises 45 quasars at $5.80\le z\le6.39$ (median $z = 6.08$) and $-27.76\le\Mfz\le-22.83$ (median $\Mfz = -26.53$; Fig.~\ref{fig:z_m1450}).
Each measurement carries an $\Rp$ uncertainty derived from its systemic redshift, since a velocity error translates directly into a distance error, and these are propagated object by object into the comparisons that follow (Sec.~\ref{sec:likelihood}). Appendix~\ref{app:selection} describes the sources of the compilation, the reasoning behind each cut, and the redshift and luminosity distributions of the final sample.

\subsection{The distribution of proximity zone sizes} \label{sec:distribution}

\begin{figure*}
	\includegraphics[width=\textwidth]{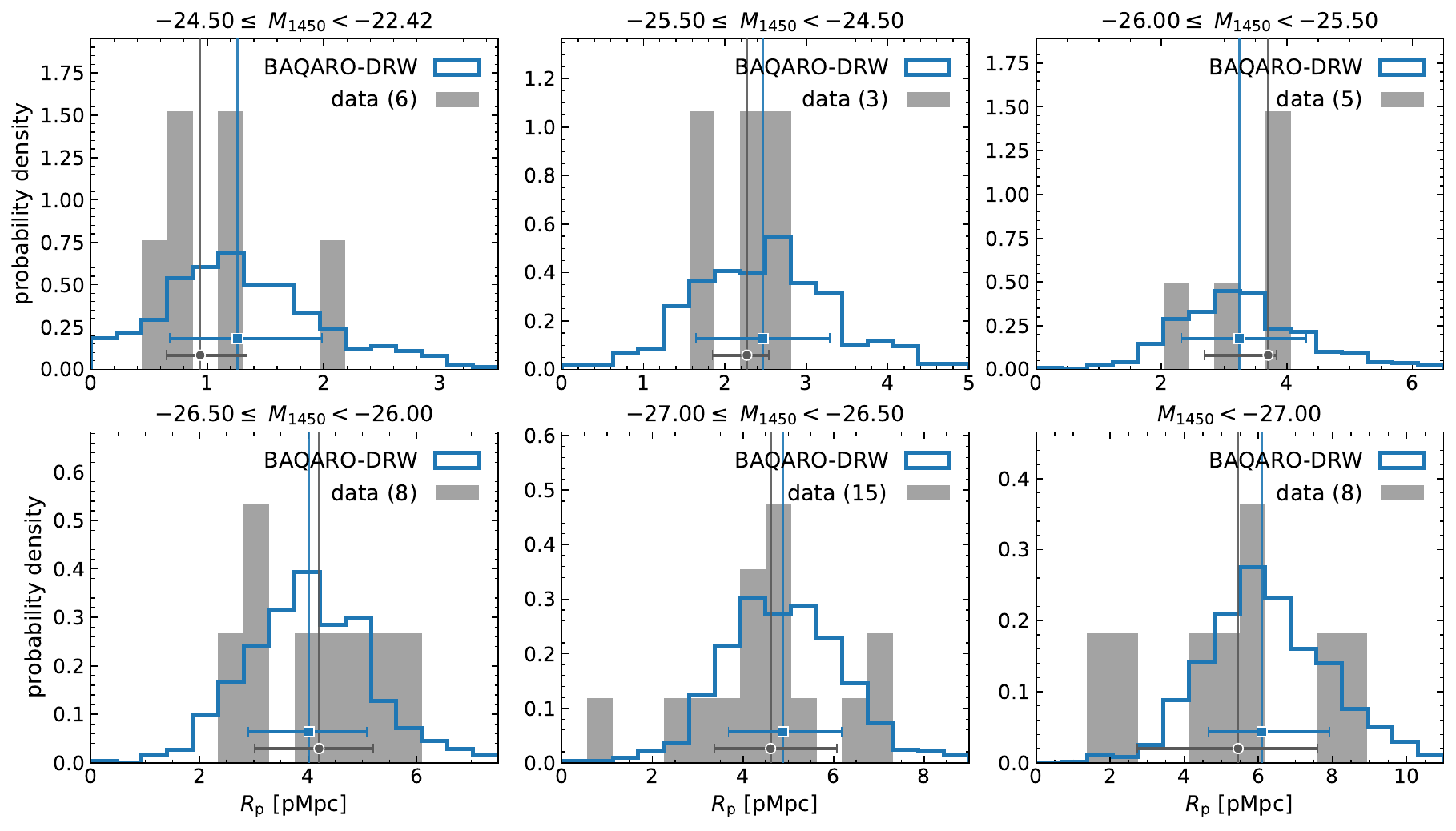}
    \caption{Distribution of proximity zone sizes in six bins of absolute magnitude, for the observed analysis sample (grey; number of quasars in brackets) and for the model (blue). Vertical lines mark the medians, and horizontal bars the $16$--$84$ per cent ranges (circles for the data, squares for the model). The model follows the observed zones at every luminosity. The main residual tension is the tail of small zones ($\Rp<3\pMpc$) in the brightest bins.}
        \label{fig:rp_hist_lbins}
\end{figure*}

Figure~\ref{fig:rp_vs_m1450} shows the zone size of every model sightline and every observed quasar as a function of luminosity.
The navy line and the shaded bands are the median and the percentiles of the model's distribution of zone sizes at each luminosity, which we estimate using the normalizing flow described in Sec.~\ref{sec:likelihood} (see also Appendix~\ref{app:statistics}). The scatter of the zones at fixed luminosity grows towards fainter quasars, from $\approx0.1\,$dex brighter than $\Mfz\approx-26$ to $\approx0.2\,$dex at the faint end. Figure~\ref{fig:rp_hist_lbins}, which shows the full distribution of zone sizes in six bins of luminosity, makes this clear: the distribution is broad for the faintest quasars and more sharply peaked for the brightest.

We summarize how the zone size depends on luminosity with the power law commonly used in the literature \citep[e.g.,][]{eilers2017, ishimoto2020, onorato2025},
\begin{equation}
\Rp = C\,10^{-0.4(\Mfz+27)/\alpha}.
\label{eq:rp_m1450}
\end{equation}
Fitting it to the median zone of each model quasar over its ten sightlines, in the luminosity range of the observed quasars ($\Mfz>-28$), gives $C=5.46\pm0.04\pMpc$ and $\alpha=2.09\pm0.03$, i.e.\ $\Rp\propto L^{0.48}$; the uncertainties are the standard deviations of the fitted values over $2000$ bootstrap resamplings of the model quasars. Over the luminosity range of the observed quasars, the median of the normalizing flow (Sec.~\ref{sec:likelihood}; the navy line in Fig.~\ref{fig:rp_vs_m1450}) stays within $5$ per cent of this power law, so the two can be used interchangeably; both rise from $\approx1\pMpc$ at $\Mfz=-23$ to $\approx8\pMpc$ at $\Mfz=-28$.
The slope of the BAQARO-DRW relation lies between the values fitted to bright samples, $\alpha=2.35$ for the luminosity correction of \citet{eilers2017} and $\alpha=2.87$ for the fit of \citet{onorato2025}, and the steeper $\alpha=1.80$ that \citet{ishimoto2020} fit to the faint SHELLQs quasars. A single relation thus passes through the bright and the faint quasars without a break, and accounts in part for the finding of \citet{ishimoto2020} that faint quasars have smaller zones than an extrapolation from the bright end predicts.

The black squares in Fig.~\ref{fig:rp_vs_m1450} are the observed medians in bins of luminosity, with their $16$--$84$ per cent ranges. Overall, BAQARO-DRW reproduces both the trend and the scatter of the observed zones: the observed medians follow the model median over the whole range, and the individual quasars scatter about it by a comparable amount. Figure~\ref{fig:rp_hist_lbins} makes the same comparison bin by bin. Because the mock sample follows the luminosity distribution of the observed one (Sec.~\ref{sec:mock_sample}), the model and observed zones in each bin can be compared directly. The observed medians differ from the model ones by only $0.2$--$0.6\pMpc$, and where a bin holds enough quasars to sample it, the spread of the observed zones generally agrees with that of the model.

A residual tension remains, however, in the small zones observed around the brightest quasars. In the brightest bin, the observed median lies only slightly below the model's, but the observed distribution extends much further down, because two of the eight observed quasars, PSO~J183$-$12 and PSO~J108$+$08, have zones below $3\pMpc$. The model does produce small zones around bright quasars, either through sightline-to-sightline scatter or through a recent brightening within the last few $\teq$, which makes the quasar brighter but leaves it with the smaller zone of its fainter past (Sec.~\ref{sec:single_lc}).
Such zones are nonetheless much rarer in the model than in the data: only $2$ per cent of the model sightlines in this bin are below $3\pMpc$, against two of the eight observed quasars. Together with PSO~J217$-$16 and J1335$+$3533, two slightly fainter quasars with similarly small zones (the grey points below the shaded bands at the lower right of Fig.~\ref{fig:rp_vs_m1450}), these objects account for most of the residual discrepancy between model and data that we quantify in Sec.~\ref{sec:likelihood}.

A separate case, outside the analysis sample, is SDSS~J0100$+$2802 at $z=6.33$, the brightest quasar in the compilation ($\Mfz=-29.13$; the star in Fig.~\ref{fig:rp_vs_m1450}). Its $6.99\pMpc$ zone is not small in absolute terms, but it is well below the model median at its luminosity ($\approx12\pMpc$): only about $1$ per cent of the zones that the model predicts at this luminosity are as small (Sec.~\ref{sec:likelihood}). We exclude this object from the statistics because it lies at the brightest edge of the luminosity range on which our model density is trained, and because the end of its zone may be set by a weak metal absorber (see discussion in Appendix~\ref{app:selection}). We nevertheless show it here because, like the four quasars above, it lies in the lower tail of the model distribution at its luminosity, and discuss it further in Sec.~\ref{sec:likelihood}.

The observed zones span more than an order of magnitude, from $0.62$ to $8.83\pMpc$. If interpreted using a constant-luminosity model, that range alone implies a broad spread in age: the smallest zones are assigned lifetimes $\tQ\lesssim10^{5}\,$yr, and some $\tQ<10^{4}\,$yr \citep{eilers2017, Eilers2020, eilers2021}, whereas a typical zone has reached its equilibrium size and so requires only $\tQ\gtrsim10^{5}\,$yr \citep{eilers2017, eilers2021}, consistent with an average lifetime of $\sim10^{6}\,$yr for the population \citep{morey2021, eilers2021}.
Our model reproduces the same range without requiring any quasar to have turned on recently for the first time: in BAQARO-DRW, small zones arise from the stochastic variability of the luminosity, and in particular from recent bursts (Sec.~\ref{sec:single_lc}), while the large spread in luminosity histories populates the rest of the observed range.

\subsection{How well does the fiducial model fit the observed zones?} \label{sec:likelihood}

\begin{figure*}
	\includegraphics[width=\textwidth]{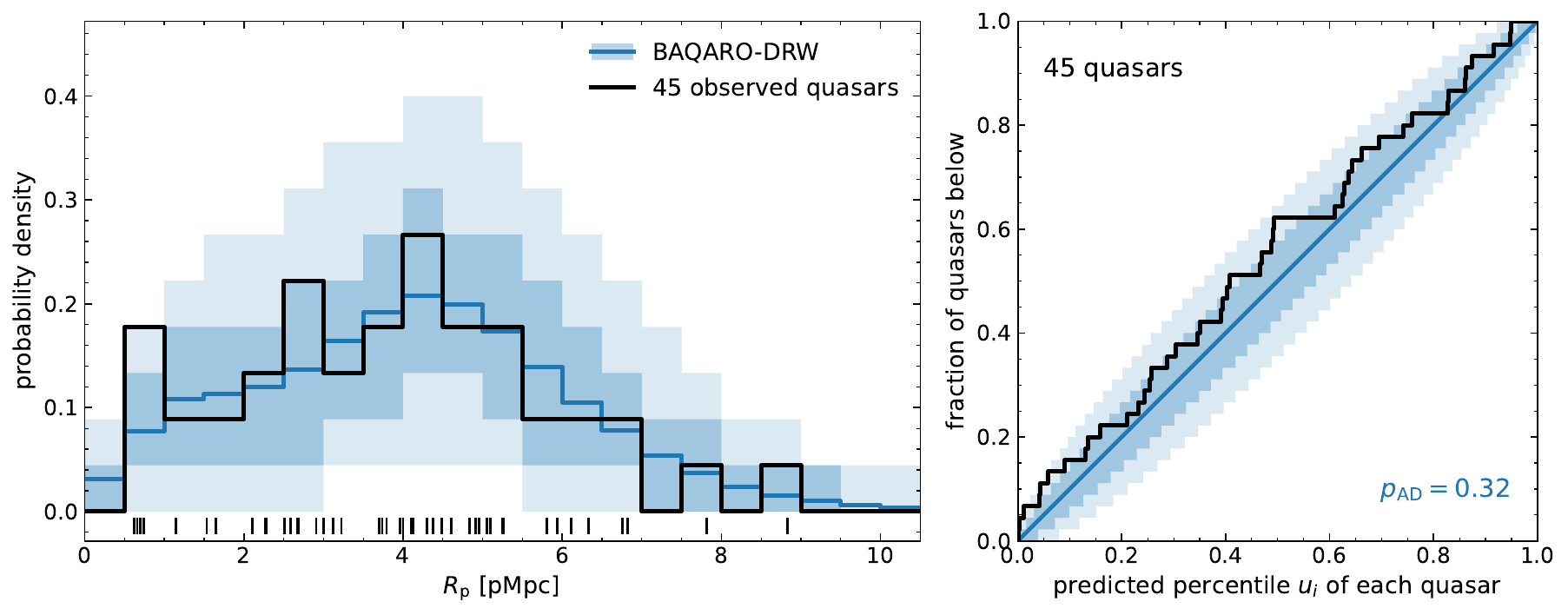}
    \caption{Goodness of fit of the fiducial model to the observed proximity zones. Every observed quasar is compared with the distribution of zone sizes that the model predicts at its own luminosity and redshift error, estimated with a normalizing flow (Sec.~\ref{sec:likelihood}). \emph{Left:} the histogram of the 45 observed zones (black, with a tick for each quasar) against mock surveys of the same quasars drawn from the model; the blue line is the mean over the mock surveys in each $0.5\pMpc$ bin, and the bands enclose $68$ and $95$ per cent of them. \emph{Right:} the cumulative distribution of the predicted percentiles $u_i$ of the observed zones (Eq.~\ref{eq:pit}; black) against the uniform distribution expected if the model is correct (diagonal); the bands are the $68$ and $95$ per cent ranges of this cumulative distribution for 45 values drawn from the uniform distribution, computed separately at each $u$ from the binomial distribution of the number of values below $u$. The observed zones are a typical draw from the model ($p_\mathrm{AD}=0.32$), with a slight excess in the lower part of their predicted distributions.
    }
        \label{fig:likelihood}
\end{figure*}

To quantify the agreement seen in Figs.~\ref{fig:rp_vs_m1450} and \ref{fig:rp_hist_lbins}, we ask whether the 45 observed zones could have been drawn from the model. Rather than binning in luminosity, we compare each observed quasar with the model at its own luminosity, in three steps. We first estimate the distribution of zone sizes that the model predicts for each observed quasar; we then locate each observed zone within its predicted distribution; and we finally ask whether these locations are distributed as expected if the model is correct.

For a quasar with the luminosity and redshift error of observed quasar $i$, the model predicts a distribution of zone sizes, $p_i(\Rp)$. To obtain it, we turn the $5720$
model sightlines (Sec.~\ref{sec:mock_sample}) into a continuous distribution of $\Rp$ at any luminosity, $P(\Rp\,|\,\Mfz)$, which we estimate with a normalizing flow \citep{papamakarios2017, durkan2019}. In short, a normalizing flow is a density estimator that maps a Gaussian onto the distribution of the model zones through a learned, invertible transformation whose parameters depend on $\Mfz$. It imposes no functional form either on the distribution of $\Rp$ at fixed luminosity or on how that distribution changes with luminosity, and it is trained entirely on the model and not on the data. We give more details on the construction and validation of the normalizing flow in Appendix~\ref{app:statistics}. The distribution predicted for quasar $i$, $p_i$, is then the density of the flow at its luminosity, $P(\Rp\,|\,M_{1450,i})$, convolved with a Gaussian whose width is the $\Rp$ uncertainty set by its redshift error (Appendix~\ref{app:selection}).

We then locate each observed zone within its predicted distribution through its percentile,
\begin{equation}
u_i=F_i(R_{\mathrm{p},i})=\int_0^{R_{\mathrm{p},i}}p_i(\Rp)\,\mathrm{d}\Rp,
\label{eq:pit}
\end{equation}
the fraction of the zones predicted for quasar $i$ that are smaller than the observed one, where $F_i$ is the cumulative distribution of $p_i$. A value of $u_i$ close to zero means that the observed zone is smaller than almost all those that the model predicts for this quasar, and a value close to unity means that it is larger. If the model is correct, i.e.\ if each observed zone is a random draw from its $p_i$, the $45$ values of $u_i$ are distributed uniformly between 0 and 1. This holds whatever the shape of $p_i$, which differs from quasar to quasar, so the percentiles of all the observed quasars can be compared with a single reference distribution, the uniform one.

To ask whether the $u_i$ are distributed uniformly, we use the Anderson--Darling statistic \citep{anderson1952, anderson1954}, which measures the difference between the empirical cumulative distribution of the $u_i$, $F_n(u)$, and the uniform one expected if the model is correct,
\begin{equation}
A^2 = n\int_0^1 \frac{\left[F_n(u)-u\right]^2}{u\,(1-u)}\,\mathrm{d}u ,
\label{eq:a2}
\end{equation}
where $n=45$. In practice we evaluate it with the $u_i$ sorted in increasing order, $u_{(1)}\le\dots\le u_{(n)}$, as
\begin{equation}
A^2=-n-\frac{1}{n}\sum_{k=1}^{n}(2k-1)\left[\ln u_{(k)}+\ln\left(1-u_{(n+1-k)}\right)\right].
\label{eq:a2_sorted}
\end{equation}
Because the $u_i$ of a correct model are always uniform, the values of $A^2$ expected by chance depend only on the number of quasars and are the same for every model. We compute this reference distribution once, by evaluating Eq.~\ref{eq:a2_sorted} for $B=2\times10^{5}$ sets of $n$ values drawn from the uniform distribution. The Anderson--Darling $p$-value, $p_\mathrm{AD}$, is the fraction of these sets whose $A^2$ is at least as large as that of the observed sample, $A^2_\mathrm{obs}$. It is the probability that a sample drawn from the model departs from it by chance at least as much as the observed one does, so a small $p_\mathrm{AD}$ indicates a poor fit.

We complement $A^2$ with the log-likelihood of the observed sample,
\begin{equation}
\ln L=\sum_{i=1}^{n}\ln p_i(R_{\mathrm{p},i}),
\label{eq:lnL}
\end{equation}
which is also the basis of the inference of Sec.~\ref{sec:ladder}. Unlike the reference distribution of $A^2$, that of $\ln L$ depends on the model, so we obtain it from mock surveys. We draw $20\,000$ of them from the model, each with one zone per observed quasar drawn from its $p_i$, so that every mock survey has the size, luminosities and redshift errors of the observed sample, and compare the $\ln L$ of the data with those of the mock surveys.

Figure~\ref{fig:likelihood} shows the outcome of this comparison. Its left panel compares the distribution of the 45 observed zones with those of the mock surveys, and its right panel compares the cumulative distribution of the $u_i$ with the uniform one, the difference that $A^2$ measures (Eq.~\ref{eq:a2}). In both panels, the data stay within the $95$ per cent ranges expected from the model. The Anderson--Darling statistic is $A^2=1.07$, with $p_\mathrm{AD}=0.32$, and the log-likelihood of the data is typical of the mock surveys, $18$ per cent of which have a lower one. The observed zones are therefore consistent with being drawn from BAQARO-DRW.

\begin{figure*}
	\includegraphics[width=\textwidth]{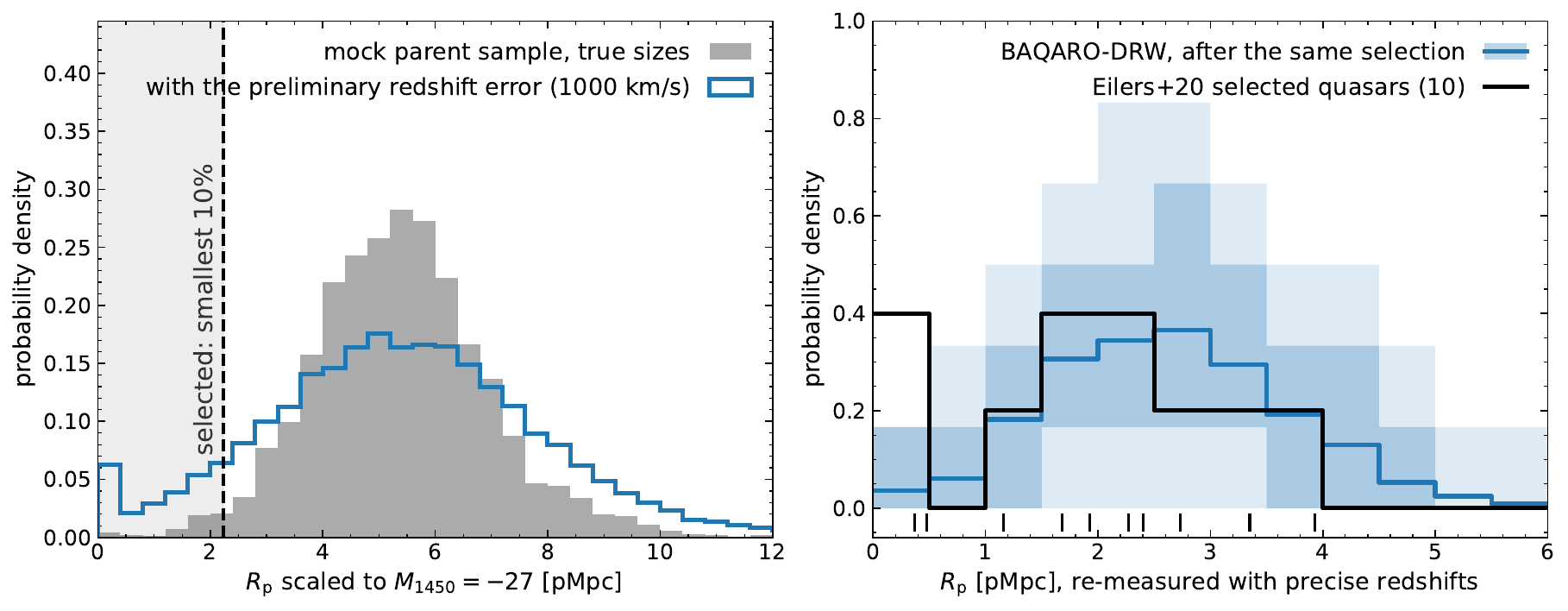}
    \caption{The \citet{Eilers2020} selection of small-zone candidates, applied to the model quasars. \emph{Left:} the zone sizes of a mock parent sample of 122 quasars drawn from the model, scaled to $\Mfz=-27$, as they truly are (grey) and as measured with a $1000\,\kms$ error on the preliminary Ly$\alpha$ redshifts (blue); the dashed line is the cut that keeps the smallest 10 per cent. \emph{Right:} the distribution of the true $\Rp$ of the selected objects: the mean (line) and the ranges enclosing $68$ and $95$ per cent (bands) of $3000$ realizations of the parent sample, in $0.5\pMpc$ bins, against the 10 \citet{Eilers2020} objects in which no absorber has been identified in the zone region (black, with a tick for each object). After the selection, BAQARO-DRW is broadly compatible with the \citet{Eilers2020} objects ($p_\mathrm{AD}=0.11$), although some tension remains for the two smallest zones, below $0.5\pMpc$.}
        \label{fig:eilers_selection}
\end{figure*}

Both panels of Fig.~\ref{fig:likelihood} nevertheless show the residual tension found in Sec.~\ref{sec:distribution}: the observed zones are slightly smaller than predicted. In the left panel, the largest excess of observed zones is in the bin at $0.5$--$1\pMpc$, which holds four observed zones against $1.7$ expected. In the right panel, the cumulative distribution of the $u_i$ runs above the diagonal over most of its range, i.e.\ more observed zones than expected lie in the lower part of their predicted distributions. The three least likely objects are indeed the bright quasars with small zones identified in Sec.~\ref{sec:distribution}: J1335$+$3533 ($\Rp=0.70\pMpc$, $u_i=0.001$), PSO~J183$-$12 ($1.53\pMpc$, $0.003$) and PSO~J108$+$08 ($2.51\pMpc$, $0.012$). These few small zones around bright quasars are therefore not fully reproduced, but they are too few to make the observed sample as a whole inconsistent with the predictions.
SDSS~J0100$+$2802, which we left out of the analysis sample (Sec.~\ref{sec:distribution}), would also be among the least likely objects: its zone lies at $u_i=0.010$ of the distribution predicted at its luminosity, and including it in the goodness-of-fit test would lower $p_\mathrm{AD}$ from $0.32$ to $0.16$. The fit remains acceptable even with this object, which would add to the excess of small zones around the most luminous quasars.

Finally, our fiducial runs assume that the IGM at $z_\mathrm{target}$ is fully reionized, whereas observations still allow residual neutral patches. A nearly model-independent limit on the fraction of the volume they fill, $\xHI$, comes from the dark pixels of the Lyman-series forests. A pixel of the forest that transmits flux must lie in ionized gas, whereas a dark pixel may lie in either neutral or ionized gas, so the fraction of dark pixels is an upper limit on the volume-averaged neutral fraction \citep{mcgreer2015, davies2026}. In the redshift bin $5.95<z<6.15$, which contains $z_\mathrm{target}$, the dark pixels of the Ly$\beta$ and Ly$\gamma$ forests limit it to $\xHI\le0.29$ at $1\sigma$ and $\le0.40$ at $2\sigma$ \citep{davies2026}. We therefore rerun the fiducial model with patchy neutral gas at $\xHI=0.20$ and $0.40$, the latter at the $2\sigma$ limit (Appendix~\ref{app:xhi}). Neutral patches truncate some zones rather than shifting the whole distribution: at $\xHI=0.20$, $58$ per cent of the sightlines are unchanged and only $6$ per cent are shortened by more than $1\pMpc$, and at $\xHI=0.40$, $29$ and $13$ per cent. Because the tension lies in a few small zones, these truncations bring the model closer to the data, lowering the predicted median from $4.14\pMpc$ at $\xHI=0$ to $3.96$ and $3.74\pMpc$ at $\xHI=0.20$ and $0.40$, respectively, and raising $p_\mathrm{AD}$ to $0.87$ and $0.78$. We do not use this as evidence for a non-reionized IGM. Rather, it shows that the excess of small observed zones is partly degenerate with a residual neutral fraction, and that even the largest neutral fraction the forests allow does not change the conclusions of this section.

\subsection{The young-quasar sample of \texorpdfstring{\citet{Eilers2020}}{Eilers et al. (2020)}} \label{sec:eilers}

The comparison of Sec.~\ref{sec:likelihood} leaves out the 13 quasars of \citet{Eilers2020}, which were selected for their small zones and therefore cannot be compared with the model directly. Their zones, among the smallest measured, have been read as direct evidence for young quasars. Here we ask whether BAQARO-DRW reproduces them once their selection is applied to it.

\citet{Eilers2020} first measured the zones of a parent sample of 122 quasars at $5.6<z<6.5$ on the spectra then available, mostly low signal-to-noise optical discovery spectra, in which the redshift is estimated from the Ly$\alpha$ line alone, usually by fitting a quasar template to the region around it \citep[e.g.,][]{banados2016, Mazzucchelli2017}.
Such redshifts are uncertain by $\approx1000\,\kms$ \citep{eilers2017, Eilers2020}, i.e.\ $\approx1.4\pMpc$ in $\Rp$ at $z_\mathrm{target}$; we refer to the zones measured with them as the preliminary zone sizes. To compare quasars of different luminosities, \citet{Eilers2020} scaled each preliminary zone to $\Mfz=-27$ with the luminosity dependence of \citet{eilers2017},
\begin{equation}
R_\mathrm{p,corr}=\Rp\,10^{0.4(27+\Mfz)/2.35},
\label{eq:rpcorr}
\end{equation}
and re-observed the 10 per cent of the parent sample with the smallest $R_\mathrm{p,corr}$, i.e.\ 12 quasars, all with $R_\mathrm{p,corr}<2\pMpc$, to obtain [\ion{C}{ii}] or CO redshifts and re-measure their zones; to these they added one earlier small-zone candidate, CFHQS~J2229$+$1457. The 13 published zones are therefore precise measurements of objects selected on imprecise ones, and such a selection favours objects whose preliminary zones were underestimated by chance. Their own data show this: once re-measured, only seven of the 13 still have $R_\mathrm{p,corr}<2\pMpc$.

Three of these 13 zones, however, are truncated by an intervening absorber \citep{onorato2025}, which likely explains why they are so small: simulations predict that such absorbers truncate the zones of $1$--$2$ per cent of quasars to below $1\pMpc$, however long the quasars have been shining \citep{chen_gnedin2021}. Absorber-truncated zones cannot be compared with our model, because the simulation skewers we use contain no Lyman-limit or damped Ly$\alpha$ systems. We therefore compare the model only with the ten objects in which no absorber has been identified in the zone region.

We attempt to recreate the same \citet{Eilers2020} selection on the model sightlines. The parent sample cannot be reproduced exactly: \citet{Eilers2020} do not tabulate their 122 quasars or their preliminary zone sizes, and their spectra come from a variety of telescopes and instruments, with different wavelength coverage, resolution and signal-to-noise ratio. We therefore make the simplest choice and draw the parent sample from the model quasars with $-27.2<\Mfz<-24.6$, the luminosity range of the \citet{Eilers2020} objects we compare with; $362$ quasars of the mock sample (Sec.~\ref{sec:mock_sample}) lie in this range. We emphasize that our reconstruction is a simple attempt to mimic the selection of \citet{Eilers2020} rather than a rigorous forward model of it. The choice of parent sample is nevertheless supported by the outcome: after the selection described below, the selected model quasars have nearly the same luminosities as the observed ones (median $\Mfz=-26.06$ against $-26.22$).

We draw $3000$ mock parent samples, each made of 122 quasars chosen at random, with replacement, from those in this luminosity range. To every sightline of a parent sample we add a Gaussian redshift error of $1000\,\kms$, which represents the uncertainty of the Ly$\alpha$ redshifts, scale its zone to $\Mfz=-27$ with Eq.~\ref{eq:rpcorr},
and keep the 10 per cent with the smallest scaled zones (Fig.~\ref{fig:eilers_selection}, left). An error of $1000\,\kms$ reproduces how much the re-measurement enlarged the zones of \citet{Eilers2020}: the five quasars whose zones grew substantially once their redshifts were measured precisely had their redshifts revised by $730$--$2160\,\kms$ (median $1390\,\kms$), close to the corrections of the selected model sightlines whose redshifts are off by more than $500\,\kms$, $880$--$2090\,\kms$ ($16$--$84$ per cent range; median $1420\,\kms$).

We compare the true $\Rp$ of the selected sightlines, i.e.\ their zones without the redshift error, which correspond to the re-measured zones, with the ten observed \citet{Eilers2020} zones (Fig.~\ref{fig:eilers_selection}, right). The selection shrinks the zones of the model quasars substantially: the selected sightlines have a median zone of $2.56\pMpc$ ($16$--$84$ per cent range $1.60$--$3.72\pMpc$), against $4.06\pMpc$ in the parent samples. This broadly matches the distribution of the \citet{Eilers2020} zones, which shows that the model can produce such small zones. The observed median, $2.10\pMpc$, is however slightly smaller than the model's. The difference comes mostly from two of the ten objects, whose zones are extremely small, below $0.5\pMpc$. The model rarely produces zones this small: only $4.9$ per cent of the selected sightlines lie even below $1\pMpc$.

We quantify this model-data comparison with the Anderson--Darling statistic, as in Sec.~\ref{sec:likelihood}. The only difference is the distribution against which each observed zone is compared. Its percentile $u_i$ is now the fraction of the selected model zones, pooled over all the mock parent samples, that are smaller than it, rather than the fraction of the zones predicted at its own luminosity. The reference distribution of $A^2$ is built from sets of ten zones drawn at random from the same selected model zones. This gives $A^2=1.81$ and $p_\mathrm{AD}=0.11$, which supports the agreement found above. The tension in the smallest zones is therefore not statistically significant with only ten objects: larger samples of small-zone quasars are needed to tell whether it is real.

Selecting the BAQARO-DRW quasars with the smallest noisily measured zones therefore yields zones mostly compatible with the observed ones, even though no model quasar turns on recently for the first time: every BH accretes throughout its history, and only its luminosity varies, by up to orders of magnitude within a few Myr (Sec.~\ref{sec:single_lc}). The selected zones are small either because the luminosity rose within the last few $\teq$, during which the BH mass hardly changed, or because of density fluctuations along the sightline. The short lifetimes inferred from such zones therefore measure, at most, the time since the last rise of a fluctuating accretion rate, not the time over which the BH has been growing. We return to these implications in Sec.~\ref{sec:lifetimes}.

\section{Constraining the coherence time with proximity zones} \label{sec:ladder}

Section~\ref{sec:results} compares the observed zones with light curves from BAQARO-DRW, whose coherence time was fixed by the population statistics of \citetalias{baqaro1} without any input from proximity zones, and finds the two consistent. In this section, we ask which coherence times the proximity zones themselves allow. We generate light curves that differ only in their coherence time (Sec.~\ref{sec:ladder_design}), compare the zones they produce with the observed ones (Sec.~\ref{sec:ladder_data}), and infer the range of coherence times that the observed zones constrain (Sec.~\ref{sec:ladder_posterior}).

\subsection{Building light curves with different coherence times} \label{sec:ladder_design}

To study the effect of the coherence time, we perform the following experiment. We take the $572$ BAQARO-DRW quasars compared with the data in Sec.~\ref{sec:results} and, for each of them, regenerate the accretion rate as a DRW in $\log_{10}\eta_\mathrm{acc}$ (Sec.~\ref{sec:drw}) with six damping times, $\tauD=0.01$, $0.1$, $0.47$ (the fiducial value), $1$, $10$ and $100\,$Myr, all with the same stationary scatter $\sigma_\mathrm{acc}$ and the same mean $\mu$ as in the fiducial model. Every light curve ends at the accretion rate of the quasar at the observation epoch, and the walk is generated backwards in time from that point with one sequence of random numbers shared by the six damping times, so that the six light curves of a quasar differ only through $\tauD$. The luminosity history $L_\mathrm{bol}(t)$ follows from $\eta_\mathrm{acc}(t)$ and the BH mass history described below, so the six light curves end at the same observed luminosity by construction.

We do not evolve the BH masses self-consistently with the new accretion rates. Doing so would change the scatter in BH mass (which depends on the coherence time; Appendix~\ref{app:tau}) and hence the BH and quasar populations, which would then no longer match the observations that constrain $\tauc$ in \citetalias{baqaro1}. Keeping the masses fixed introduces an inconsistency: the accretion implied by each new light curve no longer integrates to the mass growth of its BH. Our goal, however, is not to develop a fully self-consistent model of BH growth and light-curve evolution for every $\tauD$, but to answer a more direct question: given a realistic population of BHs and quasars, how much information do proximity zones carry on the structure of their light curves? A fully consistent model, combining the constraints of \citetalias{baqaro1} with those of proximity zones, is left to future work (see also Sec.~\ref{sec:lifetimes}); this simple experiment already tells us which light-curve structures the proximity zones favour.

We also smooth the BH mass histories. Taken directly from BAQARO-DRW, they carry the imprint of the fiducial accretion-rate fluctuations, which would then appear in every set of light curves. We therefore interpolate $\log M_\mathrm{BH}$ between the snapshots of the merger tree, which are separated by much longer intervals than the fiducial $\tauD$, so that no set of light curves inherits the fiducial $\tauD$ through the mass growth. The fiducial set, with $\tauD=0.47\,$Myr, thus differs from the light curves of Sec.~\ref{sec:results} only through the regenerated accretion rate and the smoothed masses. We have checked that the two sets give essentially the same distribution of zone sizes.

\begin{figure*}
	\includegraphics[width=\textwidth]{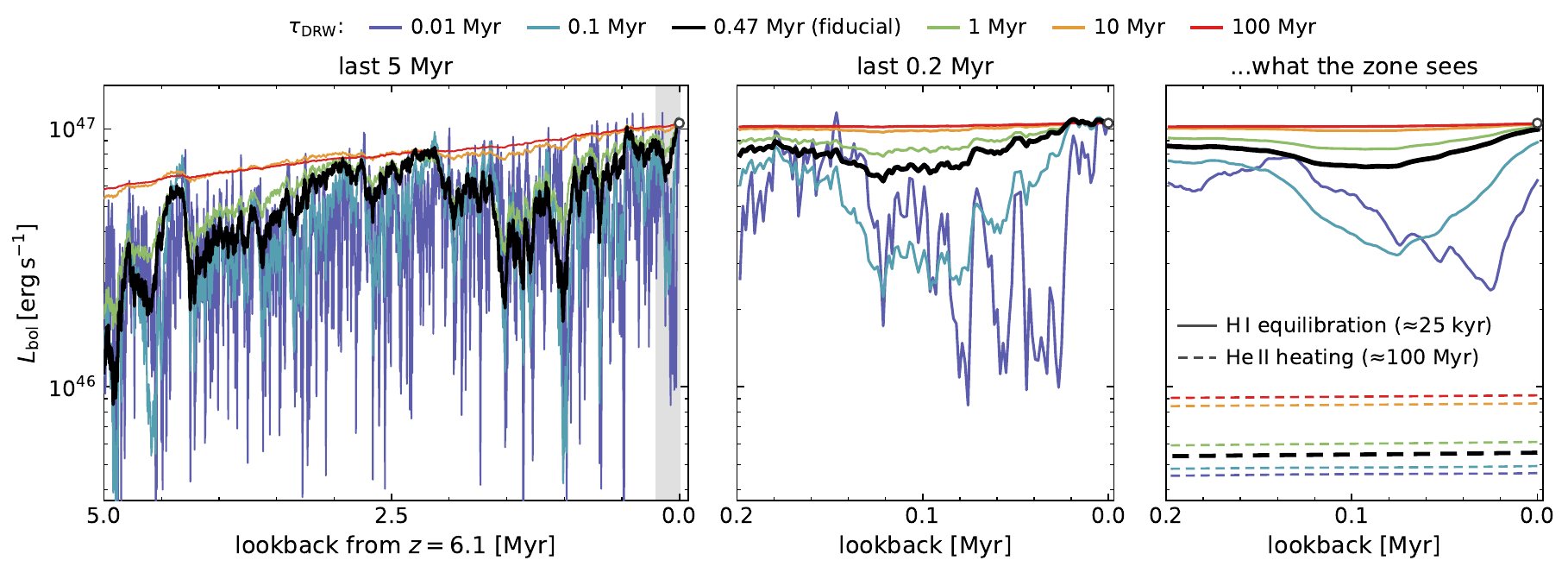}
    \caption{Light curves of one model quasar ($\log_{10}(L_\mathrm{bol}/\ergs)=47.02$ at observation, $\Mfz\approx-26.6$) for six damping times of the accretion rate, from $\tauD=0.01$ to $100\,$Myr; black is the fiducial $\tauD=0.47\,$Myr. All six share the smoothed BH mass history of the fiducial model and end at the same observed luminosity (open circle). The quasar is a typical one: its luminosity and the contrast between its six light curves are close to the medians of the sample, and, like most luminosity-selected quasars, it is observed near the peak of its recent light curve. \emph{Left:} the last $5\,$Myr. \emph{Middle:} the last $0.2\,$Myr, the shaded window in the left panel. \emph{Right:} what the zone sees in the same window, through its two channels (Sec.~\ref{sec:what_rp_measures}). Both average the past luminosity with an exponential weight: solid curves with an e-folding time of $25\,$kyr, the hydrogen equilibration time at the zone edge (Eq.~\ref{eq:teq}), and dashed curves with an e-folding time of $100\,$Myr, a simple count of the ionizing photons emitted over the long times to which helium heating is sensitive. The hydrogen curves differ strongly between the light curves and, for the shortest $\tauD$, lie well below the observed luminosity. The helium curves lie far below it for every $\tauD$, since the quasar is observed far above its long-term output, and are nearly the same for every $\tauD\le1\,$Myr, rising only for the slowly varying light curves.}
        \label{fig:tau_ladder_lightcurves}
\end{figure*}

With these mass histories, the six sets of light curves share the BHs and the observed quasars of the fiducial model, and differ only in the luminosity history of each quasar.
Figure~\ref{fig:tau_ladder_lightcurves} shows the six light curves of one of the 572 quasars. With $\tauD=0.01\,$Myr the luminosity varies by a factor of several within the last $0.1\,$Myr before the observation, and by more than an order of magnitude over the last $2\,$Myr. With $\tauD\ge10\,$Myr it stays within $\approx30$ per cent of the observed value over the last $2\,$Myr, and is still about half of it $5\,$Myr before the observation. In each case, the luminosity changes appreciably only on timescales of order $\tauD$. We run each set of light curves through the same radiative transfer as the fiducial model, along the same ten sightlines of each quasar (Sec.~\ref{sec:rt_setup}), so that any difference in $\Rp$ between the sets comes from the light curves alone.

\subsection{Comparison with the observed zones} \label{sec:ladder_data}

\begin{figure}
	\includegraphics[width=\columnwidth]{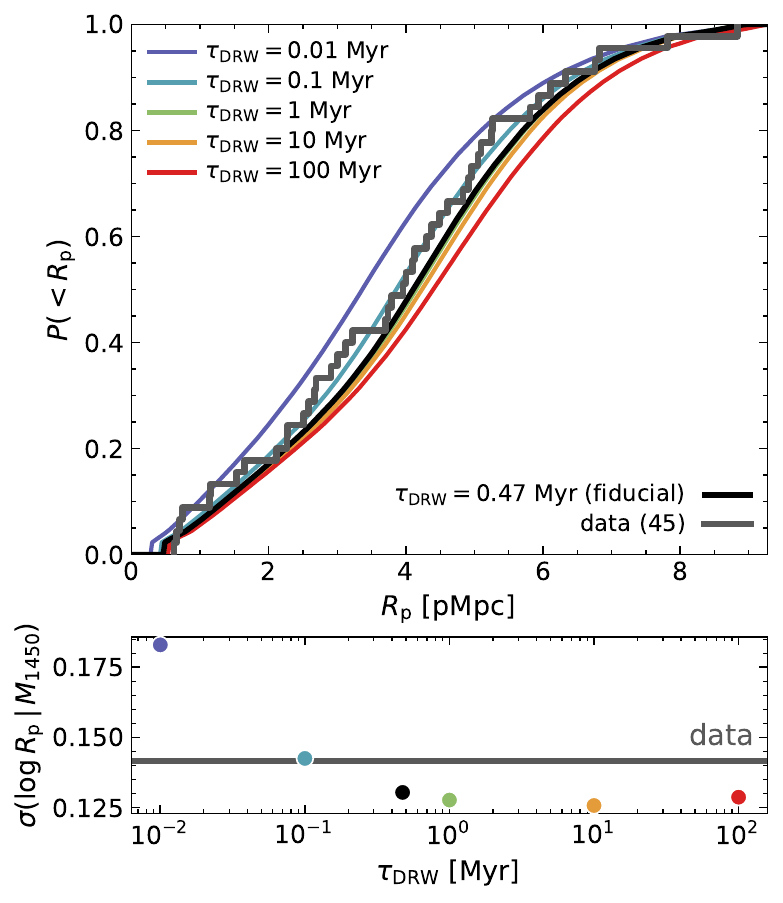}
    \caption{Light curves with different coherence times against the observed proximity zones. \emph{Top:} the predicted cumulative distribution of $\Rp$ for a survey of the 45 observed quasars, at their luminosities and redshift errors (the median over mock surveys), for the six values of $\tauD$ of Fig.~\ref{fig:tau_ladder_lightcurves} (same colours; black is the fiducial), against the observed distribution (grey steps). Slowly varying light curves make large zones and rapidly varying ones make small zones. \emph{Bottom:} the width of the distribution of $\log_{10}\Rp$ at fixed luminosity (shown as the median over mock surveys for each $\tauD$; Sec.~\ref{sec:ladder_data}), against the observed value (grey line). Rapidly varying light curves make the zones more diverse, but for $\tauD\gtrsim1\,$Myr, the width is set by the density field and no longer changes.}
        \label{fig:tau_vs_data}
\end{figure}

For each set of light curves, we predict the zone sizes of the 45 observed quasars, at their own luminosities and redshift errors, exactly as for the fiducial model in Sec.~\ref{sec:likelihood}. Figure~\ref{fig:tau_vs_data} shows the resulting cumulative distribution of $\Rp$ for each value of $\tauD$, together with the observed one; we show cumulative distributions rather than histograms because they separate the different values of $\tauD$ more clearly. The zones grow monotonically with $\tauD$: the predicted median rises from $3.41\pMpc$ at $\tauD=0.01\,$Myr to $4.46\pMpc$ at $100\,$Myr and crosses the observed $3.96\pMpc$ between $\tauD=0.1$ and $0.47\,$Myr ($3.91$ and $4.16\pMpc$). The lower panel shows the width of the distribution at fixed luminosity, which is hard to read from the cumulative distributions. We divide each zone by the median zone that the fiducial model predicts at its luminosity, which removes the part of the spread that comes only from the quasars having different luminosities, and take half the $16$--$84$ per cent range of the logarithm of this ratio over the quasars of a survey. The observed zones have a width of $0.142\,$dex. The model width falls from $0.18\,$dex at $\tauD=0.01\,$Myr to $0.14\,$dex at $0.1\,$Myr and $0.13\,$dex for longer $\tauD$.

This dependence on $\tauD$ is a \emph{memory effect}: the zone depends on how long the quasar has been near its observed luminosity. The light curves are correlated over a time set by $\tauD$ (Fig.~\ref{fig:tau_ladder_lightcurves}), so $\tauD$ determines how closely the luminosity of a quasar over the last few equilibration times, which the zone measures, follows its observed luminosity.
This history matters because of an Eddington bias: since the luminosity function is steep, the quasars observed at a given luminosity are mostly quasars of lower mean luminosity caught during an upward fluctuation, rather than quasars of higher mean luminosity caught during a downward one \citep[see also][]{zhou2024}.
The past luminosity of an observed quasar is therefore, on average, lower than its observed luminosity, and the more so the brighter the selection.
The damping time sets how recently the quasar left this fainter past: with a long $\tauD$ it has been near its observed luminosity for a long time, with a short one it arrived there only recently. The zone remembers this history through two channels: the photoionization equilibrium of hydrogen, which averages $L$ over the last few $\teq\approx25\,$kyr (Eq.~\ref{eq:teq};
Sec.~\ref{sec:single_lc}), and the photoheating of helium, which acts only once the \ion{He}{iii} ionization front has passed the edge of the zone. The \ion{He}{iii} front advances with the number of ionizing photons emitted over a much longer part of the history, and the gas it heats stays hotter, and hence more transparent, for $\approx100-150\,$Myr \citep{davies2020}.

The right panel of Fig.~\ref{fig:tau_ladder_lightcurves} shows what each channel sees for one quasar. The solid curves average its luminosity over the last $\teq$, as the hydrogen channel does, and the dashed curves over the last $\sim100\,$Myr, a simple measure of the photons that drive the helium heating channel (Sec.~\ref{sec:what_rp_measures}). Hydrogen separates the rapidly varying
light curves from one another, because within a few $\teq$ only those with the shortest $\tauD$ change appreciably. Helium separates only the slowly varying ones: the highly fluctuating light curves quickly regress to the mean history, and their last excursion is too brief to change appreciably the number of photons emitted over the long times to which helium is sensitive. Moreover, because every model shares the smoothed fiducial BH mass histories, all of them have, on average, the same duty cycle and ionizing photon budget (Sec.~\ref{sec:lifetimes}). For every $\tauD\le1\,$Myr the ionizing output over these long times is therefore close to this population average, and only the slowly changing light curves, whose excursions last a sizeable fraction of that memory, depart from it. We discuss both channels further in Sec.~\ref{sec:what_rp_measures}.

\subsection{The posterior distribution of the coherence time} \label{sec:ladder_posterior}

We now infer $\tauD$ from the likelihood of the observed zones under each model. For each of the six models, we estimate the distribution of zone sizes predicted for each observed quasar, $p_i(\Rp\,|\,\tauD)$, exactly as for the fiducial model in Sec.~\ref{sec:likelihood}, with a normalizing flow trained on the zones of that model alone (Appendix~\ref{app:statistics}). The log-likelihood of the observed sample under the model is then $\ln L(\tauD)=\sum_i\ln p_i(R_{\mathrm{p},i}\,|\,\tauD)$, the same quantity as in Eq.~\ref{eq:lnL}.

For computational reasons, we compute the likelihood only at the six values of $\tauD$ examined above. To approximate it in between, we interpolate each $p_i$ between the two neighbouring models, $a$ and $b$, linearly in $\log\tauD$, through its quantile function. Let $F_a$ and $F_b$ be the cumulative distributions of $p_i$ under the two models, so that $F_a^{-1}(q)$ is the zone size below which a fraction $q$ of the zones predicted by model $a$ lie. At a fraction $f$ of the way from $a$ to $b$ in $\log\tauD$, the zone at quantile $q$ is placed at $(1-f)\,F_a^{-1}(q)+f\,F_b^{-1}(q)$. The distribution of zone sizes thus moves smoothly from one model to the next: its median, its width and every other percentile lie between those of the two models. At the $\tauD$ of each model, the interpolation reproduces its likelihood exactly. With a prior flat in $\log\tauD$ over $0.01$--$100\,$Myr, the posterior is $p(\log\tauD\,|\,\mathrm{data})\propto\prod_i p_i(R_{\mathrm{p},i}\,|\,\tauD)$, normalized over that range.

\begin{figure}
	\includegraphics[width=\columnwidth]{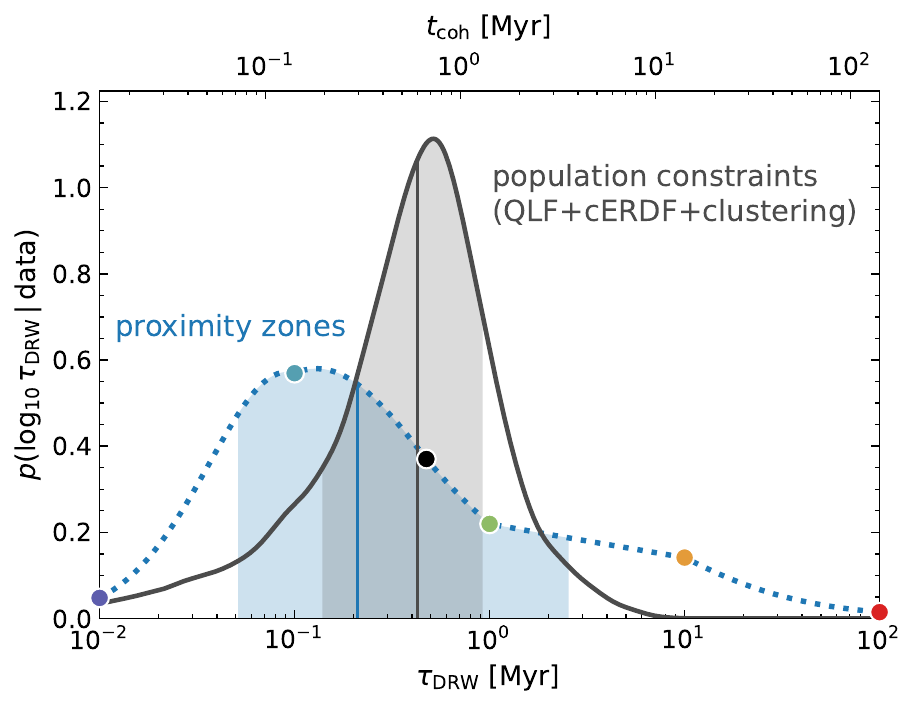}
    \caption{The coherence time constrained by the observed proximity zones. The blue dotted curve is the posterior density of the damping time $\tauD$ given the 45 observed zones, for a prior flat in $\log\tauD$ over $0.01$--$100\,$Myr, interpolated between the six models of Fig.~\ref{fig:tau_ladder_lightcurves} (circles, same colours; black is the fiducial). The grey curve is the constraint from the population statistics of \citetalias{baqaro1} (quasar luminosity function, conditional Eddington-ratio distribution and clustering), converted from $\tauc$ to $\tauD$. Shaded regions mark the $68$ per cent ranges and vertical lines the medians. The top axis gives the coherence time in the BAQARO convention (Eq.~\ref{eq:tau_rescale}): $\tauc=R(\sigma_\mathrm{acc})\,\tauD=1.41\,\tauD$ for $\sigma_\mathrm{acc}=0.50\,$dex (the value shared by the six models).}
        \label{fig:tau_pdf}
\end{figure}

Figure~\ref{fig:tau_pdf} shows the resulting posterior, which has a median of $\tauD=0.21\,$Myr, a $68$ per cent range of $0.05$--$2.5\,$Myr. The figure also shows the constraint that the population statistics of \citetalias{baqaro1} place on the same quantity. \citetalias{baqaro1} constrains the coherence time of BAQARO, $\tauc$, from its joint fit to the quasar luminosity function, the conditional Eddington-ratio distribution and the clustering. We convert each point of that posterior to $\tauD$ with Eq.~\ref{eq:tau_rescale}, using the value of $\sigma_\mathrm{acc}$ at the same point, since the conversion factor depends on it. The resulting distribution has a median of $\tauD=0.43\,$Myr, a $68$ per cent range of $0.14$--$0.93\,$Myr. The two constraints overlap: the $68$ per cent range of the population statistics lies within that of the proximity zones, which prefer values about half as long. In the BAQARO convention ($\tauc=1.41\,\tauD$), the proximity zones give $\tauc\approx0.3\,$Myr ($68$ per cent range $0.07$--$3.6\,$Myr), against $\approx0.6\,$Myr from the population statistics. Population statistics and proximity zones thus point to the same picture of stochastic BH growth, with accretion rates that stay coherent for $\sim0.1$--$1\,$Myr. Remarkably, the two methods reach this conclusion independently. The population statistics measure the scatter that stochastic accretion builds up in BH mass over a Hubble time: long coherence times produce too many massive BHs, and very short ones too few. The proximity zones measure the recent luminosity history of each quasar: long coherence times give zones that are too large, and very short ones zones that are too small and too diverse. Sections~\ref{sec:lifetimes} and \ref{sec:clocks} discuss what this implies for BH growth and for models of accretion variability.

\section{Discussion} \label{sec:discussion}

\subsection{What proximity zones measure} \label{sec:what_rp_measures}

The lightbulb interpretation of a proximity zone assumes that the quasar has radiated at its observed luminosity since it turned on, so that the only unknown is the elapsed time. Our runs let us ask what the zone measures once this assumption is dropped. The answer has two parts, because the zone responds to the light curve through two channels with very different memories.

The first channel is the photoionization equilibrium of hydrogen. In a highly ionized IGM the neutral fraction relaxes towards its equilibrium value, $x_\mathrm{HI}\propto\Gamma_\mathrm{HI}^{-1}T^{-0.7}$ \citep[the temperature dependence being that of the recombination coefficient; e.g.,][]{hui_gnedin1997}, on the timescale of Eq.~\ref{eq:teq}, $\teq\approx25\,$kyr. The zone therefore follows the luminosity with a lag of order $\teq$: it responds to the luminosity of roughly the last few $\teq$, and changes further in the past leave little trace in it.

The second channel is helium heating. The ultraviolet background at $z\approx6$ is too soft to doubly ionize helium, so the quasar drives a \ion{He}{iii} front into a \ion{He}{ii} IGM. The front advances with the number of ionizing photons the quasar has emitted, $R_\mathrm{He}\propto(\int\Nion\,\mathrm{d}t)^{1/3}$ \citep{davies2020}, and the gas it crosses is heated by $\sim10^{4}\,$K, which lowers the recombination rate, lowers the equilibrium neutral fraction and raises the transmission: the thermal proximity effect \citep{miralda_rees1994, meiksin2010, bolton2010, bolton2012, khrykin2017}. The heating is also enhanced by the hardening of the spectrum: absorption closer to the quasar removes the softer photons, so that those reaching the front deposit more energy per ionization \citep{abel_haehnelt1999}. Helium acts on the zone only once the front has passed its edge. The hotter gas there then transmits more flux, and the edge moves outward until the neutral fraction settles at its new, lower equilibrium value. The heated gas cools only slowly afterwards, with an e-folding time of $\approx150\,$Myr in our runs, so the effect fades gradually.

To illustrate how the two channels respond to a variable light curve, we describe each with a simple physical toy model. For hydrogen, we use the exponential kernel of Sec.~\ref{sec:single_lc}, which averages $L$ over the last $\teq$ (Eq.~\ref{eq:lc_response}); for helium heating, an analogous kernel that averages $L$ over a much longer time,
\begin{equation}
\langle L\rangle_{t_\mathrm{He}}(t)=\int_0^\infty L(t-s)\,\mathrm{e}^{-s/t_\mathrm{He}}\,\frac{\mathrm{d}s}{t_\mathrm{He}},
\label{eq:he_response}
\end{equation}
with $t_\mathrm{He}=100\,$Myr as a representative value. The right panel of Fig.~\ref{fig:tau_ladder_lightcurves} shows both kernels applied to the light curves of one quasar. We emphasize that our results rest on the radiative transfer runs of Sec.~\ref{sec:ladder_data}, not on these kernels, which are simple toy models used only to interpret those runs. We defer to a future publication a more rigorous study of how well these kernels describe the evolution of proximity zones, and of how they can be used to predict the zones produced by any stochastic light curve.

For an observed quasar, the past luminosity that both channels look back at is usually fainter than the present: because of the Eddington bias described in Sec.~\ref{sec:ladder_data}, a quasar is typically observed during an upward excursion of its luminosity. The coherence time sets how long ago this excursion began, and so how much of it each channel sees. If $\tauD$ is much longer than $\teq$, the quasar has been near its observed luminosity throughout the last few $\teq$, and the hydrogen channel sees the full observed luminosity. If $\tauD$ is comparable to or shorter than $\teq$, part of the brightening happened within the last few $\teq$, and the zone still reflects some of the fainter past, as the solid curves in the right panel of Fig.~\ref{fig:tau_ladder_lightcurves} show. The helium channel counts photons over $\sim t_\mathrm{He}$, so the coherence time matters for it only when the excursion lasts a sizeable fraction of that time: over the last $\approx150\,$Myr, the selected quasars have emitted the equivalent of $\approx20\,$Myr at their observed output for every $\tauD\le1\,$Myr, and about twice as much for $\tauD=100\,$Myr.

Together, the two channels shape the distribution of $\Rp$ at fixed luminosity, changing both its median and its width, as the two panels of Fig.~\ref{fig:tau_vs_data} show. Compared with the observed zones (Sec.~\ref{sec:ladder}), these predictions bound the variability of the light curve from both sides. Light curves that lose memory of their luminosity faster than the gas equilibrates ($\tauD\lesssim0.01\,$Myr, shorter than $\teq\approx25\,$kyr) give zones that are too small and too diverse. Light curves with almost no variability below $\sim10\,$Myr ($\tauD\gtrsim10\,$Myr) keep the selected quasars near their observed luminosity for a long time, and give zones that are too large and too uniform. The data favour the range in between, $\tauD\approx0.1$--$1\,$Myr, in which the hydrogen channel still sees part of the recent brightening, and the helium channel responds to the average output of the quasar rather than to a long recent excursion.

\subsection{Implications for lifetimes, duty cycles and black hole growth} \label{sec:lifetimes}

\begin{figure*}
	\includegraphics[width=\textwidth]{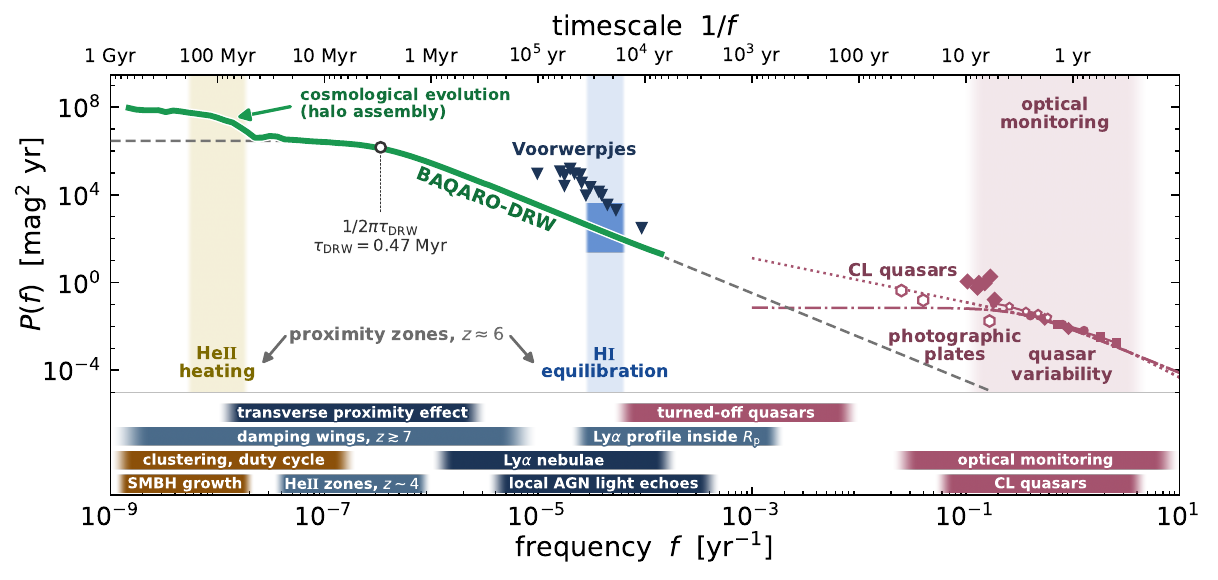}
    \caption{The power spectrum of quasar variability in magnitudes (i.e.\ of $\log L$), from days to a Hubble time, and the timescales on which it can be constrained. The green curve is the power spectrum measured for the fiducial BAQARO-DRW quasars over their full histories, down to $z_\mathrm{target}=6.1$. The grey dashed curve shows the theoretical DRW from which they are drawn ($\sigma=0.50\,$dex, $\tauD=0.47\,$Myr; the circle marks its bending point, $f=1/2\pi\tauD$). The model spectrum rises above the theoretical DRW curve at periods $\gtrsim50$--$100\,$Myr, where the accretion-rate distribution evolves with the assembly of the host halo (labelled ``cosmological evolution''). The blue and yellow bands show the two channels through which $z\approx6$ proximity zones depend on the light curve: hydrogen equilibration, $\teq\sim1/\Gamma_\mathrm{HI}$ at the zone edge ($15$--$37\,$kyr; Eq.~\ref{eq:teq}), and helium photoheating, the thermal proximity effect \citep[$50$--$200\,$Myr;][]{davies2020}. The darker box spans the power that light curves with $\tauD$ in the $68$ per cent range of the posterior ($0.05$--$2.5\,$Myr; Sec.~\ref{sec:ladder_posterior}) place in the hydrogen band. The helium band marks sensitivity only. The other symbols and curves are measurements for observed quasars in the low-$z$ Universe: the ensemble power spectrum of Stripe-82 quasars at rest-frame $2600\,$\AA\ \citep[small symbols joined by lines, one per survey;][]{petrecca2026}, with its best-fitting bending power law (dotted) and DRW (dash-dotted); the variability of quasars between the plates of the Palomar Observatory Sky Survey (POSS) and SDSS, $6$--$40\,$yr apart \citep[open hexagons;][]{devries2005, sesar2006}; and changing-look (CL) quasars \citep[large diamonds;][]{sartori2018} and Voorwerpjes \citep[downward triangles;][]{lintott2009, schawinski2010, keel2012, keel2017}, single objects selected for large changes, whose lags are upper and lower limits respectively. Measurements given as a structure function $\mathrm{SF}(\Delta t)$ are placed at $f=1/\Delta t$ with $P=\mathrm{SF}^{2}\Delta t/(2\pi^{2})$. The bars along the bottom mark order-of-magnitude windows reached by other observables, discussed in the text.}
        \label{fig:psd_timescales}
\end{figure*}

Since the first measurements of proximity zones at $z\gtrsim6$, the inferred quasar lifetimes have been consistently short. Individual quasars with the smallest zones imply $\tQ\lesssim10^{5}\,$yr \citep{eilers2017, Eilers2018b, eilers2021}, and analyses of larger samples, from the composite proximity-zone profile of 15 quasars to stacked damping wings, find typical lifetimes of only $\tQ\lesssim10^{6}$--$10^{7}\,$yr \citep{morey2021, Durovcikova2024}. The IGM damping wings of two quasars at $z\approx7.5$ imply $\tQ\approx10^{4}$ and $4\times10^{5}\,$yr \citep{kist2026}, and \ion{He}{ii} proximity zones at $z\approx3$--$4$ a lognormal lifetime distribution centred on $\approx1.7\,$Myr \citep{khrykin2021}.
Several of these studies have pointed out that such lifetimes are hard to reconcile with the standard picture of BH growth, at least in the context of lightbulb models, in which a quasar has shone at its observed luminosity ever since it turned on. In that picture, a BH accreting at the Eddington limit with a radiative efficiency of $0.1$ grows by one e-folding every Salpeter time, $\approx45\,$Myr \citep{salpeter1964}, so even the last decade in mass of a $10^{9}\,\msun$ BH takes $\approx100\,$Myr to assemble, all of it spent as a bright quasar:
one to three orders of magnitude longer than the measured lifetimes.

The clustering of quasars provides an independent constraint: it measures the mass of the haloes that host them, and comparing the number density of quasars with that of these haloes gives the fraction of haloes that host an active quasar, the duty cycle \citep{haiman_hui2001, martini2001}. Recent clustering measurements at the same redshifts have sharpened the tension: they imply duty cycles of order one per cent or less for luminous quasars \citep{eilers2024, pizzati2024b, huang2026, aspire_wang2026, schindler2026}, and hence a cumulative luminous time of a few Myr, far shorter than the growth requires. Two solutions have been proposed to reconcile the short lifetimes and duty cycles with the growth of the BHs, both of which let the BH grow without being seen \citep{Davies2019b}: either most of the growth is obscured \citep{Vito18, Ni2020, Gilli2022, satyavolu2023}, or it proceeds at low radiative efficiency -- as expected for super-critical accretion \citep{abramowicz1988, madau2014} -- so that rapid growth produces little light \citep{volonteri2015, inayoshi2016, lupi2024, trinca2024}.

BAQARO offers a self-consistent solution to this tension \citepalias{baqaro1}. It models the growth of a cosmological population of BHs empirically, and lets the coupling between BH growth and halo assembly vary stochastically. With this freedom, BAQARO naturally finds that early BHs grow in brief bursts of super-critical accretion, drawn from a broad accretion-rate distribution.
Three features of this growth keep the luminous phases short.
First, the bursts grow the BH so quickly that, not long before it is observed, it was too small to shine as brightly as it does now. Second, the accretion rate fluctuates rapidly, so that even at its present mass the BH is bright only intermittently. Third, the bursts are radiatively inefficient, so that rapid growth does not produce a correspondingly large luminosity.\footnote{BAQARO assumes that the radiative efficiency drops at super-critical accretion rates, following the slim-disc parametrization of \citet{madau2014}.} A BH can thus reach $\sim10^{9}\,\msun$ by $z\approx6$ while spending only a small fraction of its life as a bright quasar.
In \citetalias{baqaro1} we found that these bursts fully account for the low duty cycles: above $L_\mathrm{bol}=10^{46.5}\,\ergs$ (the luminosity of the quasars whose clustering was measured in the ASPIRE survey; \citealt{huang2026}), a quasar at $z_\mathrm{target}$ has shone for a median of $\approx1$ per cent of the Hubble time (Fig.~\ref{fig:lc_lifetime}), in agreement with the clustering measurements.

In this work, we have shown that the same bursts also resolve the proximity-zone side of the tension. Once the BAQARO growth histories are given light curves with a DRW structure, the bursts that build the BHs produce the observed distribution of zone sizes at $z\approx6$ (Secs.~\ref{sec:results} and \ref{sec:ladder}). Importantly, in our model the proximity zones do not measure the total time that a quasar has spent shining brightly, which is what the duty cycle from clustering measures. The two are equivalent only in the lightbulb model \citep{martini2001, haiman_hui2001}, where a single continuous episode makes the duty cycle simply the lifetime divided by the Hubble time. In a stochastic light curve they are different summaries of one history: the duty cycle counts the time spent above the luminosity threshold over the whole history, whereas the proximity zone responds -- through the two channels of Sec.~\ref{sec:what_rp_measures} -- to the luminosity of the last few $\teq$ (hydrogen equilibration) and to the long-term photon budget (helium heating). Because the zone mixes these two channels, the lifetimes inferred from it with a lightbulb model have no simple meaning for a stochastic light curve. For the quasars with $\tQ\lesssim10^{4}\,$yr of \citet{eilers2021}, the hydrogen channel likely dominates: they were probably observed shortly after a rise in luminosity, so that their zones still reflect their fainter recent past (Sec.~\ref{sec:eilers}). The lifetimes of the bulk of the population (e.g., $\log_{10}(\tQ/\mathrm{yr})=5.7^{+0.5}_{-0.3}$ from the composite profile of 15 quasars in \citealt{morey2021}) are instead set by a combination of hydrogen equilibration and helium heating. Further work is needed to disentangle the two effects, and to relate the inferred lifetimes more directly to the properties of variable light curves.

In summary, a single stochastic model of accretion accounts for the growth of the BHs, the duty cycles of the quasars and their proximity zones. Of the two solutions proposed to reconcile the short lifetimes and duty cycles with BH growth, BAQARO relies mainly on radiatively inefficient, super-critical accretion, not on obscured growth. It nevertheless includes an obscured population, because it is fitted to the bolometric quasar luminosity function \citep{shen2020_bol_qlf}, which is corrected for obscured AGN. For bright quasars at $z\approx6$, the obscured fraction built into the luminosity function is significant but not extreme, $\approx60$--$80$ per cent \citep{Ueda2014, schindler2023}. This correction is uncertain at high redshift, since the X-ray measurements on which it rests are reliable only out to $z\lesssim3$--$4$ \citepalias{baqaro1}, and the obscuration of fainter AGN is even less certain \citep{bulichi2026, leung2026, pizzati2025}, although it matters less for the luminous quasars considered here. Even so, this obscured fraction is moderate, and falls short of what obscured growth alone would require. In our proximity-zone calculation, moreover, we assume that a quasar unobscured along our sightline today was also unobscured in the past (Sec.~\ref{sec:rt_setup}). Past obscuration along our sightline would shorten the time for which the zone has been illuminated, and would affect both channels that set its size. Obscuration within the last few $\teq$ would make the hydrogen in the zone respond only to the unobscured part of the recent light curve, rather than to the bolometric one. Obscuration over longer times would lower the photon budget to which helium heating is sensitive. We emphasize that neglecting obscuration is an assumption of this work, and that a large obscured population remains a viable explanation of the short lifetimes of the UV-luminous phase.

Fully resolving the growth tension also requires confronting the model with the damping wings of quasars at $z>7$, which place the most stringent constraints on BH growth. In a largely neutral IGM, the ionized region around a quasar grows with the number of ionizing photons it has emitted, so the damping wing acts as a photon counter: it measures the ionizing output of the accreting BH integrated over its past, faint phases included \citep{cen_haiman2000, madau_rees2000, davies2018}. It is thus similar to the helium channel of Sec.~\ref{sec:what_rp_measures}, but with a longer memory. The heat deposited by helium photoionization is lost to cooling within $\approx150\,$Myr, whereas the ionized region is erased only by recombinations, which at the mean density of the IGM take of order the age of the Universe at $z\approx7$. A large clumping factor, as may be expected around quasars, can however shorten the recombination time significantly, and the damping wing then counts only the photons emitted within the last recombination time. For two quasars at $z>7$, \citet{Davies2019b} infer an ionizing photon budget equivalent to only $1.6$--$3\,$Myr at their observed output, whereas the quasars selected at $z\approx6$ in our light curves have emitted the equivalent of $\approx20\,$Myr over the last $150\,$Myr (Sec.~\ref{sec:what_rp_measures}), roughly an order of magnitude more. Part of this difference may come from obscuration, and part from the evolution between $z>7$ and the $z\approx6$ considered here. Forward-modelling our light curves at the redshifts of the damping-wing quasars, which we leave to future work, will establish whether the model is also consistent with the photon budget of these earliest quasars; a larger sample of damping-wing measurements, for the growing number of quasars known at $z>7$ \citep{yang_euclid2026}, is also needed to confirm that budget.

Finally, an important consideration concerns how the coherence time was constrained in Sec.~\ref{sec:ladder_posterior}. A key assumption we made there is that the BH growth is held fixed: every light-curve model shares the BH mass histories of the fiducial model (smoothed between snapshots; Sec.~\ref{sec:ladder_design}) and the amplitude of its accretion-rate fluctuations, so every model has the same duty cycle and, on average, the same photon budget. This matters for helium heating, which counts photons. It is the reason why all the models with $\tauD\le1\,$Myr give the selected quasars a similar photon budget: the helium contrast between our models comes only from the memory effect acting on the Eddington-biased quasars we select, which are caught above their mean accretion rate for a time set by the coherence time. For $\tauD\le1\,$Myr this excursion is recent compared with $t_\mathrm{He}$,
so the photon budget is set by the mean growth of the BH and is the same in all these models; for $\tauD=100\,$Myr the excursion lasts a time comparable to $t_\mathrm{He}$, and the budget doubles (Sec.~\ref{sec:what_rp_measures}). In reality, however, the growth histories, and with them the photon budget of the whole population, depend on the coherence time \citepalias{baqaro1}. If the BH growth were allowed to change consistently with the coherence time, the helium channel could therefore respond much more strongly: for a lightbulb quasar, whose budget grows in proportion to its lifetime, helium heating makes the zone grow by $\approx30$ per cent as the lifetime increases \citep{davies2020}. We did not do this here, because we wanted every model to describe the same realistic population of BHs and quasars (Sec.~\ref{sec:ladder_design}). A natural next step, however, is to let light curves with different coherence times determine their own BH growth histories and to process them through both the population observables and the proximity zones: this would let helium respond to differences in growth as well as to the Eddington bias, and could constrain the stochasticity of quasar accretion even further.

\subsection{Towards a model of quasar variability across all timescales} \label{sec:clocks}

Figure~\ref{fig:psd_timescales} shows the power spectrum of $\log L$ for the fiducial BAQARO-DRW quasars (green curve), together with the timescales on which it can be constrained. The grey dashed curve is the power spectrum of the underlying DRW in $\leta$. This is a Lorentzian, which with the normalization of Appendix~\ref{app:tau} reads
\begin{equation}
S(f)=\frac{2\sigma_\mathrm{acc}^{2}\,\tauD}{1+(2\pi f\tauD)^{2}}.
\label{eq:psd_drw}
\end{equation}
It is flat at frequencies below the bend at $f=1/(2\pi\tauD)$ and falls as $f^{-2}$ above it. The green curve follows this DRW up to periods of $\approx50$--$100\,$Myr and rises above it at longer ones. This excess comes from the mean accretion rate $\mu$, which changes as the host halo assembles. Because $\mu$ is updated only at the snapshots of the merger tree (Sec.~\ref{sec:drw}), the excess sets in at periods comparable to their spacing.

Proximity zone sizes at $z\approx6$ constrain this spectrum only on the timescales of their two channels (Sec.~\ref{sec:what_rp_measures}).
Hydrogen equilibration constrains it in a narrow band at $\teq\approx25\,$kyr (blue), where the variability must be neither too strong nor too weak. Because of the Eddington bias, a quasar is typically observed during an upward excursion of its luminosity (Sec.~\ref{sec:what_rp_measures}), and its zone measures how much of this excursion was already in place a few $\teq$ before the observation.
With too much power on timescales shorter than $\teq$, much of the excursion builds up within the last $\teq$, and the zone has not yet responded to it. This makes the zones too small and too diverse at fixed luminosity (Sec.~\ref{sec:ladder_data}). With too little power, the whole excursion is already in place, and the zones are too large.
The darker box within this band spans the power that the observed zones allow (the $68$ per cent range of the posterior, $\tauD\approx0.05$--$2.5\,$Myr; Sec.~\ref{sec:ladder_posterior}).

Helium heating constrains the spectrum at $\sim10^{8}\,$yr (yellow), where the ionizing output integrated over $t_\mathrm{He}\approx100\,$Myr must be comparable to that of the fiducial light curves: long coherent excursions raise it and make the zones too large. This low-frequency end of the spectrum is also where the population statistics of \citetalias{baqaro1} constrain the light curves. The luminosity function, the clustering and the Eddington ratios of quasars constrain how often the BHs shine as quasars and how massive they have grown, i.e.\ their duty cycle and their growth. Both are integral constraints on the cumulative accretion. A BH growing over a time $T$ integrates its accretion rate over that time, so fluctuations faster than $1/T$ average out, and the scatter in BH mass is set by the power of the accretion rate at $f\lesssim1/T$ (Appendix~\ref{app:tau}). For a DRW this is the plateau below the bend of its spectrum, which at fixed $\sigma_\mathrm{acc}$ is proportional to $\tauD$ (Eq.~\ref{eq:psd_drw}).

The light curves we have analysed are thus anchored in only two places: at $f\sim1/\teq$, by hydrogen equilibration, and at the lowest frequencies, by helium heating and BH growth. The coherence times allowed by the observed zones lie between these anchors, so the zones do not probe them directly. Our constraints on $\tauD$ therefore rest on the DRW shape we assumed for the spectrum. Between and beyond the anchors, the spectrum in Fig.~\ref{fig:psd_timescales} is not constrained by any data: it simply follows the DRW we assumed. This DRW is, of course, an arbitrary choice: the real spectrum could have different slopes, several components or features at specific timescales. Beyond the years to decades covered by monitoring campaigns, very little is known about it, from observations and theory alike \citep[e.g.,][]{novak2011, sartori2018, angles_alcazar2021, zhou2024}. Determining which more complex shapes of the power spectrum remain consistent with the data requires further work, for which these two anchors provide the starting point.

Figure~\ref{fig:psd_timescales} also shows how far these timescales are from those on which quasar variability is measured directly, which so far provide the only direct constraints on the power spectrum. Optical monitoring reaches a few decades \citep{vandenberk2004, macleod2010, petrecca2026}, and photographic plates extend the baseline to $\approx40\,$yr by comparing the Palomar Observatory Sky Survey with SDSS \citep{devries2005, sesar2006}. On these timescales, the power is described by a different DRW or by a bending power law that keeps rising towards low frequencies instead of flattening \citep{petrecca2026}, and in either case it lies orders of magnitude above the extrapolation of our DRW. This suggests that the variability of the disc emission and that of the accretion rate onto the BH are driven by different processes, which do not connect smoothly in frequency. Alternatively, the DRW form we have assumed may not be the right shape: a shallower spectrum could link the low-frequency end, through the hydrogen anchor at $\sim\teq$, to the optical measurements in a single smooth model. Such a spectrum would still match the constraints of \citetalias{baqaro1} and of this work, but it would change the structure of the light curves on all other timescales. We will test these hypotheses in future work.

Changing-look quasars, selected for large changes over years to decades, also lie above our model extrapolation \citep{sartori2018}. They are, however, found preferentially at low Eddington ratios, and some of them change back within months to years \citep{macleod2019, zeltyn2024}. Their transitions are therefore more likely changes in the accretion state of these weakly accreting AGN than quasars switching off.
A separate constraint comes from counting the quasars that fade. If quasars shine in episodes of length $\tQ$, a fraction $\approx\Delta t/\tQ$ of them switches off within a baseline $\Delta t$ \citep{martini_schneider2003}. None of the early SDSS quasars was off on photographic plates taken $\approx50\,$yr earlier, which gives $\tQ\gtrsim2\times10^{4}\,$yr \citep{martini_schneider2003}. In contrast, about $0.3$ per cent of SDSS quasars dimmed by more than $2\,$mag within two decades, which implies episodes of a few thousand years, although about a third of these quasars brightened again within a few years \citep{shen2021}.
On longer timescales, Voorwerpjes, gas clouds photoionized by an AGN that has since faded, and ionization echoes in low-redshift AGN point to luminous phases lasting $\sim10^{4}$--$10^{5}\,$yr \citep{lintott2009, schawinski2010, keel2012, keel2017, sartori2018},
but they are individual objects, selected for their variability. A statistical version of this argument uses the light-travel time across the host galaxy: from the fraction of X-ray-selected AGN whose narrow-line regions are not yet photoionized by the AGN, \citet{schawinski2015} estimate that AGN phases typically last $\sim10^{5}\,$yr.
Fossil ionization in the circumgalactic medium provides another constraint for a population of galaxies. Circumgalactic \ion{O}{vi} recombines over $\approx10^{7}\,$yr, so it keeps the imprint of AGN that have since switched off \citep{oppenheimer_schaye2013b, segers2017}. The strong \ion{O}{vi} observed around star-forming galaxies at low redshift can be explained in this way by AGN that shine in episodes of $\lesssim10^{6}\,$yr with duty cycles of $\lesssim10$ per cent \citep{oppenheimer2018}.

Finally, Fig.~\ref{fig:psd_timescales} shows how the power spectrum of quasar variability could be constrained further, with methods sensitive to different timescales. Some are direct extensions of the proximity-zone analysis presented here. Because $\teq\propto r^{2}$, gas at different distances from the quasar averages the light curve over different stretches of the past, so that a transmission profile is a set of nested clocks rather than a single one \citep[e.g.,][]{davies2020}.
Peculiar velocities blur this mapping somewhat, since the position of an absorber in the spectrum reflects its velocity rather than its distance.
The thermal proximity effect and any IGM damping wing also leave distinct signatures in the shape of the mean profile and in its fluctuations, which a single size captures only in part. A likelihood built on the whole transmission profile of an ensemble of quasars would therefore constrain the power spectrum at several frequencies at once. It could then measure the shape of the spectrum, rather than assume it as we have done here. We leave this exploration to future work.

Proximity zones at other redshifts also probe different parts of the spectrum. At $z>7$, damping wings act as photon counters (Sec.~\ref{sec:lifetimes}) and are therefore sensitive to the whole history, on timescales even longer than those of the helium channel and comparable to those probed by the population statistics of BH growth.\footnote{This holds provided the clumping factor is not large enough to make the recombination time much shorter than the Hubble time (Sec.~\ref{sec:lifetimes}).} At $z\approx3$--$4$, \ion{He}{ii} proximity zones probe longer timescales than hydrogen zones at $z\approx6$. Where helium is already mostly doubly ionized, their size is set, as for hydrogen zones at $z\approx6$, by the time the gas takes to reach photoionization equilibrium (Eq.~\ref{eq:teq}). The \ion{He}{ii}-ionizing background is, however, three orders of magnitude weaker than the \ion{H}{i} one, so the zone equilibrates over $\approx3\times10^{7}\,$yr, between the hydrogen and helium-heating memories of the $z\approx6$ zones \citep{khrykin2016}. Where \ion{He}{ii} is not yet reionized, the zone is instead a \ion{He}{iii} front that counts the photons emitted by the quasar, as in the helium-heating channel of Sec.~\ref{sec:what_rp_measures}. Which regime applies depends on the \ion{He}{ii} fraction of the surrounding IGM, which is degenerate with the quasar lifetime and poorly known at $z\approx4$ \citep{khrykin2016}.
Since BAQARO covers $0\lesssim z\lesssim7$, its light curves at $z\approx3$--$4$ can be propagated through \ion{He}{ii} radiative transfer and confronted with the observed \ion{He}{ii} zones.

Light-travel clocks provide yet another route. A quasar that brightened a time $t$ ago can have lit up the gas around it only out to a distance $\sim ct$, so the extent of its Ly$\alpha$ nebula measures the time since it brightened. For six quasars with small zones, these nebular ages agree with those inferred from proximity zones \citep{durovcikova2025}. This agreement argues against the small zones being caused by obscuration along our sightline, or by anisotropic emission that only recently turned towards us. In either case, the quasar would have been shining in other directions for longer, and its nebula would look older than its zone.
A second light-travel clock is the transverse proximity effect, the ionization of the IGM by the quasar seen along the sightlines to background sources that pass near it. It was first studied at lower redshift: for hydrogen in the Ly$\alpha$ forest at $z\approx2$--$2.5$ \citep{goncalves2008, kirkman_tytler2008}, and for helium in the \ion{He}{ii} forest at $z\approx3$ \citep{jakobsen2003, schmidt2017, schmidt2018}. \citet{eilers2025} recently extended it to $z\approx6$ for the first time. Using background galaxies around SDSS~J0100$+$2802, they find an ultraviolet-luminous phase of $\approx4\times10^{5}\,$yr, with no ionized shells from earlier episodes within the $\approx3\,$Myr they probe.

In conclusion, the probes discussed here each constrain the power spectrum of quasar variability on a different range of timescales. Cosmological models of BH growth such as BAQARO predict the light curves of entire quasar populations, and thus provide a common framework in which to combine them. Put together, these probes could map the power spectrum from years to the age of the Universe, far beyond the reach of direct monitoring. Such a map would reveal which processes drive quasar variability on each timescale, from the accretion disc to the gas supply of the host galaxy, and how BHs assemble their mass over cosmic time.

\section{Summary} \label{sec:conclusions}

In this paper, we have shown that the stochastic light curves of BAQARO-DRW, a version of the BAQARO model of BH growth \citepalias{baqaro1}, reproduce the H\,\textsc{i} Ly$\alpha$ proximity zones of $z\approx6$ quasars. BAQARO is a semi-empirical model built on the merger trees of the FLAMINGO-10k simulation. It treats BH accretion as a stochastic process: the accretion rate scatters about a mean set by the cold-gas accretion rate of the host halo, and stays correlated over a coherence time $\tauc$. The quasar luminosity function, clustering and Eddington ratio distribution constrain this coherence time to be $\tauc\approx0.1$--$1\,$Myr, with no input from proximity zones. BAQARO, however, holds the accretion rate fixed over independent steps of length $\tauc$, which is too coarse a description of the light curve for proximity zones. In BAQARO-DRW, we replaced these steps with a damped random walk (DRW) in the accretion rate. We chose its damping time, $\tauD=0.47\,$Myr, so that the population of quasars and BHs calibrated in \citetalias{baqaro1} is unchanged (Appendix~\ref{app:tau}).

We then propagated the BAQARO-DRW light curves of 572 model quasars at $z_\mathrm{target}=6.1$, sampled to cover the luminosities of the observed ones, through one-dimensional radiative transfer \citep{davies2016,davies2020} along skewers drawn from the Nyx cosmological hydrodynamical simulation \citep{almgren2013, lukic2015}, and measured $\Rp$ on the mock spectra as on the data. We compared the resulting zones with those of 45 quasars at $5.8<z<6.4$, selected from a compilation of published measurements, comparing each observed zone with the distribution of zone sizes the model predicts at the luminosity and redshift error of its quasar.

In a second, separate experiment, we varied the coherence time alone, generating light curves with six damping times $\tauD$ between $0.01$ and $100\,$Myr that share the BH mass histories and observed luminosities of the fiducial model. We did not recompute the BH mass histories from the new light curves, so that the BH and quasar populations still match the observations used in \citetalias{baqaro1}. The accretion implied by the new light curves is then no longer consistent with the growth of the BHs, but this lets us isolate what proximity zones measure about the light curves of a fixed, realistic population of BHs and quasars. Comparing the predicted zones with the observed ones, we derived a posterior distribution for $\tauD$.

Our main results are the following.
\begin{enumerate}
  \item Proximity zones track the recent luminosity of a quasar rather than its age. For a quasar of constant luminosity (a ``lightbulb''), the zone grows with the time since the quasar turned on. Hydrogen reaches photoionization equilibrium within a few $\teq\approx25\,$kyr, and helium heating (the thermal proximity effect; e.g., \citealt{khrykin2017}) enlarges the zone by a further $\approx35$ per cent after $\sim10^{7}\,$yr. The size of the zone is thus a clock, and a small zone identifies a young quasar. With a stochastic light curve, this clock breaks down: the zone follows the luminosity of the last few $\teq$. Since the luminosity varies by orders of magnitude within a few coherence times, the zone of a single quasar spans most of the observed range ($\approx1$--$8\pMpc$) repeatedly over its history. Small zones then mark either faint phases or recent brightenings, in which the quasar is already bright but its zone still reflects its fainter past. Density fluctuations along the sightline add further scatter to the zone sizes (Sec.~\ref{sec:single_lc}; Figs.~\ref{fig:rp_measurement}--\ref{fig:lightcurve_example}).
  \item The fiducial BAQARO-DRW model predicts the observed $\Rp$--$\Mfz$ relation and its scatter, from the faint to the bright quasars (Sec.~\ref{sec:distribution}; Figs.~\ref{fig:rp_vs_m1450}--\ref{fig:rp_hist_lbins}). Compared object by object, the observed zones are consistent with being drawn from the model ($p_\mathrm{AD}=0.32$), and only slightly smaller than predicted, with a median of $3.96\pMpc$ against $4.14\pMpc$ (Sec.~\ref{sec:likelihood}; Fig.~\ref{fig:likelihood}). The least likely objects are three bright quasars with small zones, J1335$+$3533, PSO~J183$-$12 and PSO~J108$+$08 ($\Rp=0.70$, $1.53$ and $2.51\pMpc$). The model produces such zones, but more rarely than observed: in the brightest luminosity bin ($-28\le\Mfz<-27$), only $2$ per cent of the model sightlines have $\Rp<3\pMpc$, against two of the eight observed quasars. A residual neutral fraction in the IGM would truncate some zones and bring the model closer to the data, without changing these conclusions (Appendix~\ref{app:xhi}; Fig.~\ref{fig:appendix_xhi}).
  \item The young-quasar candidates of \citet{Eilers2020} were selected for their small zones, so we forward-modelled their selection (Sec.~\ref{sec:eilers}; Fig.~\ref{fig:eilers_selection}). Applied to the model, an analogous cut on the smallest zones measured with imprecise Ly$\alpha$ redshifts selects quasars with the luminosities of the observed candidates and with zones much smaller than those of the parent population, though not quite as small as the observed ones (median $\Rp=2.56\pMpc$, against $2.10\pMpc$ observed; $p_\mathrm{AD}=0.11$, the difference coming mostly from the two smallest observed zones). The model is therefore compatible with these data, but firmer conclusions will require a larger sample of small zones.
  \item By varying the coherence time alone, we find that the observed zones constrain the damping time of the accretion rate to $\tauD=0.21\,$Myr, with a $68$ per cent range of $0.05$--$2.5\,$Myr (Sec.~\ref{sec:ladder}; Figs.~\ref{fig:tau_vs_data} and \ref{fig:tau_pdf}). For comparison, the fit of \citetalias{baqaro1} to the quasar luminosity function, clustering and Eddington ratio distribution gives a median of $\tauD=0.43\,$Myr, with a $68$ per cent range of $0.14$--$0.93\,$Myr. Through independent routes, both point to accretion rates that stay coherent for $\sim0.1$--$1\,$Myr, with the zones favouring the short end of this range. The zones are sensitive to the coherence time because of Eddington bias: an observed quasar is typically caught in an upward excursion of its accretion rate, and the coherence time sets how long ago this excursion began. For very short coherence times, many quasars brightened within the last few $\teq$, and the zones are too small and too scattered. For long ones, the quasar has been near its observed luminosity for a long time, and helium heating, which counts the photons emitted over the last $\approx100\,$Myr, makes the zones too large (Sec.~\ref{sec:what_rp_measures}; Fig.~\ref{fig:tau_ladder_lightcurves}).
  \item A single model of BH growth accounts for both the duty cycles of $z\approx6$ quasars and their proximity zones. Clustering measurements imply duty cycles of $\approx1$ per cent, and hence a cumulative luminous time of only a few Myr, far shorter than the growth of $\sim10^{9}\,\msun$ BHs would require at a standard radiative efficiency. In BAQARO, which is constructed to reproduce the growth of the BH population, these BHs grow instead in brief, stochastic bursts of super-critical accretion. Because the radiative efficiency drops at super-critical rates, this rapid growth produces little light, and the BHs shine as bright quasars only for the measured $\approx1$ per cent of the time (\citetalias{baqaro1}; Fig.~\ref{fig:lc_lifetime}). Here we have shown that, without further tuning, the same light curves also reproduce the observed proximity zones. The two observables do not conflict, because they measure different properties of these light curves. The duty cycle is the fraction of the Hubble time that a quasar spends above a given luminosity. The zone, instead, responds to the recent luminosity and to the photons emitted over the last $\approx100\,$Myr, not to the total time the quasar has shone (Sec.~\ref{sec:lifetimes}).
\end{enumerate}
This work is a first step towards using proximity zones as a quantitative probe of how quasar accretion varies in time, and it can be improved in several ways. Our constraints on the coherence time rest on the assumption of a DRW power spectrum. The data, however, anchor the light curves in only two places: around $f\sim1/\teq$, by the hydrogen channel, and at the lowest frequencies, by helium heating and by the statistics of the quasar population and of BH growth (Sec.~\ref{sec:clocks}; Fig.~\ref{fig:psd_timescales}). Between and beyond these anchors, the real power spectrum may have different slopes, several components or features at specific timescales. Exploring such shapes within BAQARO, and fitting them jointly to the population statistics and to the proximity zones, would determine which of them are consistent with both.
We have also neglected obscuration along the line of sight, assuming that a quasar unobscured today was also unobscured in the past (Sec.~\ref{sec:rt_setup}). Past obscuration would affect the two channels differently, depending on when it occurred. Obscuration within the last few $\teq$ would make the hydrogen in the zone respond only to the unobscured part of the recent light curve. Obscuration at earlier times would instead lower the number of photons to which helium heating is sensitive. Including obscuration would also allow us to address the alternative in which much of the BH growth is obscured, which remains a viable explanation of the short lifetimes of the UV-luminous phase (Sec.~\ref{sec:lifetimes}).

In the longer term, the goal is a single, consistent model of quasar variability across all timescales. On timescales of years to decades, optical monitoring measures the variability of the disc emission directly, at a power far above the extrapolation of our DRW (Fig.~\ref{fig:psd_timescales}). Such variability has recently been detected also in a quasar at $z\approx6.5$ \citep{leung2026_var}. On $\sim10^{4}$--$10^{5}\,$yr timescales, proximity zones and the light echoes of local AGN constrain the recent luminosity history, and over the Hubble time the population statistics constrain the cumulative growth of the BHs. Whether a single power spectrum connects these regimes remains an open question (Sec.~\ref{sec:clocks}). Several probes could fill the gaps between them. Within a proximity zone, $\teq\propto r^{2}$, so the full transmission profile records the light curve over $\sim10^{3}$--$10^{5}\,$yr \citep{davies2020}. At $z>7$, damping wings count the ionizing photons a quasar has emitted over its whole history \citep{Davies2019b, Durovcikova2024}. At $z\approx3$--$4$, \ion{He}{ii} proximity zones probe the light curve over $\gtrsim3\times10^{7}\,$yr \citep{khrykin2016, khrykin2021}. Ly$\alpha$ nebulae and the transverse proximity effect trace the luminosity history away from the line of sight \citep[e.g.,][]{durovcikova2025, schmidt2018, eilers2025}. Combined within cosmological models of BH growth, these probes could map quasar variability on timescales far beyond the reach of direct monitoring, and with it what fuels the growth of BHs.

\section*{Acknowledgements}

We acknowledge helpful conversations with the members of the ENIGMA group at UC Santa Barbara and Leiden University.
EP acknowledges support provided by NASA through the NASA Hubble Fellowship grant HST-HF2-51586.001-A awarded by the Space Telescope Science Institute, which is operated by the Association of Universities for Research in Astronomy, Incorporated, under NASA contract NAS5-26555.
JFH acknowledges support from the European Research Council (ERC) under the European
Union’s Horizon 2020 research and innovation program (grant agreement No 885301).
SO acknowledges support from the JWST programs JWST-GO-4056 and JWST-GO-05645 provided by NASA through grants from the Space Telescope Science Institute, which is operated by the Association of Universities for Research in Astronomy, Inc., under NASA contract NAS5-03127.
This work used the DiRAC Memory Intensive service (Cosma8) at the University of Durham, which is part of the STFC DiRAC HPC Facility (\url{www.dirac.ac.uk}). Access to DiRAC resources was granted through a Director’s Discretionary Time allocation in 2023/24, under the auspices of the UKRI-funded DiRAC Federation Project. The equipment was funded by BEIS capital funding via
STFC capital grants ST/K00042X/1, ST/P002293/1, ST/R002371/1 and ST/S002502/1,
Durham University and STFC operations grant ST/R000832/1. DiRAC is part of the
National e-Infrastructure.

We acknowledge the use of AI-based tools in the preparation of this work: we used Claude (Anthropic) to accelerate the development of the analysis code and to assist with language editing of the manuscript. The authors take full responsibility for the scientific content, the analysis, and the conclusions presented here.

\section*{Data Availability}
The BAQARO code is publicly available at \url{https://github.com/eliapizzati/baqaro}. BAQARO is built on the FLAMINGO-10k dark-matter-only simulation, which, together with the associated HBT-HERONS subhalo catalogues, is publicly available as part of the FLAMINGO data release \citep{helly2026}. The data products generated in this work will be made publicly available in the BAQARO repository upon acceptance of the manuscript.

\bibliographystyle{mnras}
\bibliography{biblio}

\appendix

\section{The \texorpdfstring{$\tau$}{tau} rescaling and its validation} \label{app:tau}

\begin{figure*}
	\includegraphics[width=\textwidth]{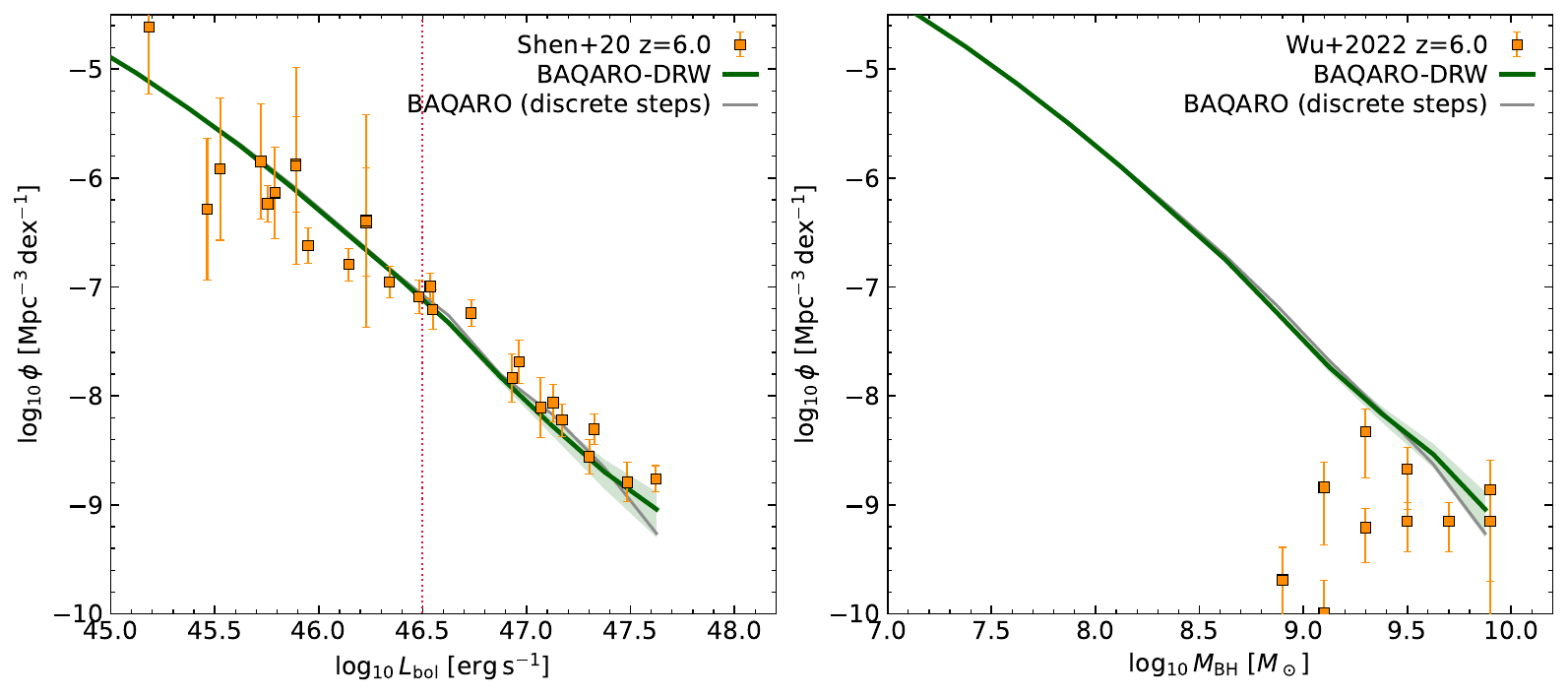}
    \caption{Bolometric quasar luminosity function (left) and BH mass function (right) at $z_\mathrm{target}=6.1$, for the native BAQARO histories (grey) and for the BAQARO-DRW realization (dark green), each with the Poisson band of the sample shaded. Orange points are the luminosity function of \citet{shen2020_bol_qlf}, one of the observables BAQARO is calibrated on \citepalias{baqaro1}, and the mass function of \citet{wu2022}. The dotted line in the left panel marks the $10^{46.5}\,\ergs$ threshold used for the duty cycle in Fig.~\ref{fig:lc_lifetime}.}
        \label{fig:lc_qlfbhmf}
\end{figure*}

BAQARO holds $\leta=\log_{10}\eta_\mathrm{acc}$ fixed over steps of length $\tauc$ and draws a new, independent value at the start of each step, whereas BAQARO-DRW lets $\leta$ follow the DRW of Eq.~\ref{eq:drw}, with damping time $\tauD$ (Sec.~\ref{sec:drw}). In both models $\leta$ is distributed as a Gaussian of mean $\mu$ and standard deviation $\sigma_\mathrm{acc}$, so at any instant the two give the same distribution of accretion rates; they differ only in how the accretion rate at one time is correlated with that at another. This correlation does not change the mean logarithmic growth of a BH, but it does change how much that growth scatters from one BH to the next, and hence the BH and quasar populations on which the BAQARO parameters were calibrated \citepalias{baqaro1}. Simply setting $\tauD=\tauc$ would therefore not preserve that calibration. In this appendix we derive the value of $\tauD$ for which the BH mass growth has the same variance in the two models, and show that BAQARO-DRW then reproduces the quasar luminosity and BH mass functions of BAQARO (Fig.~\ref{fig:lc_qlfbhmf}).

All the statistics below refer to one interval between two consecutive snapshots of the merger trees, of duration $T$. Within an interval $\mu$ is constant and the DRW starts from its stationary distribution, so the statistics of $\leta$ are the same at every time in the interval. Whatever the stochastic process followed by $\leta$, it defines a process for the accretion rate itself, $\eta_\mathrm{acc}=10^{\leta}$, whose statistics are then also the same at every time in the interval. In both BAQARO and BAQARO-DRW, the value of $\leta$ at any instant is Gaussian, so $\eta_\mathrm{acc}$ is lognormal. The width of its distribution is set by the variance of $\ln\eta_\mathrm{acc}$,
\begin{equation}
v\equiv(\sigma_\mathrm{acc}\ln10)^{2} ,
\label{eq:v_def}
\end{equation}
so that the mean and variance of $\eta_\mathrm{acc}$ are
\begin{equation}
\langle\eta_\mathrm{acc}\rangle=10^{\mu}e^{v/2} , \qquad \mathrm{Var}(\eta_\mathrm{acc})=\langle\eta_\mathrm{acc}\rangle^{2}\left(e^{v}-1\right) .
\label{eq:lognormal_moments}
\end{equation}

The BH mass is assembled by the integral of the accretion rate: apart from the mass added in mergers at the snapshot times, it grows over an interval starting at $t_0$ by \citepalias{baqaro1}
\begin{equation}
\begin{split}
\ln\frac{M_\mathrm{BH}(t_0+T)}{M_\mathrm{BH}(t_0)} &= \frac{1}{t_\mathrm{Sal,0}}\int_{t_0}^{t_0+T}\left[1-\epsilon(\eta_\mathrm{acc})\right]\eta_\mathrm{acc}(t)\,\mathrm{d}t \\
&\simeq \frac{1-\bar\epsilon}{t_\mathrm{Sal,0}}\,G_T , \qquad G_T \equiv \int_{t_0}^{t_0+T}\eta_\mathrm{acc}(t)\,\mathrm{d}t ,
\end{split}
\label{eq:growth}
\end{equation}
where $t_\mathrm{Sal,0}\approx45\,$Myr is the Salpeter time for the reference radiative efficiency $\epsilon_0=0.1$. The retained fraction $1-\epsilon(\eta_\mathrm{acc})$ varies with the accretion rate by at most ten per cent, so, as in BAQARO itself (Appendix~A of \citetalias{baqaro1}), we replace it with an effective value $1-\bar\epsilon$, the same in the two models, and take it out of the integral.

BH growth is therefore set by $G_T$. The mean of $G_T$, $T\langle\eta_\mathrm{acc}\rangle$, depends only on the distribution of $\eta_\mathrm{acc}$ at a single instant and is the same in the two models. Its variance follows from writing $G_T^{2}$ as a double integral over the interval and averaging,
\begin{equation}
\begin{split}
\mathrm{Var}(G_T) &= \langle G_T^{2}\rangle-\langle G_T\rangle^{2} \\
&= \int_{t_0}^{t_0+T}\!\!\int_{t_0}^{t_0+T}\Big[\langle\eta_\mathrm{acc}(t)\,\eta_\mathrm{acc}(t')\rangle \\
&\qquad\qquad -\langle\eta_\mathrm{acc}(t)\rangle\langle\eta_\mathrm{acc}(t')\rangle\Big]\,\mathrm{d}t\,\mathrm{d}t' .
\end{split}
\label{eq:var_GT_explicit}
\end{equation}
Because the statistics of the accretion rate are the same at every time in the interval, $\langle\eta_\mathrm{acc}(t)\rangle=\langle\eta_\mathrm{acc}\rangle$, and the integrand depends only on the separation $s=t'-t$ of the two instants, not on $t$ itself. We therefore change variables from $(t,t')$ to $(t,s)$. For a given separation, both instants lie within the interval only if the earlier one lies in its first $T-|s|$, so the integral over $t$ gives a factor $T-|s|$, and
\begin{equation}
\begin{split}
\mathrm{Var}(G_T) &= \int_{-T}^{T}(T-|s|)\Big[\langle\eta_\mathrm{acc}(t)\,\eta_\mathrm{acc}(t+s)\rangle-\langle\eta_\mathrm{acc}\rangle^{2}\Big]\,\mathrm{d}s \\
&= 2\int_{0}^{T}(T-s)\Big[\langle\eta_\mathrm{acc}(t)\,\eta_\mathrm{acc}(t+s)\rangle-\langle\eta_\mathrm{acc}\rangle^{2}\Big]\,\mathrm{d}s .
\end{split}
\label{eq:var_GT_s}
\end{equation}
The term in brackets is the autocovariance of the accretion rate,
\begin{equation}
C(s)\equiv\langle\eta_\mathrm{acc}(t)\,\eta_\mathrm{acc}(t+s)\rangle-\langle\eta_\mathrm{acc}\rangle^{2} ,
\label{eq:C_def}
\end{equation}
with $C(0)=\mathrm{Var}(\eta_\mathrm{acc})$, so that
\begin{equation}
\mathrm{Var}(G_T) = 2\int_{0}^{T}(T-s)\,C(s)\,\mathrm{d}s .
\label{eq:var_GT}
\end{equation}
The accretion rate keeps a memory of its past values only for a limited time, its correlation time, so $C(s)$ falls to zero at separations much longer than that. When the interval is much longer than the correlation time, as it is in our models, the weight $T-s$ can be replaced by $T$ and the integral extended to infinite lag,
\begin{equation}
\mathrm{Var}(G_T) \simeq 2T\int_{0}^{\infty}C(s)\,\mathrm{d}s .
\label{eq:growth_variance}
\end{equation}
The growth over the whole history is the sum of the contributions of the individual intervals, which are independent, so its variance is a sum of such terms, one per interval. Two light-curve models therefore give the same variance of $\ln M_\mathrm{BH}$ at fixed seed mass and halo assembly history if they have the same area under the autocovariance, $\int_{0}^{\infty}C(s)\,\mathrm{d}s$.

We therefore compute this area for each of the two models, BAQARO and BAQARO-DRW, whose autocovariances we denote by $C_\mathrm{step}(s)$ and $C_\mathrm{DRW}(s)$, and set the two equal. For BAQARO the area follows directly from the step-wise construction. Each interval is divided into $N=T/\tauc$ steps \citepalias{baqaro1}, and within step $j$ the accretion rate is held at a value $\eta_j$ drawn independently of the other steps. The integral is then a sum, $G_T=\tauc\sum_{j=1}^{N}\eta_j$, and since its $N$ terms are independent their variances add, giving $\mathrm{Var}(G_T)=N\tauc^{2}\,\mathrm{Var}(\eta_\mathrm{acc})=T\tauc\,\mathrm{Var}(\eta_\mathrm{acc})$. Comparing with Eq.~\ref{eq:growth_variance} and using Eq.~\ref{eq:lognormal_moments} then gives
\begin{equation}
\int_{0}^{\infty}C_\mathrm{step}(s)\,\mathrm{d}s = \tfrac{1}{2}\,\langle\eta_\mathrm{acc}\rangle^{2}\left(e^{v}-1\right)\tauc .
\label{eq:area_step}
\end{equation}

For BAQARO-DRW, Eq.~\ref{eq:drw} implies that after a lag $s$ a fraction $e^{-|s|/\tauD}$ of the deviation of $\leta$ from $\mu$ survives, while the rest is replaced by independent noise. The two values $\leta(t)$ and $\leta(t+s)$ are therefore jointly Gaussian, each with variance $\sigma_\mathrm{acc}^{2}$ and with covariance $\sigma_\mathrm{acc}^{2}e^{-|s|/\tauD}$, so their sum is Gaussian with mean $2\mu$ and variance $2\sigma_\mathrm{acc}^{2}(1+e^{-|s|/\tauD})$. The mean of $\eta_\mathrm{acc}(t)\,\eta_\mathrm{acc}(t+s)=10^{\leta(t)+\leta(t+s)}$ then follows as that of $\eta_\mathrm{acc}$ in Eq.~\ref{eq:lognormal_moments}, with $\mu$ and $\sigma_\mathrm{acc}^{2}$ replaced by the mean and variance of the sum:
\begin{equation}
\begin{split}
\langle\eta_\mathrm{acc}(t)\,\eta_\mathrm{acc}(t+s)\rangle &= 10^{2\mu}\exp\!\left[v\left(1+e^{-|s|/\tauD}\right)\right] \\
&= \langle\eta_\mathrm{acc}\rangle^{2}\exp\!\left(v\,e^{-|s|/\tauD}\right) ,
\end{split}
\end{equation}
and subtracting $\langle\eta_\mathrm{acc}\rangle^{2}$,
\begin{equation}
C_\mathrm{DRW}(s) = \langle\eta_\mathrm{acc}\rangle^{2}\left[\exp\!\left(v\,e^{-|s|/\tauD}\right)-1\right] .
\label{eq:lognormal_cov}
\end{equation}
To integrate $C_\mathrm{DRW}(s)$ over the lag, we expand the exponential in powers of $v$: the $k$-th term, $v^{k}e^{-k|s|/\tauD}/k!$, decays $k$ times faster than the correlation of $\leta$ and has area $\tauD/k$ over positive lags, so that
\begin{equation}
\int_{0}^{\infty}C_\mathrm{DRW}(s)\,\mathrm{d}s = \langle\eta_\mathrm{acc}\rangle^{2}\,\tauD\sum_{k\ge1}\frac{v^{k}}{k\,k!} .
\label{eq:area_drw}
\end{equation}
The series converges quickly; for the fiducial $\sigma_\mathrm{acc}=0.50\,$dex, $v=1.31$ and the sum is $1.90$.

Equating the two areas gives $\tauD=\tauc/R(\sigma_\mathrm{acc})$, with
\begin{equation}
R(\sigma_\mathrm{acc}) = \frac{2\sum_{k\ge1}v^{k}/(k\,k!)}{e^{v}-1} .
\label{eq:R_sigma}
\end{equation}
The factor $\langle\eta_\mathrm{acc}\rangle^{2}$ cancels, so $R$ depends on $\sigma_\mathrm{acc}$ alone and not on $\mu$, and a single damping time matches every interval of every BH. For the fiducial $\sigma_\mathrm{acc}$, $R=1.41$ and $\tauD=0.67/1.41=0.47\,$Myr.

As $\sigma_\mathrm{acc}\to0$, the fluctuations of $\eta_\mathrm{acc}$ become proportional to those of $\leta$, whose autocovariance has area $\sigma_\mathrm{acc}^{2}\tauc/2$ in BAQARO and $\sigma_\mathrm{acc}^{2}\tauD$ in BAQARO-DRW, so $R\to2$. For broader distributions $R$ decreases, because the variance of $\eta_\mathrm{acc}$ is increasingly dominated by its rare high values. In BAQARO these last a full step, whereas in a DRW they decorrelate faster than $\leta$ itself (the terms with large $k$ in Eq.~\ref{eq:area_drw}). $R$ falls below unity, i.e.\ $\tauD>\tauc$, for $\sigma_\mathrm{acc}\gtrsim0.69\,$dex.

We emphasize that this matching condition, equal areas under the autocovariance, does not depend on the specific properties of BAQARO and BAQARO-DRW, and the same argument applies to any stochastic process. Why it is this area that matters is clearest in frequency space. The power spectrum of the accretion rate is the Fourier transform of its autocovariance, $S(f)=\int_{-\infty}^{\infty}C(s)\,e^{-2\pi ifs}\,\mathrm{d}s$, so the area under the autocovariance is set by the power at zero frequency, $S(0)=2\int_{0}^{\infty}C(s)\,\mathrm{d}s$. In terms of $S(f)$, Eq.~\ref{eq:var_GT} reads:
\begin{equation}
\mathrm{Var}(G_T) = \int_{-\infty}^{\infty}S(f)\,\frac{\sin^{2}(\pi fT)}{(\pi f)^{2}}\,\mathrm{d}f .
\label{eq:var_GT_f}
\end{equation}
The kernel $\sin^{2}(\pi fT)/(\pi f)^{2}$ weights the power at each frequency; it has area $T$ and width $\approx1/T$. A fluctuation with $f\gg1/T$ adds little to $G_T$, because its complete cycles integrate to zero and only the last, incomplete one remains: relative to a constant accretion rate, its contribution to the variance is suppressed by $\approx(\pi fT)^{-2}$. When $T$ is much longer than the correlation time, $S(f)$ is nearly constant across the kernel and $\mathrm{Var}(G_T)\simeq T\,S(0)$, which is Eq.~\ref{eq:growth_variance}. Any light-curve model with the one-point distribution of BAQARO can therefore be matched to its calibration by giving it the same $S(0)$ as BAQARO (Eq.~\ref{eq:area_step}). This is a general result: at fixed one-point distribution, power at $f\gg1/T$ leaves the variance of the BH growth unchanged, however large it is. Whatever power spectrum is assumed for quasar variability, what matters for BH growth is therefore mainly its power at the lowest frequencies (Sec.~\ref{sec:clocks}).

The argument above, however, constrains only the variance of the BH mass growth, not its full distribution. The two models can still differ in its higher moments, which shape the tails of the luminosity and mass functions. We therefore check that the two models agree over the full range of these functions. Figure~\ref{fig:lc_qlfbhmf} compares the luminosity and mass functions of BAQARO and BAQARO-DRW at $z_\mathrm{target}$: they agree within the Poisson noise of the sample at all luminosities and masses, so the rescaling is a sufficient approximation for the whole population of BHs and quasars, including its tails, and not only for its bulk. For reference, the figure also shows the luminosity function of \citet{shen2020_bol_qlf}, one of the observables on which BAQARO is calibrated \citepalias{baqaro1}, and the mass function of \citet{wu2022}; the agreement of the two model curves shows that BAQARO-DRW successfully inherits the calibration of BAQARO.

\section{Details on the observed sample} \label{app:selection}

\begin{figure}
	\includegraphics[width=\columnwidth]{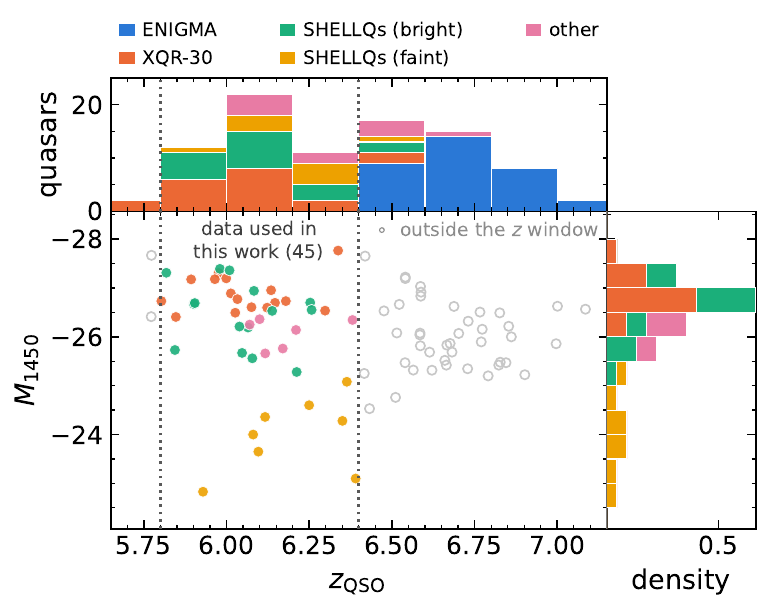}
    \caption{Redshifts and absolute magnitudes of the quasars in the proximity zone compilation. \emph{Main panel:} absolute magnitude against redshift, with the 45 selected quasars coloured by their literature sample and the objects outside the redshift window drawn as open grey circles. The samples are ENIGMA \citep{onorato2025}, XQR-30 \citep{dodorico2023, onorato2025}, SHELLQs \citep{ishimoto2020}, and other \citep{reed2015, eilers2017, Mazzucchelli2017, reed2017, Durovcikova2024, bigwood2024}. The dotted vertical lines mark the window, $5.8<z<6.4$, centred on the model snapshot at $z_\mathrm{target}=6.1$; it removes 46 objects, 35 of them ENIGMA quasars at $z>6.5$. \emph{Top:} the redshift distribution of the same objects, stacked by sample. \emph{Right:} the magnitude distribution of the 45 selected quasars, stacked by sample, which the mock sample of Sec.~\ref{sec:mock_sample} is drawn to follow.}
        \label{fig:z_m1450}
\end{figure}

We assemble a compilation of 107 quasars with published proximity zone measurements at $z\gtrsim5.8$, from which we select the sample used in our analysis. Its largest single contribution is the set of homogeneous (re-)measurements by \citet{onorato2025}, who applied the same analysis to three archival data sets: their own ENIGMA sample (35 objects), the XQR-30 X-shooter spectra \citep[23;][]{dodorico2023,satyavolu2023b}, and the Magellan/FIRE spectra of \citet[][3]{Durovcikova2024}. The remaining 46 come from the published tables of other studies: 28 from \citet{ishimoto2020},
10 from \citet{Eilers2020}, 3 from \citet{bigwood2024}, 2 each from \citet{eilers2017} and \citet{reed2015, reed2017}, and 1 from \citet{Mazzucchelli2017}.

The main cut we make is on redshift. We keep only the window $5.8<z<6.4$, $\Delta z=\pm0.3$ about the model snapshot at $z_\mathrm{target}$ (Fig.~\ref{fig:z_m1450}), which reduces the compilation from 107 to 59 quasars and removes the whole ENIGMA sample. The cut is needed because the model is a single snapshot and does not follow the redshift evolution of $\Rp$. Beyond $z\approx6.5$ the IGM becomes substantially more neutral and the observed zones shrink accordingly \citep{fan2022, Durovcikova2024, onorato2025}, so the window is restricted to the range over which the median $\Rp$ is still stable. Within it, the zone size expected at fixed luminosity, $\propto(1+z)^{-9/4}$ \citep{bolton_haehnelt2007}, changes by only $\pm10$ per cent, and the observed $\Rp$ of the final sample shows no trend with redshift (correlation coefficient $-0.10$), whereas the ENIGMA quasars beyond the window have systematically smaller zones.

We next remove the objects from \citet{Eilers2020}, a dedicated search for young quasars. They measured preliminary zone sizes for 122 quasars at $5.6\lesssim z\lesssim6.5$, mostly on low signal-to-noise discovery spectra and with redshifts from the Ly$\alpha$ line alone,
uncertain by $\approx1000$--$1500\,\kms$ (Sec.~\ref{sec:eilers}). They then followed up the 10 per cent with the smallest luminosity-corrected zones, obtaining [\ion{C}{ii}] or CO redshifts and re-measuring the zones. These objects are selected on $\Rp$ by construction: the ten \citet{Eilers2020} measurements in the compilation have a median $\Rp$ of $1.5\pMpc$, about a third of the $4.2\pMpc$ of the other quasars in our redshift window over the same luminosity range ($-27.5<\Mfz<-25.6$), so they cannot be compared to
a model to which the same selection has not been applied. We therefore remove them, together with three re-measurements of the same targets that enter the compilation through other samples (PSO~J158$-$14 and PSO~J359$-$06 in XQR-30, CFHQS~J2229$+$1457 in \citealt{ishimoto2020}), and compare the \citet{Eilers2020} objects with the model separately, after applying their selection to it (Sec.~\ref{sec:eilers}).

Three further objects are dropped individually. SDSS~J0840$+$5624 has a zone that \citet{eilers2017} report as truncated by an associated absorber and exclude from their own analysis; our sightlines contain no discrete absorbers, so such a measurement cannot be compared with the model. J1406$-$0116 has $\Rp=0.14\pm0.05\pMpc$, only $0.15$ times the smoothing kernel it was measured with, and \citet{ishimoto2020} themselves flag it as unreliable: the quasar has weak or no Ly$\alpha$ emission and a relatively noisy spectrum, so the continuum around Ly$\alpha$ is poorly constrained, and a simple power-law continuum gives $\Rp=1.03\pm0.41\pMpc$ instead. SDSS~J0100$+$2802 ($\Mfz=-29.13$) is an outlier in several respects. It is $1.4\,$mag brighter than any other quasar in the compilation, and even pooling all 25 realizations of the model (Sec.~\ref{sec:mock_sample}) only a few BAQARO-DRW quasars are brighter, so it lies at the bright edge of the luminosity range on which we train the normalizing flow for the distribution of $\Rp$ (Appendix~\ref{app:statistics}), where that distribution is least well constrained. The end of its zone may also be partly set by a weak \ion{C}{iv} absorber ($W_\mathrm{r}=0.03\,$\AA) at $z=6.201$, within $0.1\pMpc$ of the zone edge, listed in the metal absorber catalogue of \citet{davies2023_xqr30}. We therefore treat it separately: we show it in Fig.~\ref{fig:rp_vs_m1450} against the brightest model quasars and discuss it in Secs.~\ref{sec:distribution}--\ref{sec:likelihood} and Appendix~\ref{app:xhi}, but do not include it in the main sample.

The final analysis sample comprises 45 quasars: 16 from XQR-30, 23 from \citet{ishimoto2020} and 6 from \citet{bigwood2024}, \citet{reed2017}, \citet{Durovcikova2024} and \citet{eilers2017}. They span $-27.8<\Mfz<-22.8$, with a median of $-26.5$, and eight have $\Rp<2\pMpc$. The sample is much brighter than a random draw from the quasar luminosity function, and the mock light curve sample of Sec.~\ref{sec:mock_sample} is constructed to follow its luminosity distribution.

Finally, each measurement carries an $\Rp$ uncertainty from the error on its systemic redshift, since a velocity error $\delta v$ translates into a distance error $\delta v/H(z)$. Where possible, we base this error on the line used to measure the redshift, adopting its typical offset from the systemic redshift: $100\,\kms$ for [\ion{C}{ii}] or CO (14 quasars) and $390\,\kms$ for rest-frame UV lines (3 quasars), i.e.\ $0.14$ and $0.55\pMpc$ at $z_\mathrm{target}$. For the remaining 28 quasars, we adopt the published redshift uncertainty with a floor of $100\,\kms$, so that no redshift is taken to be more precise than a [\ion{C}{ii}] one. These uncertainties are propagated object by object into every comparison in the paper.

\section{Estimating the distribution of zone sizes with a normalizing flow} \label{app:statistics}

\begin{figure*}
	\includegraphics[width=\textwidth]{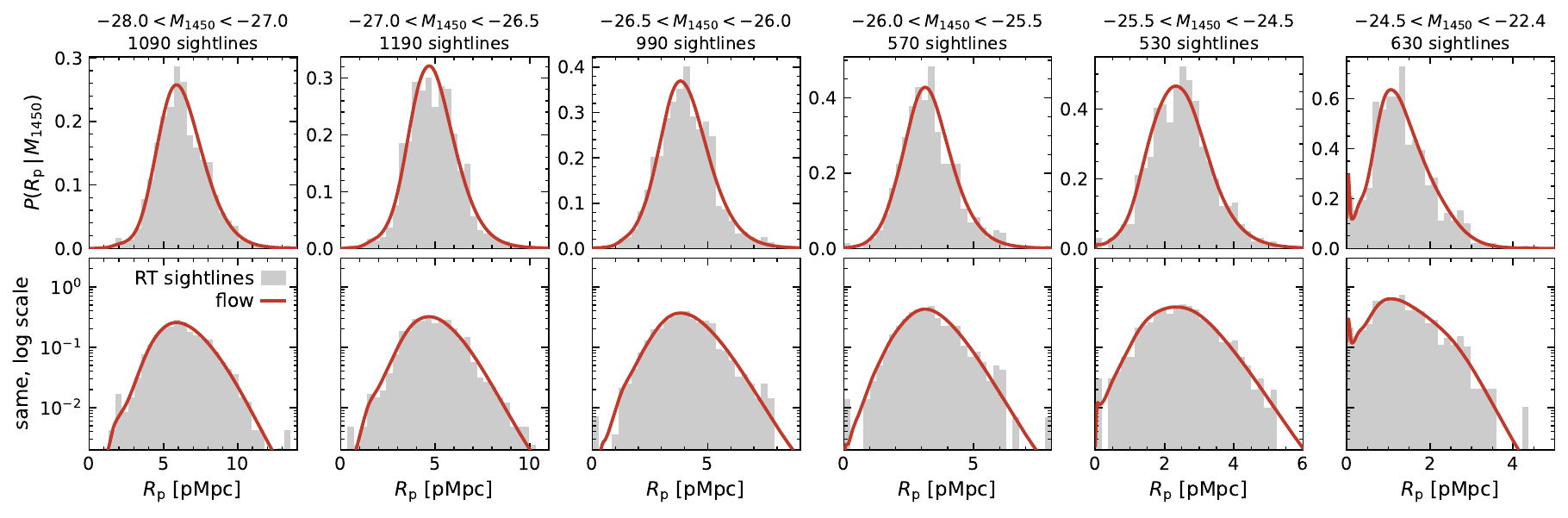}
    \caption{The normalizing flow against the model sightlines on which it is trained. Each column is a bin of absolute magnitude, labelled with the number of sightlines it contains. Grey histograms are the zone sizes of the fiducial model's sightlines, and red curves the density of the flow averaged over the luminosities of those sightlines. The bottom row repeats the top one on a logarithmic scale, to show the tail of small zones.}
        \label{fig:appendix_flow}
\end{figure*}

This appendix describes how we estimate, for each observed quasar, the distribution of zone sizes that the model predicts, $p_i(\Rp)$, on which the comparisons of Secs.~\ref{sec:likelihood} and \ref{sec:ladder} are based. Each of the 45 observed quasars has a zone size $R_{\mathrm{p},i}$, an absolute magnitude $M_{1450,i}$ and an $\Rp$ uncertainty $\sigma_{z,i}$ set by the systemic offset of its redshift tracer (Appendix~\ref{app:selection}). BAQARO-DRW provides $5720$ sightlines, ten for each of $572$ quasars (Sec.~\ref{sec:mock_sample}), and so does each $\tauD$ model of Sec.~\ref{sec:ladder}. Because the model zones depend on luminosity, we first estimate from these sightlines the distribution of $\Rp$ at fixed luminosity, $p(\Rp\,|\,\Mfz)$, with an ensemble of normalizing flows; $p_i(\Rp)$ is then this distribution at $M_{1450,i}$, broadened by the uncertainty $\sigma_{z,i}$.

A normalizing flow \citep{papamakarios2017} maps a variable $y$ through a monotonic function $s$ onto a simple base density $p_\mathrm{b}$, so that $p(y)=p_\mathrm{b}\left[s(y)\right]\,|\mathrm{d}s/\mathrm{d}y|$. Letting the parameters of $s$ depend on $\Mfz$ makes $p(y)$ a conditional density, and the parameters are fitted by maximum likelihood on the model sightlines.

We apply this to $y=\log_{10}(\Rp+R_0)$, with $R_0=0.30\pMpc$. The logarithm compresses the range of zone sizes, which spans more than two decades, and the offset $R_0$ avoids the divergence of $\log_{10}\Rp$ as $\Rp\to0$, which would stretch the few smallest zones into a long tail. Both $y$ and $\Mfz$ are standardized to zero mean and unit variance over the training set; we call the standardized variables $\hat y$ and $\hat M$. The map is a monotonic rational-quadratic spline \citep{durkan2019}, $s(\hat y;\hat M)$, which acts on the interval $-5\le\hat y\le5$ and is the identity outside it. Eight inner knots divide this interval into nine bins, in each of which $s$ is the ratio of two quadratic polynomials, and the spline is fixed by $28$ numbers: the widths and heights of the nine bins and its derivatives at their ten edges. These numbers are computed from $\hat M$ by a neural network with one hidden layer of 32 rectified linear units, so that the shape of the distribution of $\Rp$ can change continuously with luminosity. The base density is a Gaussian, $p_\mathrm{b}=\mathcal{N}(\mu_\mathrm{b},\sigma_\mathrm{b})$, whose mean and width are also fitted, which gives
\begin{equation}
p(y\,|\,\Mfz)=\frac{1}{\sigma_y}\,\mathcal{N}\left[s(\hat y;\hat M);\,\mu_\mathrm{b},\sigma_\mathrm{b}\right]\left|\frac{\partial s}{\partial\hat y}\right|,
\label{eq:flow_density}
\end{equation}
where $\sigma_y$ is the standard deviation of $y$ over the training set. The network and the base density together have about $10^3$ free parameters. We implement the flow with the FlowJAX package \citep[version 19.2.1;][]{ward2026_flowjax}, as a masked autoregressive flow \citep{papamakarios2017} with a single transformation; for a single variable such as $y$, this reduces exactly to Eq.~\ref{eq:flow_density}. With $R_0=0.30\pMpc$ even the smallest model zones, which sit on the first pixel of the re-binned spectra at $\Rp=0.048\pMpc$, lie within the interval of the spline.

The flow is trained by minimizing the negative log-likelihood of the training sightlines, $-\sum_j\ln p(y_j\,|\,M_{1450,j})$, with the Adam optimizer \citep{kingma2014} at a learning rate of $10^{-3}$, in batches of 256 sightlines. To decide when to stop, we hold out a tenth of the quasars, with all their sightlines, so that sightlines that share a light curve are never on both sides. After each pass through the training set we compute the likelihood of the held-out quasars, and we stop when it has not improved for 30 passes, keeping the parameters at which it was highest. Training stops after a median of 64 passes.

Any single flow carries noise from its initialization, from the choice of held-out quasars and from the order of the batches. To reduce this noise, we train 20 flows that differ in all three and average their densities \citep{lakshminarayanan2016, alsing2019}. The density in $\Rp$ follows from that in $y$ with the Jacobian of the transformation,
\begin{equation}
p(\Rp\,|\,\Mfz)=\frac{p\left(y=\log_{10}(\Rp+R_0)\,|\,\Mfz\right)}{(\Rp+R_0)\ln10},\qquad \Rp>0.
\end{equation}
We tabulate the averaged density on $3000$ evenly spaced values of $\Rp$ between $10^{-3}$ and $40\pMpc$ and in steps of $0.05\,$mag in $\Mfz$ between $-30.5$ and $-22$, and interpolate it bilinearly, which reproduces the flow to an rms of $0.004$ in $\ln p$ for $0.3<\Rp<12\pMpc$.
The convolution with $\sigma_{z,i}$ is done on the same grid, and each $p_i$ is normalized to unit integral over $0<\Rp<40\pMpc$. The values of $u_i$ and $\ln p_i(R_{\mathrm{p},i})$ are interpolated from these tables (Eqs.~\ref{eq:pit}--\ref{eq:lnL}).

The architecture was chosen before any comparison with the data, on the likelihood of model quasars held out of the training in a five-fold cross-validation over the quasars of the fiducial (BAQARO-DRW) model and of the six models of Sec.~\ref{sec:ladder}. Among $14$ configurations, varying the number of spline transformations, the number of knots, the size of the network, the stopping criterion and $R_0$, the one adopted here predicts the held-out quasars at least as well as any other: more knots or more transformations do slightly worse, and the other choices make no significant difference. The comparison with the data hardly depends on these choices: across the $14$ configurations, $p_\mathrm{AD}$ of BAQARO-DRW varies between $0.26$ and $0.32$.

Figure~\ref{fig:appendix_flow} compares the flow of the fiducial BAQARO-DRW model with the sightlines it is trained on; the comparison for the other models of Sec.~\ref{sec:ladder}, not shown, is analogous. In each luminosity bin, the cumulative distribution of the flow differs from that of the sightlines by at most $0.02$--$0.05$. The flow thus represents the whole distribution well, including both of its tails. In the faintest bins, it also reproduces a narrow peak at the smallest zones, which is present in the sightlines themselves: since $\Rp$ is measured on pixels $35\,\kms$ wide (Sec.~\ref{sec:rp_definition}), every zone smaller than one pixel is assigned the size of the first pixel, $0.048\pMpc$, which discretizes the distribution at its lower end. No observed zone lies in this range (the smallest is $0.62\pMpc$), so this peak does not affect our results.

\section{A partly neutral intergalactic medium} \label{app:xhi}

\begin{figure*}
	\includegraphics[width=\textwidth]{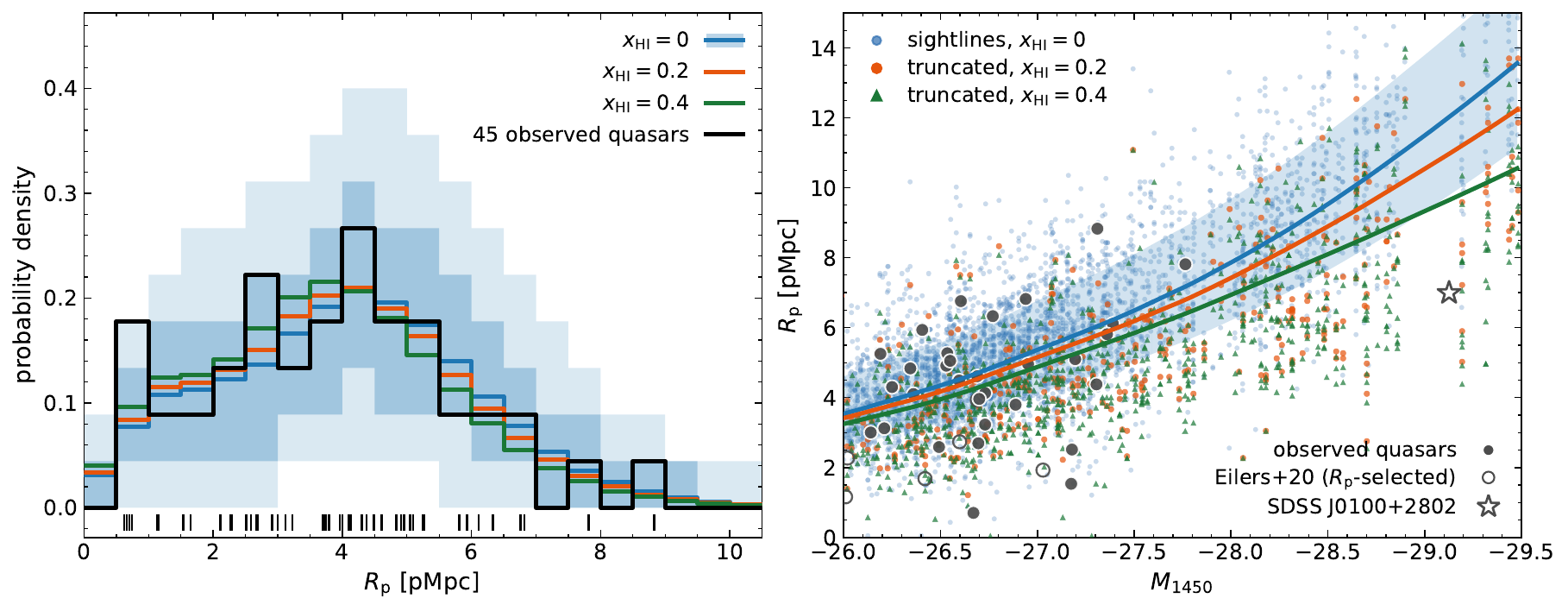}
    \caption{The effect of a partly neutral ambient IGM on the predicted proximity zones. \emph{Left:} the histogram of the 45 observed zones (black, with a tick for each quasar) against mock surveys of the same quasars, built as in Fig.~\ref{fig:likelihood}, for the fiducial model at $\xHI=0$ (blue, with the bands enclosing $68$ and $95$ per cent of the mock surveys) and for the same quasars rerun at $\xHI=0.20$ (orange) and $0.40$ (green); each line is the mean over the mock surveys in each $0.5\pMpc$ bin. \emph{Right:} the bright end of Fig.~\ref{fig:rp_vs_m1450}. Light blue points are the model sightlines at $\xHI=0$; orange circles and green triangles are the sightlines that $\xHI=0.20$ and $0.40$ truncate by more than $1\pMpc$, drawn at their new size. Lines are the medians of each run's distribution of zone sizes at each luminosity, estimated with a normalizing flow as in Fig.~\ref{fig:rp_vs_m1450}, and the band is the $16$--$84$ per cent range of this distribution at $\xHI=0$. Filled and open grey circles are the observed quasars and the \citet{Eilers2020} $\Rp$-selected objects, as in Fig.~\ref{fig:rp_vs_m1450}, and the star is SDSS~J0100$+$2802.}
        \label{fig:appendix_xhi}
\end{figure*}

Every fiducial run of Sec.~\ref{sec:rt_setup} assumes that reionization is complete ($\xHI=0$). Residual patches of neutral gas, however, are opaque to Ly$\alpha$ until the quasar ionizes them, and can therefore truncate the zones \citep[e.g.,][]{satyavolu2023}. To assess the effect of a residual neutral fraction in our model, we repeat the fiducial calculation with patchy neutral gas at volume-averaged $\xHI=0.20$ and $0.40$, both at the upper end of what the Ly$\alpha$ forest allows at this redshift. In the bin $5.95<z<6.15$, which contains $z_\mathrm{target}$, the fraction of dark pixels in the Ly$\beta$ and Ly$\gamma$ forests limits the neutral fraction to $\xHI\le0.29$ at $1\sigma$ and $\le0.40$ at $2\sigma$ \citep{davies2026}. Dark gaps give $\xHI\lesssim0.3$ at $z\approx5.95$ \citep{zhu2022}, and the short mean free path of ionizing photons at $z=6$ favours late-reionization models in which the IGM is still $\approx20$ per cent neutral \citep{becker2021}.

The neutral patches in our model come from the semi-numerical reionization simulations of \citet{davies2018}, run with a modified version of 21cmFAST \citep{mesinger2011} in a $400\,$cMpc box. We use their neutral-fraction skewers, drawn outward from the 500 most massive haloes of the box. Each model sightline receives one of these skewers, placed at $z_\mathrm{target}$ and laid along the density skewer from the quasar outwards. The cells the skewer marks as neutral, in hydrogen and helium alike, start at $2000\,$K and receive no ultraviolet background, so only the quasar can ionize them. The remaining cells are ionized and in equilibrium with the background, as in the fiducial run. The quasars, their light curves, the density skewers and the sightline assignment are also those of the fiducial run, so each sightline at $\xHI>0$ has a counterpart at $\xHI=0$ that differs from it only in the neutral gas. We measure $\Rp$ and compare it with the data as before. Along these skewers the neutral patches are typically $0.5\pMpc$ long, and half of the neutral gas lies in patches longer than $2\pMpc$. Because the skewers start at massive haloes, whose surroundings the reionization simulation ionizes first, the gas near the quasar is more ionized than average: the nearest patch lies at a median distance of $8$ and $4\pMpc$ from the quasar at $\xHI=0.20$ and $0.40$. The patches are thus large regions of neutral hydrogen that the ionization fronts of the reionization simulation have not yet reached. Since the neutral-fraction and density skewers come from different simulations, the patches are also uncorrelated with the density along our sightlines.

For the $500$ quasars fainter than $\Mfz=-28$, which cover the luminosity range of the observed sample, the neutral patches end some of the zones earlier, rather than shrinking all of them. Compared sightline by sightline with the run at $\xHI=0$, $58$ per cent of their zones are unchanged to within one pixel at $\xHI=0.20$, $6$ per cent are shortened by more than $1\pMpc$, and the mean change is $-0.16\pMpc$. At $\xHI=0.40$ the pattern is the same but stronger: $29$ per cent are unchanged, $13$ per cent are shortened by more than $1\pMpc$, and the mean change is $-0.36\pMpc$. A few per cent of sightlines ($4$ per cent at $\xHI=0.20$, $6$ at $0.40$) instead grow. A neutral patch inside the zone is ionized by the quasar itself, which photoionizes its helium as well as its hydrogen. The patch is therefore left hotter than gas ionized earlier by the background, in which helium was already singly ionized. The hotter gas recombines more slowly and is more transparent, so where the edge of a zone was marginal it can move out to the next trough.

At the bright end, $\Mfz<-28$, the truncation is much stronger: $21$ and $42$ per cent of the sightlines are shortened by more than $1\pMpc$ at $\xHI=0.20$ and $0.40$, with mean changes of $-0.64$ and $-1.40\pMpc$. The median zone at fixed luminosity (the lines in the right panel of Fig.~\ref{fig:appendix_xhi}) therefore changes little for faint quasars and much more for bright ones. This is because the zone of a bright quasar extends further from it, and is thus more likely to reach a neutral patch. A brighter quasar has also ionized more of the neutral gas around it, because it has emitted more ionizing photons over its history. The radius it has ionized, however, grows only as the cube root of the number of photons emitted, more slowly than the zone itself ($\Rp\propto L^{0.48}$; Eq.~\ref{eq:rp_m1450}), so the zones of the brightest quasars still come closest to the neutral patches.

The brightest model quasars reach the luminosity of SDSS~J0100$+$2802 ($\Mfz=-29.13$; Fig.~\ref{fig:appendix_xhi}, right), whose $6.99\pMpc$ zone lies well below the model median at its luminosity and which we exclude from the analysis sample (Appendix~\ref{app:selection}). The neutral gas makes zones this small around such bright quasars more common. To see by how much, we take the sightlines of the $26$ model quasars within $0.5\,$mag of J0100$+$2802 and rescale them to its luminosity with the median relation. The fraction of them with a zone smaller than its own is $1.6$ per cent at $\xHI=0$, close to the $1$ per cent found with the normalizing flow (Sec.~\ref{sec:likelihood}), and rises to $3.9$ and $11.5$ per cent at $\xHI=0.20$ and $0.40$. A neutral patch is nevertheless unlikely to end the zone of J0100$+$2802, because the excess transmission in its spectrum continues well past $\Rp$, which a neutral patch would absorb. Even so, neutral patches do modify the bright end of the $\Rp$--$\Mfz$ relation, which is therefore the part most sensitive to a residual neutral fraction.

The left panel of Fig.~\ref{fig:appendix_xhi} shows the effect of the neutral gas on the comparison with the observed zones, which is summarized at the end of Sec.~\ref{sec:likelihood}. Both neutral runs add small zones and move the model towards the data. A residual neutral fraction thus mildly improves the agreement with the data, but does not change our conclusion: the model is statistically compatible with the observed zones across the range of neutral fractions allowed by observations.

\bsp	%
\label{lastpage}
\end{document}